\def\shownotes{0}

\PassOptionsToPackage{dvipsnames}{xcolor}
\documentclass[version=preprint]{iacrcc}

\usepackage[l2tabu,orthodox]{nag}

\usepackage{paralist}
\usepackage{microtype}
\usepackage[bookmarksopen=true,bookmarksopenlevel=2]{hyperref}
\AddToHook{cmd/appendix/before}{}
\usepackage{booktabs}            %
\usepackage{comment}
\usepackage{nicematrix}
\usepackage[normalem]{ulem}
\usepackage{colortbl}
\usepackage[dvipsnames]{xcolor}
\usepackage{listings}
\usepackage{tcolorbox}
\usepackage{adjustbox}           %
\usepackage{breakcites}
\usepackage{etoolbox}            %

\usepackage{lineno}

\providecommand{\shownotes}{1}
\ifnum\shownotes=1 \def\cbtopt{draft}\else\def\cbtopt{}\fi
\IfFileExists{comments-bugs-todos.sty}
  {\usepackage[\cbtopt]{comments-bugs-todos}}
  {\usepackage[\cbtopt]{../comments-bugs-todos}}
\NewDocumentCommand\rlai{s +m o}{\IfBooleanTF{#1}{\cmnt*{rlai}{#2}}{\cmnt{rlai}{#2}[#3]}}
\NewDocumentCommand\antg{s +m o}{\IfBooleanTF{#1}{\cmnt*{antg}{#2}}{\cmnt{antg}{#2}[#3]}}
\NewDocumentCommand\osdnk{s +m o}{\IfBooleanTF{#1}{\cmnt*{osdnk}{#2}}{\cmnt{osdnk}{#2}[#3]}}
\NewDocumentCommand\ben{s +m o}{\IfBooleanTF{#1}{\cmnt*{ben}{#2}}{\cmnt{ben}{#2}[#3]}}
\NewDocumentCommand\claude{s +m o}{\IfBooleanTF{#1}{\cmnt*{claude}{#2}}{\cmnt{claude}{#2}[#3]}}

\definecolor{claudecolor}{HTML}{DE7356}
\colorlet{claudedelcolor}{black!35}
\colorlet{claudemovedcolor}{RoyalPurple}
\NewDocumentCommand\claudetext{+m}{{\color{claudecolor}#1}}
\NewDocumentCommand\claudemoved{+m}{{\color{claudemovedcolor}#1}}
\makeatletter
\NewDocumentCommand\claudenolabel{d<> o m}{}
\def\claudedel@gap{\ifx\@let@token\claudetext\hspace{0.3em}\fi}
\NewDocumentCommand\claudedel{+m}{{\color{claudedelcolor}%
    \let\label\claudenolabel\let\label@in@display\claudenolabel
    \ifdefined\hypersetup
      \hypersetup{linkcolor=claudedelcolor,citecolor=claudedelcolor,urlcolor=claudedelcolor}%
    \fi
    #1}%
  \futurelet\@let@token\claudedel@gap}
\def\claudedel@accepted{\ifx\@let@token\@sptoken\ifhmode\unskip\fi\fi}
\NewDocumentCommand\claudeacceptall{}{%
  \RenewDocumentCommand\claudetext{+m}{##1}%
  \RenewDocumentCommand\claudemoved{+m}{##1}%
  \RenewDocumentCommand\claudedel{+m}{\futurelet\@let@token\claudedel@accepted}}
\makeatother

\usepackage{amsmath,amsfonts,amssymb}
\DeclareMathAlphabet{\mathbbm}{U}{bboldx}{m}{n}
\usepackage{xspace}
\usepackage[lambda,landau,operators,probability,sets,adversary,logic,ff,primitives,complexity,oracles,asymptotics,keys,advantage]{cryptocode}

\renewcommand{\pcthen}{\highlightkeyword{:\ }}

\AtBeginDocument{\pcfixhyperref}

\hypersetup{colorlinks=true,citecolor=MidnightBlue,linkcolor=MidnightBlue}
\allowdisplaybreaks

\IfFileExists{texfrog.sty}
  {\usepackage[package=cryptocode]{texfrog}}
  {\usepackage[package=cryptocode]{../texfrog}}

\usepackage{tikz}
\usetikzlibrary{arrows.meta,positioning}

  \theoremstyle{plain}
    
    \makeatletter
    \expandafter\patchcmd\csname\string\proof\endcsname{\pushQED{\qed}}{\pushQED{}}{}{}
    \makeatother
\usepackage[capitalize]{cleveref}
\crefname{conjecture}{Conjecture}{Conjectures}   %
\crefname{Claim}{Claim}{Claims}

\mathchardef\mhyphen="2D

\renewcommand{\vec}[1]{\ensuremath{\mathbf{#1}}\xspace}        %
\newcommand{\mat}[1]{\ensuremath{\mathbf{#1}}\xspace}          %
\makeatletter
\@tfor\@tempa:=abcdefghijklmnopqrstuvwxyz\do{%
  \expandafter\xdef\csname vec\@tempa\endcsname{\noexpand\vec{\@tempa}}}%
\@tfor\@tempa:=ABCDEFGHIJKLMNOPQRSTUVWXYZ\do{%
  \expandafter\xdef\csname mat\@tempa\endcsname{\noexpand\mat{\@tempa}}}%
\makeatother
\newcommand{\vecX}{\vec{X}}
\newcommand{\vecY}{\vec{Y}}
\newcommand{\vecone}{\vec{1}}
\newcommand{\veczero}{\vec{0}}

\newcommand{\transpose}{\mathtt{T}}
\newcommand{\tr}{\transpose}

\newcommand{\inner}[2]{\left\langle #1, #2 \right\rangle}
\newcommand{\round}[1]{\left\lfloor #1 \right\rceil}

\newcommand{\getsr}{{\:\leftarrow\hspace*{-3pt}\raisebox{.5pt}{$\scriptscriptstyle\$$}\:}}  %

\newcommand{\cC}{\mathcal{C}}
\newcommand{\cD}{\mathcal{D}}

\newcommand{\cF}{\mathcal{F}}

\newcommand{\cM}{\mathcal{M}}

\newcommand{\cO}{\mathcal{O}}

\newcommand{\cZ}{\mathcal{Z}}

\providecommand{\NN}{\mathbb{N}}
\providecommand{\ZZ}{\mathbb{Z}}
\providecommand{\QQ}{\mathbb{Q}}

\providecommand{\FF}{\mathbb{F}}

\newcommand{\ring}{\mathcal{R}}
\newcommand{\ringsub}{\skew{4}\check{\ring}}            %
\newcommand{\resdegsub}{\check{\mathfrak{e}}}           %
\newcommand{\field}{\mathcal{K}}
\newcommand{\conductor}{\mathfrak{f}}

\newcommand{\Setup}{\mathsf{Setup}}

\newcommand{\Enc}{\mathsf{Enc}}

\newcommand{\Exp}{\mathsf{Exp}}                %

\newcommand{\ct}{\mathsf{ct}}

\newcommand{\pubparam}{\mathsf{pp}}
\newcommand{\aux}{\mathsf{aux}}
\newcommand{\ek}{\mathsf{ek}}                  %

\newcommand{\Adv}{\mathsf{Adv}}

\newcommand{\INDCPA}{\mathsf{IND}\text{-}\mathsf{CPA}}

\DeclareRobustCommand{\SIS}[1]{\ifthenelse{\equal{#1}{}}{\ensuremath{\mathsf{SIS}}}{\ensuremath{\mathsf{SIS}_{\/#1}}}\xspace}
\makeatletter
\newcommand{\textxspace}{\ifmmode\expandafter\@gobble\else\expandafter\@firstofone\fi{\xspace}}
\makeatother
\DeclareRobustCommand{\LWE}[1]{\ifthenelse{\equal{#1}{}}{\ensuremath{\mathsf{LWE}}}{\ensuremath{\mathsf{LWE}_{\/#1}}}\textxspace}

\newcommand{\Eval}{\mathsf{F}}
\newcommand{\vectt}{\mathsf{vec}}

\makeatletter
\newcommand{\showtitledate}{%
  \patchcmd{\@maketitle}{\end{center}}{\bigskip\small\@date\end{center}}{}{}%
}
\makeatother

\NewDocumentCommand{\makeacks}{m o}{%
  \section*{Acknowledgements}#1\IfValueT{#2}{\par#2}%
}

\newcommand{\FHE}{\ensuremath{\mathsf{FHE}}\xspace}
\newcommand{\vFHE}{\ensuremath{\mathsf{vFHE}}\xspace}
\renewcommand{\Eval}{\mathsf{Eval}}
\newcommand{\nin}{\#\mathsf{in}}         %
\newcommand{\nout}{\#\mathsf{out}}       %

\newcommand{\Evalct}{{\Eval_{\ct}}}

\newcommand{\Chal}{\mathsf{Chal}}      %
\newcommand{\id}{\mathsf{id}}          %
\newcommand{\Lquery}{L_{\mathsf{Query}}}

\newcommand{\stmt}{\mathbbm{x}}
\newcommand{\wit}{\mathbbm{w}}
\newcommand{\stmtspace}{\mathbbm{X}}           %
\newcommand{\Prove}{\mathsf{Prove}}
\newcommand{\eq}{\mathsf{eq}}                  %

\newcommand{\cf}{\psi}                         %

\DeclareRobustCommand{\MLWE}[1]{\ifthenelse{\equal{#1}{}}{\ensuremath{\mathsf{MLWE}}}{\ensuremath{\mathsf{MLWE}_{\/#1}}}\textxspace}
\DeclareRobustCommand{\MGSW}[1]{\ifthenelse{\equal{#1}{}}{\ensuremath{\mathsf{MGSW}}}{\ensuremath{\mathsf{MGSW}_{\/#1}}}\textxspace}
\newcommand{\bk}{\mathsf{bk}}
\newcommand{\ksk}{\mathsf{ksk}}
\newcommand{\acc}{\mathsf{acc}}
\newcommand{\testv}{\mathsf{v}}                %
\newcommand{\phase}{\mathsf{ph}}                %
\newcommand{\gvec}{\vec{g}}
\newcommand{\extprod}{\boxdot}
\newcommand{\CMux}{\mathsf{CMux}}
\newcommand{\ModSwitch}{\mathsf{ModSwitch}}
\newcommand{\BlindRotate}{\mathsf{BlindRotate}}
\newcommand{\SampleExtract}{\mathsf{SampleExtract}}
\newcommand{\KeySwitch}{\mathsf{KeySwitch}}

\newcommand{\Transfer}{\mathsf{Transfer}}
\newcommand{\bs}{\mathtt{bs}}
\newcommand{\ks}{\mathtt{ks}}
\newcommand{\partfhe}{\mathsf{par}_{\mathsf{TFHE}}}
\newcommand{\TFHE}{\ensuremath{\mathsf{TFHE}}\xspace}

\newcommand{\pck}{\mathsf{pck}}

\newcommand{\pks}{\mathtt{pack}}

\newcommand{\ourwork}{\texorpdfstring{{\fontfamily{pcr}\selectfont Auditorus}}{Auditorus}\xspace}

\newcommand{\schemename}[1]{\texorpdfstring{\textsf{#1}\xspace}{#1}}
\newcommand{\RoKoko}{\schemename{RoKoko}}

\newcommand{\HasteBoots}{\schemename{HasteBoots}}
\newcommand{\HELIOPOLIS}{\schemename{HELIOPOLIS}}

\newcommand{\VERITAS}{\schemename{VERITAS}}
\newcommand{\Rinocchio}{\schemename{Rinocchio}}

\newcommand{\Brakedown}{\schemename{Brakedown}}
\newcommand{\Dory}{\schemename{Dory}}

\newcommand{\CKKS}{\schemename{CKKS}}

\newcommand{\Spartan}{\schemename{Spartan}}

\newcounter{challenge}
\renewcommand{\thechallenge}{C\arabic{challenge}}
\newcommand{\challengeitem}[1]{\item[\refstepcounter{challenge}(\thechallenge)\label{#1}]}
\crefformat{challenge}{(#2#1#3)}
\Crefformat{challenge}{(#2#1#3)}
\crefrangeformat{challenge}{(#3#1#4)--(#5#2#6)}
\Crefrangeformat{challenge}{(#3#1#4)--(#5#2#6)}
\crefmultiformat{challenge}{(#2#1#3)}{ and~(#2#1#3)}{, (#2#1#3)}{ and~(#2#1#3)}
\Crefmultiformat{challenge}{(#2#1#3)}{ and~(#2#1#3)}{, (#2#1#3)}{ and~(#2#1#3)}

\renewcommand{\pcvspace}[1][2pt]{\par\vspace{#1}}

\ifluatex
    \renewcommand{\ourwork}{\texorpdfstring{\texttt{Auditorus}}{Auditorus}\xspace}
\fi
\newcommand{\procedurepair}[2]{%
  \begin{pchstack}#1\pchspace[1.5em]#2\end{pchstack}}

\usepackage{ifthen}
\newcommand{\artifacturl}{https://github.com/osdnk/auditorus}

\title[running={Auditorus},plaintext={Auditorus: Verifiable Functional Bootstrapping in Less Than a Second}]{\ourwork: Verifiable Functional Bootstrapping in Less Than a Second}
\authorrunning{B. Benčina, A. Guimarães, R. W. F. Lai and M. Osadnik}
\addauthor[inst=1,orcid=0009-0005-8891-8389,email=benjamin.bencina@aalto.fi]{Benjamin Benčina}
\addauthor[inst=2,orcid=0000-0001-5110-6639,email=antonio.guimaraes@imdea.org]{Antonio Guimarães}
\addauthor[inst=1,orcid=0000-0001-9126-1887,email=russell.lai@aalto.fi]{Russell W. F. Lai}
\addauthor[inst=1,orcid=0000-0003-4000-3241,email=michal.osadnik@aalto.fi]{Michał Osadnik}
\addaffiliation[city=Espoo,country=Finland]{Aalto University}
\addaffiliation[city=Madrid,country=Spain]{IMDEA Software Institute}

\begin{document}

\maketitle

\begin{abstract}
Fully homomorphic encryption (FHE) lets a server compute on encrypted data. To verify the result, the client can ask for a succinct non-interactive argument of knowledge (SNARK). For lattice-based FHE, correct evaluation can be expressed by polynomial equations and norm bounds on the computation trace. Prior approaches used SNARKs that required costly range proofs to enforce those bounds.

We present \ourwork, a verifiable FHE scheme for \TFHE computations with functional bootstrapping. We relax the evaluation relation by imposing only \(\ell_2\)-norm bounds on much of the trace and prove that every satisfying trace decrypts correctly under our worst-case noise conditions. We express bootstrapping as linear and quadratic equations and combine the individual norm bounds into the single bound supported by \RoKoko, a lattice-based argument over cyclotomic rings. Only a small part of the trace requires exact range checks.

On one thread of a laptop CPU, proving 128 dependent bootstrappings takes 32.6 seconds, about 0.25 seconds per bootstrapping. The 137~KiB proof verifies in 34 milliseconds. A confidential token transfer between encrypted 64-bit balances uses 126 bootstrappings, padded to 128. Proving the transfer takes 32.4 seconds and verification takes 55 milliseconds. 
\end{abstract}

\section{Introduction}\label{sec:intro}

Fully homomorphic encryption (FHE)~\cite{STOC:Gentry09} lets a server compute on encrypted data, so the data stays confidential during the computation~\cite{ITCS:BraGenVai12,EPRINT:FanVer12,AC:CKKS17,JC:CGGI20}. Nevertheless, it gives no guarantee that the server evaluated the requested function correctly. A malicious server can return an encryption of any other result, which the client decrypts without noticing. Worse, a server that makes malicious use of the malleability of FHE, by evaluating a computation other than the requested one, can recover the secret key once decryption results are revealed~\cite{USENIX:GNSJ24,CCS:CCPSS24,EPRINT:BCKL26}. Restricting the evaluation to the requested computation counters these attacks~\cite{EPRINT:ABMP24}. A proof of correct evaluation enforces this restriction.

\emph{Verifiable FHE} is an obvious solution to this problem. Along with the output ciphertexts, the server returns a proof that they decrypt to the requested function of the encrypted inputs. The proof is succinct, so anyone checks it much faster than recomputing the evaluation. Several applications need both confidentiality and integrity of an outsourced computation, such as  (i) confidential tokens and smart contracts whose encrypted balances are updated by an off-chain evaluator and decrypted by a threshold committee~\cite{ERC7984,EPRINT:ABCMRT25,EPRINT:ELRSW26,CGLOW26}, (ii) private machine-learning inference as a service~\cite{C:CCCFGS25,AC:CCCFGS26}, and (iii) FHE-based protocols that must withstand active attacks, in which only ciphertexts with a valid proof are decrypted~\cite{EC:ManNgu24,CCS:CMSPTH23,CCS:ThiWal25}.

\paragraph{Expensive norm bounds.}
The natural way to obtain such a proof is to pair the FHE scheme with a succinct non-interactive argument of knowledge (SNARK)~\cite{ITCS:BCCT12,Thaler23}. As practical FHE schemes are lattice-based, correct evaluation is a system of polynomial equations over a cyclotomic ring $\ring_q = \ZZ_q[\zeta] \cong \ZZ_q[\mathsf{x}] / \langle \mathsf{x}^{\varphi} + 1 \rangle$, together with bounds on auxiliary values that the evaluator introduces.

We focus on \TFHE~\cite{JC:CGGI20}, whose programs are mostly sequences of functional bootstrappings. Each bootstrapping refreshes the noise of a ciphertext and applies a lookup table to its message. Along the way, the evaluator introduces auxiliary values, such as the rounding errors of modulus switching, the digits of approximate decompositions and their errors. These values determine the noise of the bootstrapped ciphertext, which decrypts correctly only while this noise stays below a threshold. Without bounds on their norms, a malicious evaluator chooses these values so that the noise exceeds the threshold and the output decrypts wrongly. A single bootstrapping has millions (!) of coefficients of decomposition digits and errors. The argument must ensure that all of them stay within their bounds.

Existing proof systems for FHE computations~\cite{CCS:ThiWal25,EPRINT:LLZHXT25,C:CCCFGS25,AC:CCCFGS26} build on SNARKs that have no native notion of a bound. Each bound becomes a kind of range proof, i.e.\ the prover decomposes the bounded value into bits or small digits, commits to them, and proves that each of them lies in a small range, either with a polynomial constraint such as $x(x-1)\cdots(x-B+1) = 0$ or with a lookup argument. Providing such proofs for each of the coefficients is costly~\cite{ViaKnaHit23,C:CCCFGS25}.

\paragraph{Lattice-based arguments.}
We exploit lattice-based arguments, where the notion of shortness of the proved witness is a first-class citizen of the statement itself. The lattice commitments are binding only for short vectors, so their soundness already rests on a bound on the norm of the witness. Among various arguments systems, including \cite{C:BeuSei23,EPRINT:BBLMS26,CCS:LyuSeiSte24,EPRINT:BBLMOS26,AC:KLNO24,EPRINT:KLOT25,AC:KLNO25}, we particularly focus on \RoKoko~\cite{KLNOT26}, which is the state-of-the-art argument system with short proofs and fast verification.

\RoKoko proves sumcheck relations over the ring under a single $\ell_2$-norm bound, with a linear-time prover, short proofs and succinct verification. Intuitively, pairing an FHE scheme with such an argument removes most of the cost of the range proofs.
The difficulty is that the two relations, i.e.\ the correctness of the \TFHE evaluation and the relation enforced by \RoKoko, do not match immediately. To list a few specific challenges:
\begin{itemize}
  \challengeitem{chal:bounds} The ``canonical'' relation of \TFHE, i.e.\ one certifying that the evaluator performed the prescribed steps, bounds every decomposition digit and error of every bootstrapping separately, whereas \RoKoko bounds the norm of the whole witness.
  \challengeitem{chal:nonalg} Some steps of a bootstrapping are not polynomial equations, such as the rounding of modulus switching and the rotation by an exponent computed from the input ciphertext.
  \challengeitem{chal:batch} A program runs many bootstrappings, each with its own set of constraints, yet the verifier must remain succinct with respect to the number of bootstrappings.
\end{itemize}

\paragraph{Relaxed correctness.}
Our main observation is that correct decryption does not need every decomposition digit and error to lie in its own interval, as the canonical relation demands. The noise of a bootstrapped ciphertext is linear in them, with small coefficients. Bounding them in any norm suffices to bound this noise and, for appropriate parameters, to keep it below the decryption threshold, even if they differ from those of an honest evaluation. We call this \emph{relaxed correctness}. We instantiate it with the $\ell_2$ norm, which lattice-based arguments bound natively. A computation trace then needs one $\ell_2$ bound on the decomposition digits and one on the errors of each bootstrapping, instead of an interval for every coefficient.

Relaxed correctness brings the \TFHE relation towards what lattice-based arguments prove: \cref{chal:bounds} shrinks from an interval for every coefficient to a few $\ell_2$ bounds per bootstrapping. What remains is to bring \RoKoko towards the relaxed relation, i.e.\ to express in its language one norm bound per bootstrapping instead of one for the whole witness, the steps that are not polynomial equations \cref{chal:nonalg}, and many bootstrappings with a succinct verifier \cref{chal:batch}. Existing techniques cover each, but must be combined with care.
  
\subsection{Our Contributions}\label{sec:contributions}

We present \ourwork, a verifiable FHE scheme for \TFHE programs that approaches the problem of FHE integrity from both directions simultaneously:

\begin{itemize}
  \item From the FHE's side, we define a relaxed \TFHE relation that constrains modulus switching and decomposition by algebraic checks and by $\ell_2$ bounds on the decomposition digits and errors of each bootstrapping (\cref{def:tfhe-relation}). A noise analysis shows that every trace it accepts decrypts correctly for valid programs (\cref{def:tfhe-valid,thm:tfhe-xi-correct}), and a heuristic estimate covers our parameters. Verifiable FHE then follows from any FHE scheme correct for such a relation together with an argument for it (\cref{def:vFHE-soundness,thm:vfhe-soundness}).
  \item From the proof system's side, we bring the relaxed relation into the language of \RoKoko, which we use as a black box (\cref{sec:tfhe-rok}). We derive the norm bounds of the individual bootstrappings and the bit checks of modulus switching from the single norm bound of \RoKoko \cref{chal:bounds}. Every step of a bootstrapping becomes a linear or quadratic equation over the ring of \TFHE \cref{chal:nonalg}. Further, all bootstrappings of a program are proved with one batched argument, and the verifier reads the bootstrapping key only once, whatever their number, by \cref{rem:tour-verifier} \cref{chal:batch}.
\end{itemize}

We implement \ourwork (\cref{sec:evaluation}). On one thread of a laptop CPU, it proves a program of 128 dependent bootstrappings in 32.6~s, about 0.25~s per bootstrapping and 15 times the evaluation time. From 32 to 128 bootstrappings, the proof grows from 132.4 to 136.8~KiB and the verification time from 28 to 34~ms (\cref{tab:bench-rounds}). As an application, we prove confidential token transfers between encrypted 64-bit balances, a program of 126 bootstrappings, in 32.4~s with a proof of 136.9~KiB that verifies in 55~ms (\cref{sec:transfer,tab:bench-transfer}). \ourwork has a faster prover, a faster verifier and smaller proofs than every configuration of \HasteBoots~\cite{EPRINT:LLZHXT25}, to date the most efficient proof of \TFHE bootstrapping (\cref{sec:evaluation}). On our test machine with one thread enabled, \HasteBoots takes about 25~s per bootstrapping, a hundred times more than \ourwork. Even in the most favourable hardware and threading configuration, \HasteBoots remains almost seven times slower than single-threaded \ourwork.

\subsection{Technical Overview}\label{sec:tech-overview}

We give a short technical overview of our approach to verifiable FHE, highlighting the main ideas and how challenges \cref{chal:bounds,chal:nonalg,chal:batch} are addressed.

\paragraph{Notation in a nutshell.}
We work in the cyclotomic ring \(\ring = \ZZ[\zeta] \cong \ZZ[X]/\langle X^\varphi + 1\rangle\), where \(\zeta\) is a primitive root of unity of order \(\conductor = 2\varphi\), a power of two, and in \(\ring_q = \ring/q\ring\) for an odd prime \(q\). An element \(x \in \ring\) has coefficients \(\cf_i(x)\), \(i \in [\varphi]\), with respect to \(1, \zeta, \ldots, \zeta^{\varphi-1}\), and its norms \(\norm{x}\) and \(\norm{x}_\infty\) are defined w.r.t. the coefficient vector. Elements of \(\ring_q\) are represented with coefficients in \([-q/2, q/2)\). The conjugate \(\bar{x}\) is the image of \(x\) under \(\zeta \mapsto \zeta^{-1}\). The constant coefficient of \(x\bar{x}\) is \(\norm{x}^2\). Multiplying by a root of unity \(\zeta^c\) permutes the coefficients of \(x\) up to sign, since \(\zeta^\varphi = -1\).

\paragraph{Ciphertexts.}
A message \(x \in \ZZ_p\) is encoded as \(\Delta x\) with \(\Delta \approx q/p\). An MLWE ciphertext~\cite{ITCS:BraGenVai12,DCC:LanSte15} of \(x\) under a key \(\vec{z} \in \ring^k\) with small coefficients is a pair \(\vec{c} = (\vec{a}, b) \in \ring_q^k \times \ring_q\) with \(b - \inner{\vec{a}}{\vec{z}} = \Delta x + e\) for a noise \(e \in \ring\) with small coefficients. The left-hand side is the phase of \(\vec{c}\). Decryption rounds the constant coefficient of the phase to the nearest multiple of \(\Delta\), which succeeds as long as the noise stays below \(\Delta/2\). An LWE ciphertext~\cite{STOC:Regev05} \((\vec{a}, b) \in \ZZ_q^n \times \ZZ_q\) under a key \(\vec{s} \in \bin^n\) is the same object over the integers. The bootstrapping key \(\bk\) consists of encryptions of the bits of \(\vec{s}\) under \(\vec{z}\) in the MGSW format~\cite{C:GenSahWat13}, which allows multiplying an MLWE ciphertext by an encrypted bit.

\begin{figure}[!t]
  \centering
  \adjustbox{max width=\linewidth}{%
  \begin{tikzpicture}[
      op/.style={draw, rounded corners=2pt, minimum height=0.8cm, align=center, inner sep=3pt, font=\footnotesize},
      ct/.style={align=center, font=\footnotesize},
      lab/.style={font=\scriptsize, align=center},
      >=latex, node distance=2.1cm]
    \node[ct] (in) {\(\vec{c} \in \MLWE{k,q}\)\\ under \(\vec{z}\)};
    \node[op, right=0.6cm of in] (ks) {\(\KeySwitch\)\\ {\scriptsize decomp.\ digits \& error}};
    \node[op, right=of ks] (se) {\(\SampleExtract\)};
    \node[op, below=0.75cm of se] (ms) {\(\ModSwitch\)\\ {\scriptsize round to \(\ZZ_{\conductor}\)}};
    \node[op, left=of ms, minimum width=2.1cm] (br) {\(\BlindRotate\)\\ {\scriptsize \(n\) \(\CMux\) steps, \(\bk\)}};
    \node[ct] (out) at (in |- br) {\(\vec{c}' \in \MLWE{k,q}\)\\ under \(\vec{z}\)};

    \draw[->] (in) -- (ks);
    \draw[->] (ks) -- node[lab, above] {MLWE\\ under \(\vec{s}'\)} (se);
    \draw[->] (se) -- node[lab, right] {LWE under \(\vec{s}\)} (ms);
    \draw[->] (ms) -- node[lab, above] {\((\tilde{\vec{a}}, \tilde{b})\)\\ over \(\ZZ_{\conductor}\)} (br);
    \draw[->] (br) -- (out);

    \node[lab, above=0.2cm of ks] (ksk) {\(\ksk\)};
    \draw[->] (ksk) -- (ks);

    \node[ct, below=1.15cm of out.south west, anchor=north west] (ai) {\(\acc_i\)};
    \node[op, right=0.45cm of ai] (rot) {\(\zeta^{\tilde{a}_i} \cdot \acc_i - \acc_i\)};
    \node[op, right=0.45cm of rot] (dec) {\(\mat{G}_\bs^{-1}(\cdot)\)\\ {\scriptsize decomp.\ digits \& error}};
    \node[op, right=0.45cm of dec] (add) {\(\acc_i + \bk_i \cdot (\cdot)\)};
    \node[ct, right=0.45cm of add] (ao) {\(\acc_{i+1}\)};

    \draw[->] (ai) -- (rot);
    \draw[->] (rot) -- (dec);
    \draw[->] (dec) -- (add);
    \draw[->] (add) -- (ao);
    \draw[->] (ai.south) |- ([yshift=-0.25cm]dec.south) -| (add.south);

    \coordinate (zl) at (ai.west |- rot.north);
    \coordinate (zr) at (ao.east |- dec.south);
    \draw[dashed, rounded corners=3pt] ([xshift=-0.2cm, yshift=0.6cm]zl) rectangle ([xshift=0.2cm, yshift=-0.45cm]zr);
    \node[lab, anchor=north west] at ([xshift=-0.15cm, yshift=0.57cm]zl) {one \(\CMux\) step, \(i \in [n]\), with \(\acc_0 = \zeta^{-\tilde{b}} \cdot \vec{v}\)};
    \coordinate (ztop) at ([yshift=0.6cm]zl);
    \draw[dashed] (br.south) -- (br.south |- ztop);
  \end{tikzpicture}}
  \caption{Simplified \TFHE bootstrapping.}
  \label{fig:overview-tfhe}
\end{figure}
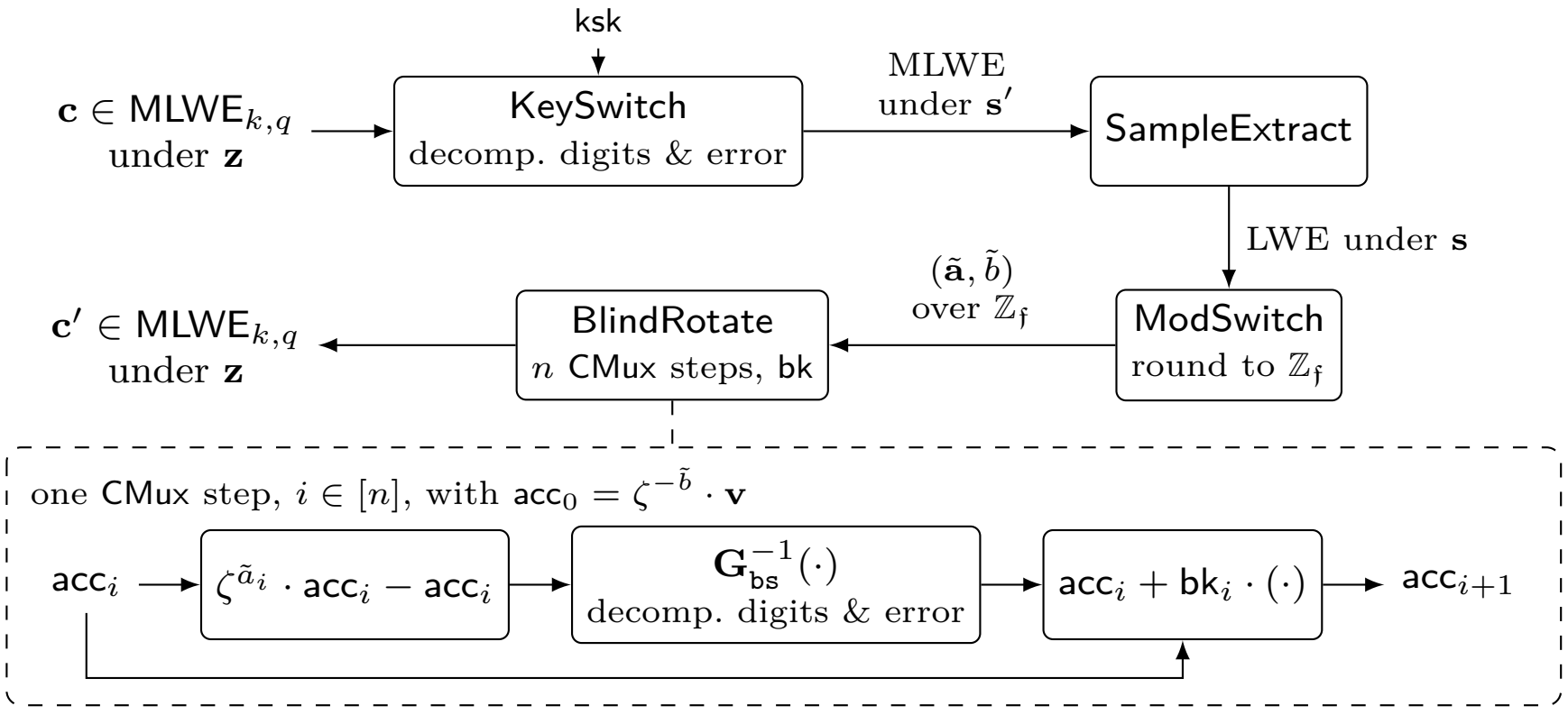

\paragraph{TFHE background.}
To illustrate our idea clearly, we first present a simplified variant of \TFHE, which is enough to spotlight the interesting problems. A bootstrapping (\cref{fig:overview-tfhe}) refreshes a ciphertext whose noise has grown, and applies a function \(f\) to its message on the way. The idea is to run the decryption of the ciphertext homomorphically, so that the result is a new ciphertext with fresh noise. 

The first two phases only prepare the input. The key switch re-encrypts the ciphertext under a second key \(\vec{s}'\). Sample extraction then keeps the part of the ciphertext that determines its phase, where the message is embedded, i.e.\ a vector \((\vec{a}, b)\) of integers modulo \(q\). Modulus switching scales these integers from \(\ZZ_q\) down to \(\ZZ_{\conductor}\) and rounds them to \(\tilde{a}_i\) and \(\tilde{b}\), so that they can serve as exponents of \(\zeta\). Then, blind rotation computes the decryption in the exponent. It starts from a public test vector, whose coefficients list the values of \(f\), multiplied by \(\zeta^{-\tilde{b}}\). Its \(i\)-th \(\CMux\) step multiplies this accumulator by \(\zeta^{\tilde{a}_i}\) if the \(i\)-th bit of \(\vec{s}\) is \(1\) and leaves it unchanged otherwise. As the bits are encrypted in \(\bk\), the step cannot branch. It computes the difference \((\zeta^{\tilde{a}_i} - 1)\acc_i\) between the two outcomes, decomposes it into small digits and multiplies them by \(\bk_i\), which adds the difference exactly when the bit is \(1\). After \(n\) steps, the accumulator is therefore the test vector multiplied by \(\zeta^{\inner{\tilde{\vec{a}}}{\vec{s}} - \tilde{b}}\). The exponent is minus the rounded phase, which encodes \(x\), so this rotation moves the coefficient listing \(f(x)\) to the constant coefficient.

\paragraph{Verifiable FHE as a proof of relation satisfiability.}
The most direct way to make FHE verifiable is to let the evaluator prove, along with the output ciphertexts, that inputs and outputs satisfy a relation \(\Xi\). This is meaningful only if \(\Xi\) accepts nothing but statements that decrypt to the evaluated function (\cref{def:FHE-correctness}). The obvious choice of \(\Xi\) is the ``canonical'' relation. Its witness is the trace of the evaluation, i.e.\ the wires, the switched values and the decomposition digits and errors. The relation certifies that the steps were performed exactly as the evaluator was supposed to. This approach leads to a significant overhead coming from the range proofs if proved exactly.

\paragraph{Relaxed correctness and shortness requirements.}
The scheme of \cref{fig:overview-tfhe} already hints that some values of the trace must be short, which must be shown. The key switch and every \(\CMux\) step write a ring element \(x\) as \(\mat{G}\vec{u} - \boldsymbol{\rho} = x\), with decomposition digits \(\vec{u}\) and error \(\boldsymbol{\rho}\). The output decrypts correctly when they are small. Each such step adds two noise terms to the phase: the digits multiplied by the noise of the encrypted key, and the decomposition error multiplied by the secret key. The canonical relation therefore puts a range on every coefficient of every digit and error, which is exactly something we would like to avoid, anticipating difficulties in certifying the ranges via an argument system \cref{chal:bounds}.

The noise, however, may be analysed equally fine by looking at the $\ell_2$-norm of the decomposition digits and errors. We relax the relation, by keeping the gadget equations but replacing all ranges of a bootstrapping by one \(\ell_2\) bound on its decomposition digits and one on its errors, separately for the key switch and the blind rotation (\cref{def:tfhe-relation}). The prover may now present digits that differ from the honest decomposition, as long as they satisfy the equations and these few bounds. Our noise analysis shows that this freedom is practically inexpensive (\cref{thm:tfhe-xi-correct,rem:avg-case-noise}).
\paragraph{Norm-enforcing argument with \RoKoko.}
We prove the relaxed relation with \RoKoko~\cite{KLNOT26}, which commits to a vector \(\vec{y}\) over a cyclotomic ring and proves a single bound \(\norm{\vec{y}} \le \beta\) together with claims about \(\vec{y}\). Each claim is a linear equation in the entries of \(\vec{y}\), their conjugates, and the products of each entry with its own conjugate.\footnote{More precisely, \RoKoko proves sums \(\sum_p (c_p y_p \bar{y}_p + d_p y_p + d'_p \bar{y}_p) = t\) with public \(c_p, d_p, d'_p, t\), in sumcheck form.} The relaxed relation, however, needs separate bounds on the decomposition digits and errors of each bootstrapping, derived from this bound.

For the single bound to hold, the trace must be short as a whole, yet it contains ciphertexts with coefficients up to \(q/2\). The prover therefore commits to every value through its balanced \(B_{\mathsf{com}}\)-ary decomposition, for a small base \(B_{\mathsf{com}}\), so that a coefficient becomes a few small \(B_{\mathsf{com}}\)-ary digits and the whole trace has a moderate norm \(\beta\).

The individual bounds then come from the products of an entry with its own conjugate. Since \(\norm{w}^2\) is the constant coefficient of \(w\bar{w}\), the bound on a collection \(G\) of \(B_{\mathsf{com}}\)-ary digits is a statement about the constant coefficient of \(\sum_{w \in G} w\bar{w}\). To turn the inequality into an equation, the prover adds a slack element \(s_G\) with
\(
  \textstyle\sum_{w \in G} \norm{w}^2 + \norm{s_G}^2 = E_G,
\)
which exists by Lagrange's four-square theorem whenever the collection respects its bound \(E_G\). The bounds of collections sharing the same norm guarantee are batched and proved jointly. The bounds are proved modulo \(q\), but as the whole trace is short compared with \(q\), the sums do not wrap around and the bounds hold over the integers. The same argument applied to \(\cf_0(\inner{\vec{b}}{\bar{\vec{b}} - \bar{\vecone}}) = 0\) shows that a committed vector \(\vec{b}\) is binary, a check we will use sporadically.\footnote{
    To give some intuition for the rationale of our decisions, the relaxation of the \TFHE relation concerns the norm of the decomposition digits and errors in \(\CMux\) execution, which anyway dominates the computation trace by two orders of magnitude. Using binariness claims is then almost harmless if applied for parts of the trace outside \(\CMux\) loop (cf. \cref{fig:overview-tfhe}).
}

\paragraph{Proving non-linear relations.}
It remains to show that the witness satisfies the relaxed relation. 
The key switch and the sample extraction are linear in committed values, since the keys are public and those are claims handled by \RoKoko natively. Nonetheless, some steps, including quadratic \(\CMux\) application, turning $\tilde{a}_i$ into $\zeta^{\tilde{a}_i}$, and mod-switching are not directly supported. We briefly present how those challenges \cref{chal:nonalg} are resolved in our system.

\emph{Modulus switching.}
Modulus switching rounds every entry \(c\) of \((\vec{a}, b)\) to \(\ZZ_{\conductor}\). Rounding has no algebraic description, but for a power of two \(\conductor\) it is almost a bit selection. The prover commits to the bits of \(c\),\footnote{
    Committing to bits may sound like an expensive operation, but we commit to bits inside the coefficients of cyclotomic ring elements and the length of those, i.e.\ $(n + 1) \cdot \log q / \varphi$ is negligible in the total trace description, thus we did not attempt to optimise that step.
} shifted by a public constant, and the switched value \(\tilde{c}\) is the number formed by the top \(\log \conductor\) bits. The bits are checked to be binary, and a linear claim states that they recompose \(c\) modulo \(q\). Every switched value is a linear function of committed bits.

\emph{Putting in the exponent.}
Modulus switching yields each \(\tilde{a}_i\) as an integer, linear in committed bits, but the \(i\)-th \(\CMux\) step multiplies by the ring element \(\zeta^{\tilde{a}_i}\), and the blind rotation starts from \(\zeta^{-\tilde{b}}\) times the test vector.
Computing \(\zeta^{\tilde{a}_i}\) from the bits of \(\tilde{a}_i\) takes a product of degree \(\log \conductor\), beyond the claims \RoKoko supports.
The prover therefore also commits to \(\zeta^{\tilde{a}_i}\), as a one-hot vector of length \(\conductor\) written as two ring elements \(e^{(0)}_i, e^{(1)}_i\), whose consistency with \(\tilde{a}_i\) is a linear claim. As \(\zeta^{\varphi} = -1\), it equals \(e^{(0)}_i - e^{(1)}_i\).
The validity of the encoding can be checked with two claims, namely that its entries are binary and that they sum to \(1\). A third linear claim ties the position of the one to the bits of the modulus switch, and thereby to $\tilde{a}_i$.

\emph{Controlled Multiplexer.}
The relevant part of the \(i\)-th \(\CMux\) step is \(\mat{G}_\bs \vec{u}_i - \boldsymbol{\rho}_i = (\zeta^{\tilde{a}_i} - 1)\,\acc_i \bmod q\).
The equation, however, multiplies \(\zeta^{\tilde{a}_i}\) by the accumulator and both of those values are committed. \RoKoko does not support this relation directly.
We use the standard remedy of \Spartan~\cite{C:Setty20} and collect all \(\CMux\) equations into one table \(M A = L\), with \(M\) the factor \(\zeta^{\tilde{a}_i} - 1\), \(A\) the accumulator and \(L = \mat{G}_\bs \vec{u}_i - \boldsymbol{\rho}_i\). The equality holds if and only if the polynomial \(\widetilde{M}\widetilde{A} - \widetilde{L}\) of their multilinear extensions vanishes on the Boolean hypercube, which a zero-check sumcheck tests. At the end of the sumcheck, the prover sends \(\widetilde{M}\), \(\widetilde{A}\) and \(\widetilde{L}\) at a random point, each of them is linear in committed values, so each becomes a claim that \RoKoko supports.

\paragraph{Batching across bootstrappings.}
So far we looked at one bootstrapping and, in the model of computation we consider, the verifier efficiency is constrained by the need to read (and operate on) the bootstrapping key $\bk$, which is asymptotically no cheaper than execution of one bootstrapping. The verifier efficiency comes from batching, i.e.\ from combining the claims over multiple bootstrappings in such a way that the verification efficiency is almost not impacted by the growth in the bootstrapping steps \cref{chal:batch}. We batch in the standard way: the linear claims of \RoKoko and the zero-check sumcheck both combine across bootstrappings by a structured linear combination. Structured weights impact the verification only logarithmically as the verifier itself does not need to materialise the complete batched linear relations.
 
\paragraph{Wiring.}
Wiring is the set of constraints relating bootstrappings with each other, which turns the correctness of individual bootstrappings into the correctness of a complete program. Our verifier is as succinct as the \emph{description} of the executed program. We illustrate that with two extreme situations. If the program consists of unstructured connections between the bootstrappings, the verifier must at least read the constraints and express those as a set of linear claims across various regions of computation trace.\footnote{In our work, we deliberately do not consider any notion of preprocessing and we leave it to the future work.} However, programs in practice rarely lack structure. In the simplest case, one can imagine repetitive application of the same map. Then, the output \(\vec{c}^{\mathsf{out}}_\nu\) of bootstrapping \(\nu\) is the input \(\vec{c}^{\mathsf{in}}_{\nu+1}\) of the next one, and for a program of \(T\) bootstrappings the wiring constraints are the linear claims \(\vec{c}^{\mathsf{in}}_{\nu+1} - \vec{c}^{\mathsf{out}}_\nu = \veczero\) for \(\nu \in [T-1]\), which batch into one structured linear constraint. With a random challenge \(\vec{r}\) and the multilinear polynomial \(\eq(\vec{r}, \nu)\) in \(\vec{r}\) that is \(1\) at the bit string \(\vec{r} = \nu\) and \(0\) at all others (\cref{sec:tour-sumcheck}), the batched claim is
\[
  \textstyle\sum_{\nu \in [T-1]} \eq(\vec{r}, \nu) \bigl(\vec{c}^{\mathsf{in}}_{\nu+1} - \vec{c}^{\mathsf{out}}_\nu\bigr) = \veczero.
\]
Its weights are \(\eq(\vec{r}, \cdot)\) on the outputs and the same weights shifted by one position on the inputs. The multilinear extensions of both are evaluated with \(O(\log T)\) operations, so the verifier checks the wiring of all \(T\) bootstrappings without writing down the \(T\) constraints. 
\paragraph{Applications.}
A functional bootstrapping evaluates only a small lookup table on a few-bit message, so applications compose many of them into multi-digit circuits. As our running example, we take the confidential token transfers of ERC-7984~\cite{ERC7984} (\cref{sec:transfer}). Balances and amounts stay encrypted, and an off-chain evaluator computes each transfer homomorphically. With \ourwork, the evaluator attaches a proof to the new balances, and only proved ciphertexts are decrypted. A transfer between 64-bit balances, written in \(32\) digits of base \(4\), amounts to about \(128\) bootstrappings with a structured wiring.

\subsection{Related Work}\label{sec:related}

\paragraph{Proofs of bootstrapping.}
Prior proofs of bootstrapping either emulate the ring in a prime field or pay heavily for working over it. The systems of~\cite{CCS:ThiWal25} and \HasteBoots~\cite{EPRINT:LLZHXT25} emulate the ring arithmetic of \TFHE over a prime field, an overhead described in the survey of~\cite{ViaKnaHit23}, and range-check every digit with bit decompositions or lookups. The folding scheme of~\cite{EPRINT:DeoThi26} and the Ring R1CS proof of~\cite{EPRINT:HLMZ24} work over the ring. The first gets smaller proofs at the price of a much slower prover and verifier, and the second has a prover quadratic in the circuit and provides no implementation.

\paragraph{Ring-native proofs without bootstrapping.}
Proving directly over the ring avoids emulation, as the \CKKS systems of~\cite{C:CCCFGS25,AC:CCCFGS26}, \Rinocchio~\cite{JC:GanNitSor23} and the lattice-based argument of~\cite{CiC:ABPS24a} show. These systems prove levelled computations, with modulus and key switching at most. The argument of~\cite{CiC:ABPS24a} supports bootstrapping only in principle and is not succinct. \Rinocchio and~\cite{CiC:ABPS24a} have a designated verifier, and earlier systems based on homomorphic hashing cover low-degree or levelled computations~\cite{CCS:FioGenPas14,PKC:FioNitPoi20,PKC:BCFK21}.

\paragraph{Proofs under encryption.}
\HELIOPOLIS~\cite{AC:ACGS24} and the works of~\cite{C:GarGoeWan24,CiC:GBKSV25,CCS:ZWLXDF25,EPRINT:PLFT25} compute the proof under encryption. \HELIOPOLIS handles bootstrapping of exact schemes in this way, but the proof is a ciphertext, so only the holder of the decryption key can verify it. Since the verifier decrypts ciphertexts chosen by the prover, these proofs under encryption (HE-IOPs) are also vulnerable to reaction attacks~\cite{EPRINT:BCKL26}, in which a malicious prover learns about the decryption key from whether the verifier accepts.

\paragraph{Encoding-based verification.}
\VERITAS~\cite{CCS:CKPTH24} attempts to avoid proofs altogether. It adds redundancy to the plaintexts, which the client checks after decryption with its secret key. Its encodings were later broken~\cite{AC:CheJan25}: a malicious server recovers the secret redundancy under encryption and modifies the result without being detected.

\section{Preliminaries}\label{sec:prelim}\label{sec:notation}

For \(n \in \NN\), \([n] \coloneqq \{0, \ldots, n-1\}\).
For \(x \in \QQ\), \(\round{x} \coloneqq \lfloor x + 1/2 \rfloor\).
If an \(\pcassert\) statement fails in an experiment or in one of its oracles, the experiment outputs \(0\).
Every algorithm implicitly receives \(\secparam\).
All logarithms have base \(2\).

\(\ring = \ZZ[\zeta] \cong \ZZ[X]/\langle X^\varphi + 1\rangle\) is the ring of integers of the cyclotomic field of conductor \(\conductor \ge 4\), a power of two, and degree \(\varphi = \conductor/2\), with \(\zeta\) a primitive \(\conductor\)-th root of unity.
For \(q' \in \NN\), \(\ring_{q'} \coloneqq \ring / q'\ring\), and \(\ZZ_{q'}\) is identified with \(\ZZ \cap [-q'/2, q'/2)\), the range of \(x \bmod^{\pm} q'\), while \(x \bmod q' \in [0, q')\).
\(\cf \colon \ring \to \ZZ^{\varphi}\) is the coefficient embedding, \(\cf(x) = (\cf_i(x))_{i \in [\varphi]}\) with \(x = \sum_{i \in [\varphi]} \cf_i(x) \cdot \zeta^i\), extended to vectors by concatenation.
Each element of \(\ring_{q'}\) is identified with its unique representative \(x \in \ring\) with \(\cf(x) \in \ZZ_{q'}^{\varphi}\), and \(\cf\) is defined on \(\ring_{q'}\) through this representative.
\(\cf_0(x)\) is the constant coefficient, applied entrywise to vectors.
For \(x \in \ring\) and \(\vec{x} \in \ring^m\), \(\norm{x}_p \coloneqq \norm{\cf(x)}_p\) and \(\norm{\vec{x}}_p \coloneqq \norm{\cf(\vec{x})}_p\), and \(\norm{\cdot} \coloneqq \norm{\cdot}_2\).
For \(x \in \ring\), \(\bar{x}\) is the image of \(x\) under the automorphism \(\zeta \mapsto \zeta^{-1}\), applied entrywise to vectors.

For digit bases \(\vec{B} = (B_0, \ldots, B_{\ell-1})\) and a cutoff \(B_\rho\), all powers of two with \(B_j \ge 2\) and \(B_\rho \ge 1\), the gadget vector is \(\gvec_{\vec{B},B_\rho} \coloneqq (g_0, \ldots, g_{\ell-1})^\tr\) with \(g_j \coloneqq B_\rho \prod_{j < j' < \ell} B_{j'}\), and \(\mat{G}_{\vec{B},B_\rho,m} \coloneqq \mat{I}_m \otimes \gvec_{\vec{B},B_\rho}^\tr\).
For a modulus \(q' \le B_\rho \prod_{j \in [\ell]} B_j\), the \emph{balanced \(B_\rho\)-approximate \(\vec{B}\)-ary decomposition} \(\mat{G}_{\vec{B},B_\rho}^{-1} \colon \ZZ_{q'} \to \ZZ^\ell\) writes \((a + \sum_{j \in [\ell]} g_j B_j/2 + \floor{B_\rho/2}) \bmod q'\) in the mixed radix \((B_\rho, B_{\ell-1}, \ldots, B_0)\) and shifts every digit back.
The decomposition of \(a\) is the digit vector \(\vec{d} = \mat{G}_{\vec{B},B_\rho}^{-1}(a)\), and its \emph{decomposition error} is \(\rho \coloneqq (\inner{\gvec_{\vec{B},B_\rho}}{\vec{d}} - a) \bmod^{\pm} q'\). They satisfy \(\abs{d_j} \le B_j/2\) and \(\abs{\rho} \le B_\rho/2\).
It is applied to \(\ring_{q'}\) coefficient-wise, \(\mat{G}_{\vec{B},B_\rho}^{-1}(x) \coloneqq \sum_{i \in [\varphi]} \mat{G}_{\vec{B},B_\rho}^{-1}(\cf_i(x)) \cdot \zeta^i \in \ring^\ell\), and to vectors entrywise, so that \(\mat{G}_{\vec{B},B_\rho,m} \cdot \mat{G}_{\vec{B},B_\rho}^{-1}(\vec{x}) - \boldsymbol{\rho} = \vec{x} \bmod q'\) with \(\norm{\boldsymbol{\rho}}_\infty \le B_\rho/2\) for \(\vec{x} \in \ring_{q'}^m\).
For \(B_\rho = 1\), the error is \(0\), and \(\mat{G}_{\vec{B},B_\rho}^{-1}\) is the exact \emph{balanced \(\vec{B}\)-ary decomposition}.
For \(\vec{B} = (B, \ldots, B)\), we call the decomposition \(B\)-ary.

\subsection{Succinct Non-Interactive Arguments of Knowledge (SNARK)}\label{sec:snark}

A relation \(\Xi\) is a set of tuples \((\pubparam, \stmt, \wit)\), each consisting of public parameters \(\pubparam\), a statement \(\stmt\), and a witness \(\wit\), together with a PPT algorithm \(\pubparam \gets \Xi.\Setup(\secparam)\) and a statement space \(\stmtspace\) that contains the statement of every tuple in \(\Xi\).
For a relation \(\Xi_b\), we write \(\stmtspace_b\) for its statement space, and we assume that \(\bot \notin \stmtspace_b\).
Formally, \(\Xi = (\Xi_\secpar)_{\secpar \in \NN}\) and \(\stmtspace = (\stmtspace_\secpar)_{\secpar \in \NN}\) are families, and we drop \(\secpar\) where it is clear from context.
We also write \(\Xi(\pubparam, \stmt, \wit) = 1\) if \((\pubparam, \stmt, \wit) \in \Xi\) and \(\Xi(\pubparam, \stmt, \wit) = 0\) otherwise.
When \(\Xi\) is given as pseudocode computing \(\Xi(\pubparam, \stmt, \wit)\), a failed \(\pcparse\) or \(\pcassert\) outputs \(0\), and, unless stated otherwise, the statement space consists of the statements that pass the checks not involving the witness.

A relation \(\Xi\) is efficiently decidable if there exists a polynomial \(p\) such that, for every \(\secpar\) and every \(\pubparam \in \Xi.\Setup(\secparam)\), whether a tuple \((\pubparam, \stmt, \wit)\) lies in \(\Xi\) can be decided in time \(p(\secpar, \abs{\stmt} + \abs{\wit})\).
It is an NP relation if, moreover, every tuple in \(\Xi\) has \(\abs{\wit} \leq p(\secpar, \abs{\stmt})\).

\begin{definition}[Non-interactive argument]\label{def:narg}
  Let \(\Xi\) be an NP relation.
  A non-interactive argument (NARG) \(\Pi\) for \(\Xi\) consists of PPT algorithms \(\pi \gets \Pi.\Prove(\pubparam, \stmt, \wit)\), which outputs a proof \(\pi\) for public parameters \(\pubparam\), a statement \(\stmt\) and a witness \(\wit\), and \(b \gets \Pi.\verify(\pubparam, \stmt, \pi)\), which outputs a bit \(b \in \bin\).
\end{definition}

\begin{definition}[Completeness]\label{def:narg-completeness}
  A NARG \(\Pi\) for \(\Xi\) has completeness error \(\epsilon_{\mathsf{c}}\) if, for every \(\secpar\), every \(\pubparam \in \Xi.\Setup(\secparam)\), and every \((\pubparam, \stmt, \wit) \in \Xi\), it holds that
  \[
    \prob{\Pi.\verify(\pubparam, \stmt, \pi) = 1} \geq 1 - \epsilon_{\mathsf{c}}(\secpar),
  \]
  where \(\pi \gets \Pi.\Prove(\pubparam, \stmt, \wit)\), and the probability is over the coins of \(\Pi.\Prove\) and \(\Pi.\verify\).
  We say that \(\Pi\) is complete if \(\epsilon_{\mathsf{c}}\) is negligible in \(\secpar\).
\end{definition}

\begin{definition}[Knowledge soundness]\label{def:narg-ks}
  Let \(\cZ\) be a PPT algorithm that on input \(\secparam\) outputs an auxiliary input \(\aux\) and an oracle state \(\mathsf{st}\), and let \(\cO\) be a PPT algorithm that on input \(\mathsf{st}\) and a query outputs an answer and an updated state.
  Let \(\kappa\) and \(t_\ext\) be functions of \(\secpar\) and a running time \(t\).
  A NARG \(\Pi\) for \(\Xi\) is knowledge sound for \((\cZ, \cO)\) with knowledge error \(\kappa\) and extraction time \(t_\ext\) if, for every adversary \(\adv\) running in time at most \(t\), there exists an extractor \(\ext\) running in time at most \(t_\ext(\secpar, t)\) such that
  \[
    \prob{\Exp\mhyphen\mathsf{KS}_{\Pi,\adv,\ext,\cZ,\cO}(\secparam) = 1} \leq \kappa(\secpar, t),
  \]
  with \(\Exp\mhyphen\mathsf{KS}_{\Pi,\adv,\ext,\cZ,\cO}\) defined in \cref{fig:narg-ks}.
  \(\Pi\) is knowledge sound for \((\cZ, \cO)\) if this holds for some \(\kappa\) and \(t_\ext\) such that, for every polynomial \(t\), \(t_\ext(\secpar, t(\secpar))\) is polynomial and \(\kappa(\secpar, t(\secpar))\) is negligible.
  \(\Pi\) is knowledge sound if it is knowledge sound for the \(\cZ\) with empty outputs and the \(\cO\) with empty answers.
\end{definition}

\begin{figure}[tp]
  \centering
  \begin{pcvstack}[boxed]
    \procedurepair{%
    \procedure[mode=text]{$\Exp\mhyphen\mathsf{KS}_{\Pi,\adv,\ext,\cZ,\cO}(\secparam)$}
    {
      \(\pubparam \gets \Xi.\Setup(\secparam)\);\;
      \((\aux, \mathsf{st}) \gets \cZ(\secparam)\);\;
      \(\rho \getsr \bin^{r(\secpar)}\) \\
      \((\stmt, \pi) \coloneqq \adv^{\cO\oracle}(\pubparam, \aux; \rho)\);\;
      \(\vec{o} \coloneqq\) answers of \(\cO\oracle\) to \(\adv\) \\
      \(\wit \gets \ext^{\cO\oracle}(\pubparam, \aux, \rho, \vec{o})\);\;
      \(b \gets \Pi.\verify(\pubparam, \stmt, \pi)\) \\
      \pcreturn \(b = 1 \land \stmt \in \stmtspace \land (\pubparam, \stmt, \wit) \notin \Xi\)
    }}{%
    \procedure[mode=text]{$\cO\oracle(m)$}
    {
      \((a, \mathsf{st}) \gets \cO(\mathsf{st}, m)\) \\
      \pcreturn \(a\)
    }}
  \end{pcvstack}
  \caption{Knowledge-soundness experiment for a NARG (\cref{def:narg-ks}).}
  \label{fig:narg-ks}
\end{figure}

\begin{definition}[Succinctness]\label{def:narg-succinct}
  A NARG \(\Pi\) for \(\Xi\) is succinct if there exists a polynomial \(p\) such that the following holds for every \(\secpar\), every \(\pubparam \in \Xi.\Setup(\secparam)\), and every \((\pubparam, \stmt, \wit) \in \Xi\).
  Let \(n \coloneqq \abs{\stmt} + \abs{\wit} + 1\).
  \begin{itemize}
    \item Every output of \(\Pi.\Prove(\pubparam, \stmt, \wit)\) has length at most \(p(\secpar, \log n)\).
    \item For every string \(\pi\), \(\Pi.\verify(\pubparam, \stmt, \pi)\) runs in time at most \((\abs{\stmt} + 1) \cdot p(\secpar, \log n)\).
  \end{itemize}
\end{definition}

\begin{definition}[SNARK]\label{def:snark}
  A NARG for an NP relation \(\Xi\) that is complete, knowledge sound, and succinct is called a succinct non-interactive argument of knowledge (SNARK) for \(\Xi\).
\end{definition}

\subsection{Reductions of Knowledge (RoK)}\label{sec:rok}

\begin{definition}[Reduction of knowledge {\cite{C:KotPar23,AC:KLNO24}}]\label{def:rok}
  Let \(\Xi_0\) and \(\Xi_1\) be relations with the same setup, \(\Xi_0.\Setup = \Xi_1.\Setup\), and let \(k\) and \(C_1, \ldots, C_k\) be functions of \(\secpar\), the public parameters and the input statement, where each \(C_i\) is a non-empty finite set.
  A \(k\)-round RoK from \(\Xi_0\) to \(\Xi_1\) with challenge sets \(C_1, \ldots, C_k\), written \(\Pi = (\prover, \verifier) \colon \Xi_0 \to \Xi_1\), is a public-coin interactive protocol between a PPT prover \(\prover\) and a PPT verifier \(\verifier\) with the following syntax.
  \begin{description}
    \item[$(\stmt_1, \wit_1) \gets \langle \prover(\wit_0), \verifier \rangle(\pubparam, \stmt_0)$:]
    On common input public parameters \(\pubparam\) and a statement \(\stmt_0\), and with \(\prover\) additionally given a witness \(\wit_0\), \(\prover\) sends a message \(m_0\), and for \(i = 1, \ldots, k\), \(\verifier\) sends a challenge \(c_i \getsr C_i\) and \(\prover\) replies with a message \(m_i\).
    On the transcript \(\tau \coloneqq (m_0, c_1, m_1, \ldots, c_k, m_k)\), \(\verifier\) deterministically outputs a statement \(\stmt_1 \coloneqq \verifier(\pubparam, \stmt_0, \tau)\), possibly \(\bot\), with \(\stmt_1 \in \stmtspace_1 \cup \{\bot\}\) whenever \(\stmt_0 \in \stmtspace_0\), and \(\prover\) outputs a witness \(\wit_1\).
  \end{description}
  A transcript of \(\Pi\) is any tuple \((m_0, c_1, m_1, \ldots, c_k, m_k)\) of strings \(m_i\) and challenges \(c_i \in C_i\).
\end{definition}

\begin{definition}[Correctness]\label{def:rok-correctness}
  A RoK \(\Pi \colon \Xi_0 \to \Xi_1\) has correctness error \(\gamma\), and is perfectly correct if \(\gamma = 0\), if, for every \(\secpar\), every \(\pubparam \in \Xi_0.\Setup(\secparam)\), and every \((\pubparam, \stmt_0, \wit_0) \in \Xi_0\),
  \[
    \prob{(\pubparam, \stmt_1, \wit_1) \in \Xi_1} \geq 1 - \gamma(\secpar),
  \]
  where \((\stmt_1, \wit_1) \gets \langle \prover(\wit_0), \verifier \rangle(\pubparam, \stmt_0)\).
\end{definition}

In the following, a prover \(\prover^*\) for a RoK is a deterministic, not necessarily efficient algorithm that plays the role of the prover and finally outputs a witness.
An extractor \(\ext^{\prover^*}\) has black-box rewinding access to \(\prover^*\), each answer of \(\prover^*\) counts as one step of \(\ext\), and probabilities and expectations are over the coins of \(\ext\) and of the verifier.

\begin{definition}[Knowledge soundness]\label{def:rok-ks}
  Let \(\Pi \colon \Xi_0 \to \Xi_1\) be a RoK, let \(\Xi_0^{\mathsf{KS}}\) and \(\Xi_1^{\mathsf{KS}}\) be efficiently decidable relations with setup \(\Xi_0.\Setup\) and statement spaces \(\stmtspace_0\) and \(\stmtspace_1\), respectively, and let \(\kappa\), \(K\), and \(t\) be functions of \(\secpar\), the public parameters and the statement.
  \(\Pi\) is knowledge sound from \(\Xi_0^{\mathsf{KS}}\) to \(\Xi_1^{\mathsf{KS}}\) with knowledge error \(\kappa\), extraction overhead \(K\), and extraction time \(t\) if there exists an extractor \(\ext\) such that the following holds for every \(\secpar\), every \(\pubparam \in \Xi_0.\Setup(\secparam)\), every \(\stmt_0 \in \stmtspace_0\), and every prover \(\prover^*\).
  \begin{itemize}
    \item \(\ext^{\prover^*}(\pubparam, \stmt_0)\) runs \(\prover^*\) to completion at most \(K\) times and runs in time at most \(t\), both in expectation.
    \item It holds that
    \[
      \prob{(\pubparam, \stmt_0, \wit_0) \in \Xi_0^{\mathsf{KS}}} \geq \prob{(\pubparam, \stmt_1, \wit_1) \in \Xi_1^{\mathsf{KS}}} - \kappa,
    \]
    with \(\wit_0 \gets \ext^{\prover^*}(\pubparam, \stmt_0)\), \((\stmt_1, \wit_1) \gets \langle \prover^*, \verifier \rangle(\pubparam, \stmt_0)\).
  \end{itemize}
  If \(\Xi_0^{\mathsf{KS}} = \Xi_0\) and \(\Xi_1^{\mathsf{KS}} = \Xi_1\), we omit them.
\end{definition}

\begin{remark}[Fiat--Shamir heuristic]\label{rem:rok-fs}
  A RoK \(\Pi \colon \Xi_0 \to \Xi_1\) that is knowledge sound from \(\Xi_0^{\mathsf{KS}}\) to \(\Xi_1^{\mathsf{KS}}\) induces a proof of knowledge for \(\Xi_0^{\mathsf{KS}}\), in which the prover also sends \(\wit_1\) and the verifier accepts the transcript \(\tau\) and \(\wit_1\) iff \(\stmt_0 \in \stmtspace_0\) and \((\pubparam, \verifier(\pubparam, \stmt_0, \tau), \wit_1) \in \Xi_1^{\mathsf{KS}}\)~\cite[Def.~9 (ePrint)]{AC:KLNO24}.
  We assume heuristically that its Fiat--Shamir transform, a NARG for \(\Xi_0^{\mathsf{KS}}\), is knowledge sound for the \((\cZ, \cO)\) to which we apply it when the knowledge error of \(\Pi\) is negligible.
  For \(\mu\) rounds of challenges and \(Q\) random oracle queries, the general bound on the knowledge error of the transform is about \(Q^\mu\) times that of \(\Pi\), and this is almost tight for some protocols~\cite[Sec.~1.1]{TCC:AttFehKlo22}.
\end{remark}
\Cref{lem:rok-composition} refines the sequential composition theorem of~\cite[Thm.~5]{C:KotPar23}, which is stated for expected polynomial-time provers with negligible knowledge error and a constant number of compositions, by an explicit knowledge error, extraction overhead and extraction time.
\begin{lemma}[Sequential composition]\label{lem:rok-composition}
  Let \(\Pi_1 \colon \Xi_0 \to \Xi_1\) and \(\Pi_2 \colon \Xi_1 \to \Xi_2\) be RoKs, and let \(\Pi \coloneqq \Pi_2 \circ \Pi_1 \colon \Xi_0 \to \Xi_2\) be their sequential composition, which runs \(\Pi_1\) and then \(\Pi_2\) on the statement and witness output by \(\Pi_1\), sending the last message of \(\Pi_1\) together with the first message of \(\Pi_2\), and outputs \(\bot\) if \(\verifier_1\) does.
  Let \(t_{\verifier_1}\), a function of \(\secpar\), the public parameters and the statement, bound the running time of \(\verifier_1\) on every transcript.
  \begin{enumerate}
    \item If \(\Pi_1\) and \(\Pi_2\) have correctness errors \(\gamma_1\) and \(\gamma_2\), then \(\Pi\) has correctness error \(\gamma_1 + \gamma_2\).
    \item If \(\Pi_i\) is knowledge sound from \(\Xi_{i-1}^{\mathsf{KS}}\) to \(\Xi_i^{\mathsf{KS}}\) with knowledge error \(\kappa_i\), extraction overhead \(K_i\) and extraction time \(t_i\) for \(i \in \set{1,2}\), then \(\Pi\) is knowledge sound from \(\Xi_0^{\mathsf{KS}}\) to \(\Xi_2^{\mathsf{KS}}\) with knowledge error \(\kappa_1 + \kappa_2\), extraction overhead \(K_1 \cdot K_2\), and extraction time \(t_1 + K_1 \cdot (t_2 + t_{\verifier_1} + 1)\), where a transcript table lookup or insertion counts one operation.
  \end{enumerate}
  If \(\kappa_2\), \(K_2\) and \(t_2\) depend on the statement, as \cref{def:rok-ks} allows, item~2 holds with them replaced by their suprema \(\kappa_2^*\), \(K_2^*\) and \(t_2^*\) (provided they are finite) over the statements \(\verifier_1(\pubparam, \stmt_0, \tau_1) \neq \bot\), where \(\tau_1\) ranges over the transcripts of \(\Pi_1\).
\end{lemma}
\begin{proof}
  The verifier of \(\Pi\) outputs \(\bot\) or the output of \(\verifier_2\), which lies in \(\stmtspace_2 \cup \{\bot\}\) by \cref{def:rok}, so \(\Pi\) is a RoK from \(\Xi_0\) to \(\Xi_2\).
  For (1), fix \((\pubparam, \stmt_0, \wit_0) \in \Xi_0\).
  By correctness of \(\Pi_1\), the statement \(\stmt_1\) and the witness \(\wit_1\) computed in \(\Pi\) satisfy \((\pubparam, \stmt_1, \wit_1) \in \Xi_1\) except with probability at most \(\gamma_1\), and then \(\stmt_1 \neq \bot\) since \(\bot \notin \stmtspace_1\).
  Then the parties run \(\Pi_2\) on \((\pubparam, \stmt_1)\) with fresh challenges, so by correctness of \(\Pi_2\) the outputs lie in \(\Xi_2\) except with probability at most \(\gamma_2\), and a union bound gives \(\gamma_1 + \gamma_2\).

  For (2), fix \(\secpar\), \(\pubparam \in \Xi_0.\Setup(\secparam)\), \(\stmt_0 \in \stmtspace_0\) and a prover \(\prover^*\) for \(\Pi\), and call a run of a prover complete if its final witness is obtained.
  For challenges \(\vec{c} = (c_1, \ldots, c_{k_1})\) of \(\Pi_1\), let \(\tau_1(\vec{c})\) be the transcript of \(\Pi_1\) that \(\prover^*\) produces on \(\vec{c}\), whose last message is the \(\Pi_1\) component of the reply of \(\prover^*\) to \(c_{k_1}\); its other component is the first message of \(\Pi_2\).
  Let \(\stmt_1(\vec{c}) \coloneqq \verifier_1(\pubparam, \stmt_0, \tau_1(\vec{c}))\), which lies in \(\stmtspace_1 \cup \{\bot\}\) by \cref{def:rok}, and, for \(\stmt_1(\vec{c}) \neq \bot\), let \(\prover^*_{\vec{c}}\) be the prover for \(\Pi_2\) that sends this other component as its first message and then continues \(\prover^*\) after \(\vec{c}\).
  For a function \(\rho\) that maps every \(\vec{c}\) to coins of \(\ext_2\), let \(\prover^{**}_\rho\) be the deterministic prover for \(\Pi_1\) that answers as \(\prover^*\) without the \(\Pi_2\) component and, at the end of a run on \(\vec{c}\), outputs \(\wit_1 \coloneqq \ext_2^{\prover^*_{\vec{c}}}(\pubparam, \stmt_1(\vec{c}); \rho(\vec{c}))\) if \(\stmt_1(\vec{c}) \neq \bot\), and \(\bot\) otherwise.
  The extractor \(\ext\) of \(\Pi\) runs \(\ext_1^{\prover^{**}_\rho}(\pubparam, \stmt_0)\) for a uniformly random \(\rho\), which it samples lazily. It answers every query of \(\ext_1\) by a query to \(\prover^*\), runs \(\ext_2\) with fresh coins when a run on some \(\vec{c}\) first completes, and stores \(\wit_1\) for later complete runs on \(\vec{c}\).

  Let \(p_2(\vec{c})\) be the probability over the challenges of \(\Pi_2\) that \(\langle \prover^*_{\vec{c}}, \verifier_2 \rangle(\pubparam, \stmt_1(\vec{c}))\) outputs a tuple in \(\Xi_2^{\mathsf{KS}}\), with \(p_2(\vec{c}) \coloneqq 0\) if \(\stmt_1(\vec{c}) = \bot\).
  The verifier of \(\Pi\) outputs \(\bot\) when \(\stmt_1(\vec{c}) = \bot\), and \(\bot\) lies in no statement space, so the probability \(p\) that \(\langle \prover^*, \verifier \rangle(\pubparam, \stmt_0)\) outputs a tuple in \(\Xi_2^{\mathsf{KS}}\) is the expectation of \(p_2(\vec{c})\).
  For every \(\vec{c}\), knowledge soundness of \(\Pi_2\), applied to \(\stmt_1(\vec{c})\) and \(\prover^*_{\vec{c}}\), shows that \((\pubparam, \stmt_1(\vec{c}), \wit_1) \in \Xi_1^{\mathsf{KS}}\) with probability at least \(p_2(\vec{c}) - \kappa_2\) over \(\rho\).
  Averaged over \(\rho\), \(\langle \prover^{**}_\rho, \verifier_1 \rangle(\pubparam, \stmt_0)\) therefore outputs a tuple in \(\Xi_1^{\mathsf{KS}}\) with probability at least \(p - \kappa_2\), and knowledge soundness of \(\Pi_1\), applied to every \(\prover^{**}_\rho\) and averaged over \(\rho\), shows that \(\ext\) outputs a witness \(\wit_0\) with \((\pubparam, \stmt_0, \wit_0) \in \Xi_0^{\mathsf{KS}}\) with probability at least \(p - \kappa_1 - \kappa_2\).

  The simulation of \(\prover^{**}_\rho\) stops at the reply of \(\prover^*\) to \(c_{k_1}\), so every complete run of \(\prover^*\) by \(\ext\) is a complete run of some \(\prover^*_{\vec{c}}\) by \(\ext_2\) in the computation of a new \(\wit_1\).
  Let \(M\) be the number of complete runs of \(\prover^{**}_\rho\) by \(\ext_1\). For \(j \in [M]\), let \(N_j\) be the number of complete runs of \(\prover^*\) during the run with index \(j\), with \(N_j = 0\) for a stored \(\vec{c}\), and let \(\mathcal{F}_j\) be the history of \(\ext\) up to the completion of that run, which determines its \(\vec{c}\).
  The event \(M > j\) lies in \(\mathcal{F}_j\), and \(\ext_2\) uses fresh coins, so \(\mathbb{E}[N_j \mid \mathcal{F}_j] \le K_2\), and \(\mathbb{E}[\sum_{j \in [M]} N_j] \le K_2 \cdot \mathbb{E}[M] \le K_1 \cdot K_2\).
  In the same way, \(\ext\) answers every query of \(\ext_1\) by one query to \(\prover^*\) and spends, per complete run of \(\prover^{**}_\rho\), at most \(t_{\verifier_1}\) to compute \(\stmt_1(\vec{c})\), expected time \(t_2\) in \(\ext_2\) (including its coins), and one table operation (lookup or insertion), so its expected time is at most \(t_1 + K_1 \cdot (t_2 + t_{\verifier_1} + 1)\).
  \qed
\end{proof}

\subsection{Fully Homomorphic Encryption}\label{sec:FHE}

\begin{definition}[FHE]\label{def:FHE}
  A fully homomorphic encryption (FHE) scheme \FHE for an efficiently decidable message space \(\cM\), an efficiently decidable ciphertext space \(\cC\) whose elements have size \(c(\secpar)\) for a polynomial \(c \geq 1\), and an efficiently decidable class \(\cF\) of function descriptions, all of which may depend on \(\secpar\), where each \(f \in \cF\) describes a function \(f\colon \cM^\ell \to \cM^{\ell'}\) where \(\ell = \nin(f)\) and \(\ell' = \nout(f) \geq 1\), with \(\ell + \ell' \le \abs{f}\), are computable in time \(\bigO{\abs{f} + 1}\), with \(f_t(x_0, \ldots, x_{\ell-1})\) its output \(t \in [\ell']\), consists of PPT algorithms \((\kgen, \enc, \Eval, \dec)\) with the following syntax.

  \begin{description}
    \item[$(\pk, \sk) \gets \kgen(\secparam)$:]
    Key generation outputs a public key \(\pk\) and a secret key \(\sk\).
    \item[$\ct \gets \enc(\pk, x)$:]
    Encryption maps a message \(x \in \cM\) to a ciphertext \(\ct \in \cC\).
    \item[{$(\ct'_t)_{t \in [\ell']} \mathrel{\coloneqq} \Eval(\pk, f, (\ct_i)_{i \in [\ell]})$:}]
    Evaluation is deterministic and maps \(f \in \cF\) and \((\ct_i)_{i \in [\ell]} \in \cC^\ell\), where \(\ell = \nin(f)\), to \((\ct'_t)_{t \in [\ell']} \in \cC^{\ell'}\), where \(\ell' = \nout(f)\).
    \item[$x' \gets \dec(\sk, \ct)$:]
    Decryption maps \(\sk\) and \(\ct\) to some \(x'\), and decrypts a tuple of ciphertexts component-wise.
  \end{description}
\end{definition}

\begin{figure}[tp]
  \centering
  \begin{pchstack}[boxed]
    {}
    \begin{pcvstack}
      \procedure[mode=text]{$\Exp\mhyphen\mathsf{Dec}_{\FHE,\adv}(\secparam)$}
      {
        \((\pk, \sk) \gets \kgen(\secparam)\) \\
        \(x \gets \adv(\pk)\);\; \(\ct \gets \enc(\pk, x)\) \\
        \pcreturn \(x \in \cM \land \dec(\sk, \ct) \neq x\)
      }
      \pcvspace
      \procedure[mode=text]{$\enc\oracle(x)$}
      {
        \(\ct \gets \enc(\pk, x)\) \\
        append \((x, \ct)\) to \(Q\);\;
        \pcreturn \(\ct\)
      }
    \end{pcvstack}
    \pchspace[2em]
    \procedure[mode=text]{$\Exp\mhyphen\mathsf{Corr}_{\FHE,\adv}(\secparam)$}
    {
      \(\pubparam \gets \Xi.\Setup(\secparam)\);\; \(Q \coloneqq ()\) \\
      \((\pk, \sk) \gets \kgen(\secparam)\) \\
      \((f, (x_i, \ct_i)_{i \in [\ell]}, (\ct'_t)_{t \in [\ell']}, \wit)\) \\
      \t \(\gets \adv^{\enc\oracle}(\pubparam, \pk)\) \\
      \(\stmt \coloneqq ((\pk, f), (\ct_i)_{i \in [\ell]}, (\ct'_t)_{t \in [\ell']})\) \\
      \pcreturn \((\pubparam, \stmt, \wit) \in \Xi\) \\
      \t \(\land\, \dec(\sk, (\ct'_t)_{t \in [\ell']}) \neq f(x_0, \ldots, x_{\ell-1})\) \\
      \t \(\land\, \forall i \colon x_i \in \cM \land (x_i, \ct_i) \in Q\)
    }
  \end{pchstack}
  \caption{Correctness experiments for FHE (\cref{def:FHE-correctness}).}
  \label{fig:FHE-correctness}
\end{figure}

\begin{definition}[$\Xi$-Correctness]\label{def:FHE-correctness}
  Let \(\Xi\) be an NP relation with statements \(\stmt = ((\pk, f), (\ct_i)_{i \in [\ell]}, (\ct'_t)_{t \in [\ell']})\), whose statement space consists of those with \(f \in \cF\) and \(((\ct_i)_{i \in [\ell]}, (\ct'_t)_{t \in [\ell']}) \in \cC^{\nin(f)} \times \cC^{\nout(f)}\). Consider \cref{fig:FHE-correctness}, and let \(\epsilon_{\mathsf{corr}}\) be a function of \(\secpar\) and a running time \(t\). \(\FHE\) is \(\Xi\)-correct with correctness error \(\epsilon_{\mathsf{corr}}\) if:
  \begin{itemize}
    \item \(\prob{\Exp\mhyphen\mathsf{Dec}_{\FHE,\adv}(\secparam) = 1} \leq \negl\) for every PPT adversary \(\adv\),
    \item for all \(\pubparam \in \Xi.\Setup(\secparam)\), \((\pk, \sk) \in \kgen(\secparam)\), \(f \in \cF\), \(x_i \in \cM\) and \(\ct_i \in \enc(\pk, x_i)\) for \(i \in [\nin(f)]\), we have \((\pubparam,\allowbreak ((\pk, f),\allowbreak (\ct_i)_{i \in [\ell]},\allowbreak \Eval(\pk, f, (\ct_i)_{i \in [\ell]})),\allowbreak \emptystring) \in \Xi\),
    \item \(\prob{\Exp\mhyphen\mathsf{Corr}_{\FHE,\adv}(\secparam) = 1} \leq \epsilon_{\mathsf{corr}}(\secpar, t)\) for every adversary \(\adv\) running in time at most \(t\).
  \end{itemize}
  \(\FHE\) is \(\Xi\)-correct if this holds for some \(\epsilon_{\mathsf{corr}}\) with \(\epsilon_{\mathsf{corr}}(\secpar, t(\secpar))\) negligible for every polynomial \(t\), and perfectly \(\Xi\)-correct if the first probability above is \(0\) and \(\epsilon_{\mathsf{corr}} = 0\).
  Let the exact relation \(\Xi^{=}\) have the trivial setup, this statement space, and the tuples \((\pubparam, ((\pk, f), (\ct_i)_{i \in [\ell]}, (\ct'_t)_{t \in [\ell']}), \emptystring)\) with \((\ct'_t)_{t \in [\ell']} = \Eval(\pk, f, (\ct_i)_{i \in [\ell]})\).
  \FHE is correct if it is \(\Xi^{=}\)-correct.\footnote{This is single-hop correctness, in which \(f\) is chosen after seeing \(\pk\) and the input ciphertexts. We do not consider multi-hop correctness in this work, since our vFHE scheme only has single-hop soundness (\cref{def:vFHE-soundness}).}
\end{definition}

Recall the standard notion of IND-CPA security for FHE.

\begin{definition}[IND-CPA]\label{def:FHE-ind-cpa}
  An FHE scheme \(\FHE\) is said to be IND-CPA secure if, for any PPT \(\adv\), it holds that \(\Adv_{\FHE,\adv}^{\INDCPA}(\secpar) \leq \negl\), where
  \[
    \Adv_{\FHE,\adv}^{\INDCPA}(\secpar) \coloneqq
    \abs{
      \prob{\Exp_{\FHE,\adv}^0(\secparam) = 1}
        -
        \prob{\Exp_{\FHE,\adv}^1(\secparam) = 1}
    }
  \]
  with \(\Exp_{\FHE,\adv}^b\) defined in \cref{fig:FHE-ind-cpa}.
\end{definition}

\begin{figure}[tp]
  \centering
  \begin{pchstack}[boxed]
    {}
    \procedure[mode=text]{$\Exp_{\FHE,\adv}^b(\secparam)$}
    {
      \((\pk, \sk) \gets \kgen(\secparam)\) \\
      \(\Lquery \coloneqq \emptyset\) \\
      \(b' \gets \adv^{\Chal\oracle}(\pk)\) \\
      \pcreturn \(b'\)
    }
    \pchspace[5em]
    \procedure[mode=text]{$\Chal\oracle(\id,x_0,x_1)$}
    {
      \pcif \(\Lquery[\id] = \emptyset\) \pcthen \\
      \t \(\ct \gets \enc(\pk,x_b)\) \\
      \t \(\Lquery[\id] \coloneqq \ct\) \\
      \pcreturn \(\Lquery[\id]\)
    }
  \end{pchstack}
  \caption{IND-CPA experiment $\Exp_{\FHE,\adv}^b(\secparam)$ for FHE (\cref{def:FHE-ind-cpa}).}
  \label{fig:FHE-ind-cpa}
\end{figure}

\subsection{Multilinear Extensions and the Sumcheck Protocol}\label{sec:tour-sumcheck}
For \(\vecX = (X_i)_{i \in [m]}\) and \(\vecY = (Y_i)_{i \in [m]}\), let \(\eq(\vecX, \vecY) \coloneqq \prod_{i \in [m]} \bigl(X_i Y_i + (1 - X_i)(1 - Y_i)\bigr)\), which on bit strings is \(1\) if \(\vecX = \vecY\) and \(0\) otherwise.
The multilinear extension of \(\vec{y}\) of length \(2^m\), read as a function on \(\bin^m\), is \(\widetilde{y}(\vecX) = \mathsf{MLE}[\vec{y}](\vecX) \coloneqq \sum_{\vec{b} \in \bin^m} y_{\vec{b}} \, \eq(\vecX, \vec{b})\), the unique polynomial of degree at most \(1\) in each variable that agrees with \(\vec{y}\) on \(\bin^m\)~\cite[Lem.~3.6, Fact~3.5]{Thaler23}.
An evaluation \(\widetilde{y}(\vec{r})\) is the inner product of \(\vec{y}\) with the tensor product \(\bigotimes_{i \in [m]} (1 - r_i, r_i)\), up to the order of the factors, and all \(\eq(\vec{r}, \vec{b})\) take \(O(2^m)\) field operations~\cite[Lem.~3.8 and its proof]{Thaler23}.
The sumcheck protocol~\cite{JACM:LFKN92} for \(\sum_{\vec{b} \in \bin^m} g(\vec{b}) = H\), with \(g\) of degree at most \(d\) in each of its \(m\) variables over a field \(\FF\), ends with one evaluation of \(g\) at a random point and has soundness error at most \(md/\abs{\FF}\)~\cite[Prop.~4.1]{Thaler23}.
In a \emph{zero-check} for \(g(\vec{b}) = 0\) for every \(\vec{b} \in \bin^m\), the parties run it on \(\sum_{\vec{b} \in \bin^m} \eq(\boldsymbol{\upsilon}, \vec{b}) g(\vec{b}) = 0\) for a uniform \(\boldsymbol{\upsilon} \in \FF^m\), and a violation yields a false sum claim except with probability at most \(m/\abs{\FF}\). The subsequent sumcheck contributes at most \(m(d+1)/\abs{\FF}\) additional error~\cite[Secs.~8.2.1.3~\&~8.4.2]{Thaler23}.

\subsection{Slots}\label{sec:tour-slots}
As \(q\) is an odd prime (\cref{sec:tfhe}), it does not divide \(\conductor\). Let \(\mathfrak{e}\) be the multiplicative order of \(q\) modulo \(\conductor\).
Then \(X^\varphi + 1\) factors modulo \(q\) into \(\varphi/\mathfrak{e}\) irreducible factors of degree \(\mathfrak{e}\), and \(\ring_q \cong (\FF_{q^{\mathfrak{e}}})^{\varphi/\mathfrak{e}}\), whose components we call \emph{slots}~\cite[Sec.~2.1]{EPRINT:KLOT25}, \cite[Sec.~3.1]{KLNOT26}.
For \(\conductor \ge 8\), \((\ZZ/\conductor\ZZ)^\times\) has exponent \(\varphi/2\), so \(\mathfrak{e} \le \varphi/2\) and \(\ring_q\) has at least two slots and zero divisors.
An element of \(\ring_q\) is zero exactly when it is zero in every slot, and a uniform element of \(\ring_q\) has independent uniform slot components.

\section{Verifiable FHE}\label{sec:vfhe}

\subsection{Definition}\label{sec:defs}

\begin{definition}[Verifiable FHE]\label{def:vFHE}
  A verifiable FHE (vFHE) scheme \vFHE for a message space \(\cM\) and a class \(\cF\) of function descriptions consists of PPT algorithms \((\kgen, \enc, \Eval, \dec, \verify)\) and a deterministic polynomial-time algorithm \(\Evalct\), where \(\FHE \coloneqq (\kgen, \enc, \Evalct, \dec)\) is an FHE scheme for \(\cM\) and \(\cF\) (\cref{def:FHE}) and the other algorithms are as follows.

  \begin{description}
    \item[{$((\ct'_t)_{t \in [\ell']}, \pi) \gets \Eval(\pk, f, (\ct_i)_{i \in [\ell]})$:}]
    The evaluation algorithm, on input the public key \(\pk\), a function description \(f \in \cF\), and ciphertexts \((\ct_i)_{i \in [\ell]}\), where \(\ell = \nin(f)\), outputs evaluated ciphertexts \((\ct'_t)_{t \in [\ell']}\), where \(\ell' = \nout(f)\), and a proof \(\pi\).
    The first output of \(\Eval\) is independent of its coins, and we write it as \(\Evalct(\pk, f, (\ct_i)_{i \in [\ell]})\).
    \item[{$b \gets \verify(\pk, f, (\ct_i)_{i \in [\ell]}, (\ct'_t)_{t \in [\ell']}, \pi)$:}]
    The verification algorithm, on input the public key \(\pk\), a function description \(f \in \cF\), ciphertexts \((\ct_i)_{i \in [\ell]}\), evaluated ciphertexts \((\ct'_t)_{t \in [\ell']}\), and a proof \(\pi\), outputs a bit \(b \in \{0,1\}\).
  \end{description}
  \vFHE is correct, resp.\ IND-CPA secure, if \FHE is correct, resp.\ IND-CPA secure (\cref{def:FHE-correctness,def:FHE-ind-cpa}).
\end{definition}

\begin{definition}[Completeness]\label{def:vFHE-completeness}
  A vFHE scheme \vFHE has completeness error \(\epsilon_{\mathsf{c}}\) if, for any (possibly unbounded) adversary \(\adv\), it holds that \(\prob{\Exp\mhyphen\mathsf{Compl}_{\vFHE,\adv}(\secparam) = 1} \leq \epsilon_{\mathsf{c}}(\secpar)\), with \(\Exp\mhyphen\mathsf{Compl}_{\vFHE,\adv}\) defined in \cref{fig:vFHE-games}.
  We say that \vFHE is complete if \(\epsilon_{\mathsf{c}}\) is negligible in \(\secpar\).
\end{definition}

\begin{definition}[Soundness]\label{def:vFHE-soundness}
  A vFHE scheme \vFHE has soundness error \(\epsilon_{\mathsf{s}}\), a function of \(\secpar\) and a running time \(t\), if, for any adversary \(\adv\) running in time at most \(t\), it holds that \(\prob{\Exp\mhyphen\mathsf{Sound}_{\vFHE,\adv}(\secparam) = 1} \leq \epsilon_{\mathsf{s}}(\secpar, t)\), with \(\Exp\mhyphen\mathsf{Sound}_{\vFHE,\adv}\) defined in \cref{fig:vFHE-games}.
  We say that \vFHE is sound if it has a soundness error \(\epsilon_{\mathsf{s}}\) with \(\epsilon_{\mathsf{s}}(\secpar, t(\secpar))\) negligible for every polynomial \(t\).
\end{definition}

\begin{definition}[Succinct verification]\label{def:vFHE-succinct-verification}
  A vFHE scheme \vFHE has succinct verification if there exists a polynomial \(v\) such that the following holds for any \(\secpar\), any \((\pk, \sk) \in \kgen(\secparam)\), any \(f \in \cF\), and any ciphertexts \((\ct_i)_{i \in [\ell]}\) such that each \(\ct_i \in \enc(\pk, x_i)\) for some \(x_i \in \cM\), where \(\ell = \nin(f)\).
  Let \((\ct'_t)_{t \in [\ell']} \coloneqq \Evalct(\pk, f, (\ct_i)_{i \in [\ell]})\), let \(T\) be the running time of this evaluation, and let \(n \coloneqq \sum_{i \in [\ell]} \abs{\ct_i} + \sum_{t \in [\ell']} \abs{\ct'_t}\).
  \begin{itemize}
    \item Any proof \(\pi\) output by \(\Eval\) on input \(\pk\), \(f\), and \((\ct_i)_{i \in [\ell]}\) satisfies \(\abs{\pi} \leq v(\secpar, \log\abs{f}, \log T)\).
    \item For every string \(\pi\), \(\verify\) on input \(\pk\), \(f\), \((\ct_i)_{i \in [\ell]}\), \((\ct'_t)_{t \in [\ell']}\), and \(\pi\) runs in time at most \((\abs{f} + n + 1) \cdot v(\secpar, \log\abs{f}, \log T)\).
  \end{itemize}
\end{definition}

\begin{figure}[tp]
  \centering
  \begin{pcvstack}[boxed]
    \procedure[mode=text]{$\Exp\mhyphen\mathsf{Compl}_{\vFHE,\adv}(\secparam)$}
    {
      \((\pk, \sk) \gets \kgen(\secparam)\);\;
      \((f, (x_i)_{i \in [\ell]}) \gets \adv(\pk, \sk)\) \\
      \pcassert \(f \in \cF \land \nin(f) = \ell \land \forall i \in [\ell] \colon x_i \in \cM\) \\
      \(\ell' \coloneqq \nout(f)\);\;
      \pcfor \(i \in [\ell]\) \pcdo\, \(\ct_i \gets \enc(\pk, x_i)\) \\
      \(((\ct'_t)_{t \in [\ell']}, \pi) \gets \Eval(\pk, f, (\ct_i)_{i \in [\ell]})\) \\
      \(b \gets \verify(\pk, f, (\ct_i)_{i \in [\ell]}, (\ct'_t)_{t \in [\ell']}, \pi)\);\;
      \pcreturn \(b = 0\)
    }
    \pcvspace
    \procedure[mode=text]{$\Exp\mhyphen\mathsf{Sound}_{\vFHE,\adv}(\secparam)$}
    {
      \((\pk, \sk) \gets \kgen(\secparam)\);\;
      \(L \coloneqq ()\) \\
      \((f, (j_i)_{i \in [\ell]}, (\ct'_t)_{t \in [\ell']}, \pi) \gets \adv^{\enc\oracle}(\pk)\) \\
      \pcassert \(f \in \cF \land \nin(f) = \ell \land \nout(f) = \ell' \land \forall i \in [\ell] \colon j_i \in [\abs{L}]\) \\
      \pcfor \(i \in [\ell]\) \pcdo\, \((\ct_i, x_i) \coloneqq L[j_i]\) \\
      \(b \gets \verify(\pk, f, (\ct_i)_{i \in [\ell]}, (\ct'_t)_{t \in [\ell']}, \pi)\) \\
      \pcreturn \(b = 1 \land \dec(\sk, (\ct'_t)_{t \in [\ell']}) \neq f(x_0, \ldots, x_{\ell-1})\)
    }
    \pcvspace
    \procedure[mode=text]{$\enc\oracle(x)$}
    {
      \pcassert \(x \in \cM\);\;
      \(\ct \gets \enc(\pk, x)\);\;
      append \((\ct, x)\) to \(L\);\;
      \pcreturn \(\ct\)
    }
  \end{pcvstack}
  \caption{Completeness and soundness experiments for vFHE.}
  \label{fig:vFHE-games}
\end{figure}

\subsection{Construction}\label{sec:construction}

Let \(\FHE = (\kgen, \enc, \Eval, \dec)\) be an FHE scheme for a message space \(\cM\), a ciphertext space \(\cC\), and a class \(\cF\) of function descriptions (\cref{def:FHE}) that is \(\Xi\)-correct for a relation \(\Xi\) (\cref{def:FHE-correctness}).
Let \(\Pi = (\Prove, \verify)\) be a NARG for \(\Xi\) (\cref{def:narg}).
Let \(\Eval^{\Xi}\) be a deterministic polynomial-time algorithm that, on input \(\pk\), \(f\) and \((\ct_i)_{i \in [\ell]}\), outputs ciphertexts \((\ct'_t)_{t \in [\ell']}\), where \(\ell' = \nout(f)\), and a witness \(\wit\) such that \((\pubparam, ((\pk, f), (\ct_i)_{i \in [\ell]}, (\ct'_t)_{t \in [\ell']}), \wit) \in \Xi\) whenever \(\pubparam \in \Xi.\Setup(\secparam)\), \((\pk, \sk) \in \kgen(\secparam)\), \(f \in \cF\), and \(\ct_i \in \enc(\pk, x_i)\) with \(x_i \in \cM\), and such that \((\ct'_t)_{t \in [\ell']} \in \cC^{\ell'}\) for every \(f \in \cF\) and \((\ct_i)_{i \in [\ell]} \in \cC^{\nin(f)}\).
For example, \(\Eval^{\Xi}\) may output \(\Eval(\pk, f, (\ct_i)_{i \in [\ell]})\) and the empty witness, by \(\Xi\)-correctness.
\Cref{fig:vfhe-construction} defines \(\vFHE\) (\cref{def:vFHE}). We prove \cref{thm:vfhe-correctness,thm:vfhe-completeness,thm:vfhe-soundness,thm:vfhe-succinct-verification} in \cref{app:construction}.

\begin{figure}[tp]
  \centering
  \begin{pcvstack}[boxed]
    \procedure[mode=text]{$\vFHE.\kgen(\secparam)$}{
      \(\pubparam \gets \Xi.\Setup(\secparam)\);\;
      \((\pk, \sk) \gets \FHE.\kgen(\secparam)\);\;
      \pcreturn \(((\pubparam, \pk), \sk)\)
    }
    \pcvspace
    \begin{pchstack}
      \procedure[mode=text]{$\vFHE.\enc((\pubparam, \pk), x)$}{
        \pcreturn \(\FHE.\enc(\pk, x)\)
      }
      \pchspace[4em]
      \procedure[mode=text]{$\vFHE.\dec(\sk, \ct)$}{
        \pcreturn \(\FHE.\dec(\sk, \ct)\)
      }
    \end{pchstack}
    \pcvspace
    \begin{pcvstack}
      \procedure[mode=text]{$\vFHE.\Eval((\pubparam, \pk), f, (\ct_i)_{i \in [\ell]})$}{
        \(((\ct'_t)_{t \in [\ell']}, \wit) \coloneqq \Eval^{\Xi}(\pk, f, (\ct_i)_{i \in [\ell]})\) \\
        \(\pi \gets \Pi.\Prove(\pubparam, ((\pk, f), (\ct_i)_{i \in [\ell]}, (\ct'_t)_{t \in [\ell']}), \wit)\) \\
        \pcreturn \(((\ct'_t)_{t \in [\ell']}, \pi)\)
      }
      \pcvspace
      \procedure[mode=text]{$\vFHE.\verify((\pubparam, \pk), f, (\ct_i)_{i \in [\ell]}, (\ct'_t)_{t \in [\ell']}, \pi)$}{
        \pcif \(((\ct_i)_{i \in [\ell]}, (\ct'_t)_{t \in [\ell']}) \notin \cC^{\nin(f)} \times \cC^{\nout(f)}\) \pcthen \pcreturn \(0\) \\
        \pcreturn \(\Pi.\verify(\pubparam, ((\pk, f), (\ct_i)_{i \in [\ell]}, (\ct'_t)_{t \in [\ell']}), \pi)\)
      }
    \end{pcvstack}
  \end{pcvstack}
  \caption{The vFHE scheme \(\vFHE\), with public key \((\pubparam, \pk)\), from a \(\Xi\)-correct FHE scheme \(\FHE\), an evaluator \(\Eval^{\Xi}\), and a NARG \(\Pi\) for \(\Xi\).}
  \label{fig:vfhe-construction}
\end{figure}

\begin{theorem}[Correctness and IND-CPA security]\label{thm:vfhe-correctness}
  If \(\FHE\) is \(\Xi\)-correct, then \(\vFHE\) is correct.
  If \(\FHE\) is IND-CPA secure, then so is \(\vFHE\).
\end{theorem}

\begin{theorem}[Completeness]\label{thm:vfhe-completeness}
  If \(\Pi\) has completeness error \(\epsilon_{\mathsf{c}}\) on the tuples of \(\Xi\) output by \(\Eval^{\Xi}\), then \(\vFHE\) has completeness error \(\epsilon_{\mathsf{c}}\).
\end{theorem}

\begin{theorem}[Soundness]\label{thm:vfhe-soundness}
  Let \(\cZ_\FHE\) run \((\pk, \sk) \gets \FHE.\kgen(\secparam)\) and output \(\aux = \mathsf{st} = \pk\), and let \(\cO_\FHE(\pk, x) \coloneqq (\FHE.\enc(\pk, x), \pk)\).
  If \(\FHE\) is \(\Xi\)-correct with correctness error \(\epsilon_{\mathsf{corr}}\) and \(\Pi\) is knowledge sound for \((\cZ_\FHE, \cO_\FHE)\) with knowledge error \(\kappa\) and extraction time \(t_\ext\), then \(\vFHE\) has soundness error
  \[
    \epsilon_{\mathsf{s}}(\secpar, t) = \kappa(\secpar, t') + \epsilon_{\mathsf{corr}}\bigl(\secpar, t' + t_\ext(\secpar, t')\bigr),
  \]
  where \(t'\) is \(t\) plus the time to check that the encryption queries of a time-\(t\) adversary lie in \(\cM\).
  In particular, if \(\FHE\) is \(\Xi\)-correct and \(\Pi\) is knowledge sound for \((\cZ_\FHE, \cO_\FHE)\), then \(\vFHE\) is sound.
\end{theorem}

\begin{theorem}[Succinct verification]\label{thm:vfhe-succinct-verification}
  If \(\Pi\) is succinct, then \(\vFHE\) has succinct verification.
\end{theorem}

\subsection{Proofs of the Construction Theorems}\label{app:proofs}\label{app:construction}
\begin{proof}[Proof of \cref{thm:vfhe-correctness}]
  IND-CPA security follows, since \(\vFHE\) encrypts as \(\FHE\) and a reduction can sample \(\pubparam\) itself.
  For correctness, we turn an adversary \(\adv\) breaking the correctness of \(\vFHE\) into an adversary \(\bdv\) breaking the \(\Xi\)-correctness of \(\FHE\).
  The first two conditions transfer directly.
  For the third, \(\vFHE\) evaluates by running \(\Eval^{\Xi}\) and keeping its ciphertexts \((\ct'_t)_{t \in [\ell']}\).
  On input \(\pubparam^*\) and \(\pk\), \(\bdv\) samples \(\pubparam \gets \Xi.\Setup(\secparam)\) and runs \(\adv\) on the public key \((\pubparam, \pk)\), forwarding the encryption queries of \(\adv\) to its own oracle.
  If \(\adv\) wins, its \((\ct'_t)_{t \in [\ell']}\) are the output of \(\Eval^{\Xi}\) on oracle answers, and one of them decrypts wrongly.
  \(\bdv\) reruns \(\Eval^{\Xi}\) to get the witness \(\wit\), which is valid for every \(\pubparam \in \Xi.\Setup(\secparam)\), including \(\pubparam^*\), so \(\bdv\) wins whenever \(\adv\) wins.
  \qed
\end{proof}

\begin{proof}[Proof of \cref{thm:vfhe-completeness}]
  Consider the completeness experiment for any choice of keys, function \(f\), and fresh ciphertexts \(\ct_i\).
  By the assumption on \(\Eval^{\Xi}\), the input ciphertexts \((\ct_i)_{i \in [\ell]}\) and the evaluated ciphertexts \((\ct'_t)_{t \in [\ell']}\) form, with \((\pk, f)\), a statement of \(\Xi\), with the witness \(\wit\) output by \(\Eval^{\Xi}\).
  So all these ciphertexts lie in \(\cC\), and \(\vFHE.\verify\) runs \(\Pi.\verify\) on this statement and the honest proof \(\pi\).
  By completeness of \(\Pi\), it rejects with probability at most \(\epsilon_{\mathsf{c}}(\secpar)\).
  \qed
\end{proof}

\begin{proof}[Proof of \cref{thm:vfhe-soundness}]
  Let \(\adv\) be an adversary against soundness running in time at most \(t\).
  Suppose that \(\adv\) wins.
  It then outputs a function \(f\), pointers to ciphertexts \(\ct_i\) of messages \(x_i\) produced by the encryption oracle, evaluated ciphertexts \((\ct'_t)_{t \in [\ell']}\), and a proof \(\pi\).
  Moreover, \(\pi\) is accepted by \(\Pi.\verify\) for the statement \(\stmt \coloneqq ((\pk, f), (\ct_i)_{i \in [\ell]}, (\ct'_t)_{t \in [\ell']})\), but \((\ct'_t)_{t \in [\ell']}\) does not decrypt to \(f(x_0, \ldots, x_{\ell-1})\).
  We first construct an adversary \(\bdv\) against knowledge soundness of \(\Pi\) for \((\cZ_\FHE, \cO_\FHE)\).
  On input \(\pubparam\) and \(\aux = \pk\), \(\bdv\) runs \(\adv\) on the public key \((\pubparam, \pk)\).
  It answers an encryption query \(x\) of \(\adv\) by its own oracle if \(x \in \cM\), and aborts otherwise.
  It then outputs the statement \(\stmt\) and the proof \(\pi\), and runs in time at most \(t'\).
  Let \(\ext\) be the extractor for \(\bdv\), running in time at most \(t_\ext(\secpar, t')\), which on input \(\pubparam\), \(\pk\), the random tape \(\rho\) of \(\bdv\) and the oracle answers \(\vec{o}\) to \(\bdv\), and with access to the oracle, outputs a witness \(\wit\).
  If \(\adv\) wins, then \(\stmt\) lies in the statement space and \(\Pi.\verify\) accepts.
  So by knowledge soundness, the probability that \(\adv\) wins and \(\wit\) is not a valid witness for \(\stmt\) is at most \(\kappa(\secpar, t')\).

  We then construct an adversary \(\cdv\) against the third condition of \(\Xi\)-correctness.
  On input \(\pubparam\) and \(\pk\), \(\cdv\) runs \(\bdv\) on \((\pubparam, \pk)\) and a uniform tape \(\rho\), and then \(\ext\) on \((\pubparam, \pk, \rho, \vec{o})\), answering the queries of both by its own oracle.
  Its oracle answers as \(\cO_\FHE\) does, so these runs are distributed as in the knowledge-soundness experiment.
  \(\cdv\) outputs \(f\), the pairs \((x_i, \ct_i)\), \((\ct'_t)_{t \in [\ell']}\), and the extracted witness \(\wit\).
  Each \((x_i, \ct_i)\) is a query of \(\cdv\) with its answer, and \(x_i \in \cM\) by the check of \(\bdv\).
  Thus \(\cdv\), which runs in time at most \(t' + t_\ext(\secpar, t')\), wins whenever \(\adv\) wins with a valid \(\wit\), which happens with probability at most \(\epsilon_{\mathsf{corr}}(\secpar, t' + t_\ext(\secpar, t'))\).
  Adding the two bounds gives \(\epsilon_{\mathsf{s}}\).
  \qed
\end{proof}

\begin{proof}[Proof of \cref{thm:vfhe-succinct-verification}]
  By the assumption on \(\Eval^{\Xi}\), an honest evaluation yields a statement \(\stmt = ((\pk, f), (\ct_i)_{i \in [\ell]}, (\ct'_t)_{t \in [\ell']})\) of \(\Xi\) with a witness \(\wit\), so succinctness of \(\Pi\) applies to it.
  Since ciphertexts have size \(c(\secpar)\) and \(\ell + \ell' \le \abs{f}\) (\cref{def:FHE}), \(n \le \abs{f} c(\secpar)\), so, as \(\FHE.\kgen\) is PPT, \(\stmt\) has size \(\poly[\secpar] \cdot (\abs{f} + 1)\), and \(\wit\) has size polynomial in \(\secpar\) and \(\abs{f}\), since \(\Eval^{\Xi}\) runs in polynomial time.
  The logarithms of all these quantities are therefore \(\bigO{\log \secpar + \log \abs{f}}\).

  The proof is a proof of \(\Pi\), so by succinctness of \(\Pi\) its size is polynomial in \(\secpar\) and \(\log \abs{f}\), and \(\Pi.\verify\) runs in time \((\abs{f} + n + 1) \cdot \poly[\secpar, \log \abs{f}]\).
  Besides running \(\Pi.\verify\), \(\vFHE.\verify\) computes \(\nin(f) = \ell\) and \(\nout(f) = \ell'\) in time \(\bigO{\abs{f} + 1}\) (\cref{def:FHE}) and checks that \(\ell + \ell'\) ciphertexts of size \(c(\secpar)\) lie in \(\cC\), in time \((n + 1) \cdot \poly[\secpar]\).
  \qed
\end{proof}

\section{Instantiation of vFHE}\label{sec:instantiation}

\subsection{TFHE}\label{sec:tfhe}

\paragraph{Parameters.}
The parameters \(\partfhe(\secpar)\) of TFHE are the conductor \(\conductor\) of the ring \(\ring\) of degree \(\varphi\) (\cref{sec:notation}), \(k, n, q, p \in \NN\) with \(q\) an odd prime and \(p \ge 2\) a power of two dividing \(\conductor\), the number \(N_\ek \in \NN\) of encryptions of \(0\) in the encryption key, digit bases \(\vec{B}_{\mathtt{x}} = (B_{\mathtt{x},0}, \ldots, B_{\mathtt{x},\ell_{\mathtt{x}}-1})\) and cutoffs \(B_{\rho,\mathtt{x}}\) as in \cref{sec:notation} with \(q \le B_{\rho,\mathtt{x}} \prod_{j \in [\ell_{\mathtt{x}}]} B_{\mathtt{x},j}\) for \(\mathtt{x} \in \{\bs, \ks, \pks\}\), key distributions \(\cD_{\vec{s}}\) over \(\bin^n\) and \(\cD_{\vec{z}}\) over \(\{\vec{z} \in \ring^k : \cf(\vec{z}) \in \{-1, 0, 1\}^{k\varphi}\}\), noise distributions \(\chi\) and \(\chi_\ks\) over \(\ring\), the latter for the key-switching key, and public shifts \(h_{\mathsf{m}}, h_{\mathsf{b}} \in \ZZ\) of the modulus switch.
For \(\mathtt{x} \in \{\bs, \ks, \pks\}\), write \(\gvec_{\mathtt{x}} \coloneqq \gvec_{\vec{B}_{\mathtt{x}}, B_{\rho,\mathtt{x}}}\) and \(\mat{G}_{\mathtt{x}}^{-1} \coloneqq \mat{G}_{\vec{B}_{\mathtt{x}}, B_{\rho,\mathtt{x}}}^{-1}\), and \(\mat{G}_\bs \coloneqq \mat{G}_{\vec{B}_\bs, B_{\rho,\bs}, k+1}\).
Write \(\Delta \coloneqq \round{q/p}\) and \(\delta \coloneqq \Delta - q/p\), so \(\abs{\delta} \le 1/2\), \(k_s \coloneqq \ceil{n / \varphi}\), \(T_q \coloneqq \ceil{\log q}\) and \(\delta_{\mathtt{ms}} \coloneqq \conductor (2^{T_q} - q)/2^{T_q}\), and let \(\bar{\sigma}_h \coloneqq \max_{w \in \mathcal{H}} \abs{\conductor (h_{\mathsf{b}} - w h_{\mathsf{m}})/q + (w - 1)/2}\), where \(\mathcal{H}\) is the set of Hamming weights of the keys in the support of \(\cD_{\vec{s}}\) (\(\mathcal{H} = \{0, \ldots, n\}\) for \(\cD_{\vec{s}}\) uniform over \(\bin^n\)).

We require \(T_q \ge \log \conductor\) so that \(\ModSwitch\) can take the top \(\log \conductor\) bits.

\paragraph{Ciphertexts and keys.}
TFHE uses the LWE, MLWE and MGSW ciphertexts of \cref{tab:tfhe-objects}, where \(\mat{Z}_j\) is column \(j\) of \(\mat{Z}\), and \(\MLWE{m,q} \coloneqq \ring_q^m \times \ring_q\) under any key \(\vec{y} \in \ring^m\).
A key pair (\cref{tab:tfhe-keys}) consists of \(\sk = (\vec{s}, \vec{z})\) with \(\cf(\vec{z}) \in \{-1, 0, 1\}^{k\varphi}\) and \(\pk = (\ek, \bk, \ksk, \pck)\), where \(\ksk\) switches from \(\vec{z}\) to \(\vec{s}' \in \ring^{k_s}\) with \(\cf(\vec{s}') = (\vec{s}, \veczero)\), and \(\pck\) from \(\vec{s}\), read as \(n\) elements of \(\ZZ \subset \ring\), to \(\vec{z}\).
Sums over the indices of a key range over the index sets of \cref{tab:tfhe-keys}.
A message \(x \in \ZZ_p\), represented in \([-p/2, p/2)\), is encoded as \(\Delta \cdot x \in \ZZ_q\) in the constant coefficient of the phase of an MLWE ciphertext under \(\vec{z}\).

\begin{table}[tp]
  \centering
  \setlength{\tabcolsep}{4pt}
  \caption{Ciphertext types of \(\TFHE\).}
  \label{tab:tfhe-objects}
  \begin{tabular}{@{}ll@{}}
    \toprule
    Type & Space and encryptions of \(x\) with noise \(e\) under its key \\
    \midrule
    LWE & \(\ct = (\vec{a}, b) \in \LWE{n,q} \coloneqq \ZZ_q^n \times \ZZ_q\) \\
    & \(\ct \in \LWE{\vec{s}}(x; e)\) if \(\phase_{\vec{s}}(\ct) \coloneqq b - \inner{\vec{a}}{\vec{s}} = x + e\) \\
    \addlinespace
    MLWE & \(\vec{c} = (\vec{a}, b) \in \MLWE{k,q} \coloneqq \ring_q^k \times \ring_q\) \\
    & \(\vec{c} \in \MLWE{\vec{z}}(x; e)\) if \(\phase_{\vec{z}}(\vec{c}) \coloneqq b - \inner{\vec{a}}{\vec{z}} = x + e\) \\
    \addlinespace
    MGSW & \(\mat{C} \in \MGSW{k,q} \coloneqq \ring_q^{(k+1) \times (k+1)\ell_\bs}\) \\
    & \(\mat{C} \in \MGSW{\vec{z}}(x; \vec{e})\) if \(\mat{C} = \mat{Z} + x \mat{G}_\bs\), \(\mat{Z}_j \in \MLWE{\vec{z}}(0; e_j)\) \\
    \bottomrule
  \end{tabular}
\end{table}

\begin{table}[tp]
  \centering
  \setlength{\tabcolsep}{4pt}
  \caption{Keys of \(\TFHE\).}
  \label{tab:tfhe-keys}
  \begin{tabular}{@{}lr@{\({}\in{}\)}ll@{}}
    \toprule
    Key & \multicolumn{2}{l}{Component} & Indices \\
    \midrule
    LWE & \(\vec{s}\) & \(\bin^n\) & \\
    MLWE & \(\vec{z}\) & \(\ring^k\) & \\
    Encryption & \(\ek_i\) & \(\MLWE{\vec{z}}(0; e_i)\) & \(i \in [N_\ek]\) \\
    Bootstrapping & \(\bk_i\) & \(\MGSW{\vec{z}}(s_i; \vec{e}^{\bk}_i)\) & \(i \in [n]\) \\
    Key-switch & \(\ksk_{i,l}\) & \(\MLWE{\vec{s}'}(z_i (\gvec_\ks)_l; e_{i,l})\) & \(i \in [k]\), \(l \in [\ell_\ks]\) \\
    Packing & \(\pck_{i,l}\) & \(\MLWE{\vec{z}}(s_i (\gvec_\pks)_l; e^{\pck}_{i,l})\) & \(i \in [n]\), \(l \in [\ell_\pks]\) \\
    \bottomrule
  \end{tabular}
\end{table}

\subsubsection{The TFHE scheme.}\label{sec:tfhe-scheme}

We recall the subroutines of bootstrapping and key switching in \cref{fig:tfhe}.
A blind rotation rotates the test vector \mbox{\(\testv_f \coloneqq \sum_{j \in [\varphi]} \Delta \cdot f(\round{jp/\conductor}) \cdot \zeta^j \in \ring_q\)} of \(f \colon \ZZ_p \to \ZZ_p\), and for even \(p\), \(f\) is negacyclic if \(f(x + p/2) = -f(x)\) for all \(x \in \ZZ_p\), sum taken in \(\ZZ_p\).

\begin{figure}[tp]
  \centering
  \begin{pcvstack}[boxed]
    \begin{pchstack}
      \procedure[mode=text]{$\mat{C} \extprod \vec{c}$}{
        \pcreturn \(\mat{C} \cdot \mat{G}_\bs^{-1}(\vec{c}) \bmod q\)
      }
      \pchspace[4em]
      \procedure[mode=text]{$\CMux(\mat{C}, \vec{c}_0, \vec{c}_1)$}{
        \pcreturn \(\vec{c}_0 + \mat{C} \extprod (\vec{c}_1 - \vec{c}_0)\)
      }
    \end{pchstack}
    \pcvspace
    \procedure[mode=text]{$\ModSwitch(\ct)$}{
      \pclinecomment{switch an LWE ciphertext under \(\vec{s}\) from \(\ZZ_q\) to \(\ZZ_{\conductor}\), by top bits} \\
      \pcparse \((\vec{a}, b) = \ct \in \LWE{n,q}\) \\
      \pcfor \(i \in [n]\) \pcdo\, \(\tilde{a}_i \coloneqq \tfloor{((a_i + h_{\mathsf{m}}) \bmod q) / 2^{T_q - \log \conductor}}\) \\
      \(\tilde{b} \coloneqq \tfloor{((b + h_{\mathsf{b}}) \bmod q) / 2^{T_q - \log \conductor}}\);\;
      \pcreturn \((\tilde{\vec{a}}, \tilde{b}) \in \ZZ_{\conductor}^{n+1}\)
    }
    \pcvspace
    \procedure[mode=text]{$\SampleExtract(\vec{c})$}{
      \pclinecomment{LWE ciphertext under \(\vec{s}\) of the constant coefficient of \(\vec{c}\) under \(\vec{s}'\)} \\
      \pcparse \((a_0, \ldots, a_{k_s-1}, b) = \vec{c} \in \MLWE{k_s,q}\);\;
      \(b' \coloneqq \cf_0(b)\) \\
      \pcfor \(j \in [k_s]\) \pcdo \\
      \t \(a'_{j\varphi} \coloneqq \cf_0(a_j)\);\;
         \pcfor \(i \in [\varphi] \setminus \{0\}\) \pcdo\, \(a'_{j\varphi+i} \coloneqq -\cf_{\varphi-i}(a_j)\) \\
      \pcreturn \(((a'_i)_{i \in [n]}, b') \in \LWE{n,q}\)
    }
    \pcvspace
    \procedure[mode=text]{$\KeySwitch(K, \vec{c})$}{
      \pclinecomment{\(K = \ksk\colon \vec{z} \to \vec{s}'\) with \((\mat{G}^{-1}_K, \ell_K) = (\mat{G}^{-1}_\ks, \ell_\ks)\), or} \\
      \pclinecomment{\(K = \pck\colon \vec{s} \to \vec{z}\) with \((\mat{G}^{-1}_K, \ell_K) = (\mat{G}^{-1}_\pks, \ell_\pks)\)} \\
      \pcparse \((a_0, \ldots, a_{m-1}, b) = \vec{c} \in \MLWE{m,q}\) \\
      \pcfor \(i \in [m]\) \pcdo\, \(\vec{d}_i \coloneqq \mat{G}_K^{-1}(a_i) \in \ring^{\ell_K}\) \\
      \pcreturn \((\veczero, b) - \sum_{i \in [m]} \sum_{l \in [\ell_K]} d_{i,l} \cdot K_{i,l} \bmod q\)
    }
    \pcvspace
    \procedure[mode=text]{$\BlindRotate(\bk, \vec{v}, \tilde{\ct})$}{
      \pclinecomment{rotate the test vector \(\vec{v}\) under \(\vec{z}\) by the phase of \(\tilde{\ct}\) under \(\vec{s}\)} \\
      \pcparse \((\tilde{\vec{a}}, \tilde{b}) = \tilde{\ct} \in \ZZ_{\conductor}^{n+1}\);\;
      \(\acc_0 \coloneqq \zeta^{-\tilde{b}} \cdot \vec{v} \in \ring_q^{k+1}\) \\
      \pcfor \(i \in [n]\) \pcdo\, \(\acc_{i+1} \coloneqq \CMux(\bk_i, \acc_i, \zeta^{\tilde{a}_i} \cdot \acc_i)\) \\
      \pcreturn \(\acc_n \in \MLWE{k,q}\)
    }
  \end{pcvstack}
  \caption{TFHE functional bootstrapping following~\cite{JC:CGGI20}, and key switching, over the ring \(\ring\) of conductor \(\conductor\).}
  \label{fig:tfhe}
\end{figure}

An arbitrary function can be bootstrapped on \([0, p/2)\)~\cite[Sec.~7 (ePrint)]{EC:DucMic15}.
A negacyclic function can be bootstrapped on all of \(\ZZ_p\), and the following lemma covers the case where \(p\) does not divide \(q\), as for our prime \(q\), so that \(\Delta p \neq q\) and crossing the wrap-around of the test vector costs an error of absolute value at most \(p/2\).

\begin{lemma}[Negacyclic test vectors]\label{lem:testv-negacyclic}
  Let \(p\) be even, and \(g \colon \ZZ_p \to \ZZ_p\) negacyclic, with values represented in \([-p/2, p/2)\).
  For every \(\mu \in \ZZ\), the constant coefficient of \(\zeta^{-\mu} \cdot \testv_g\) is \(\Delta \cdot g(\round{\mu p / \conductor} \bmod p) + \eta\) with \(\eta \in \ZZ\), \(\abs{\eta} \le p/2\).
\end{lemma}
We prove \cref{lem:testv-negacyclic} in \cref{app:tfhe}.

\begin{definition}[TFHE programs]\label{def:tfhe-programs}
  \(\mathsf{Prog}_{\TFHE}\) contains programs \(f = (1^\ell, (I_\tau)_{\tau \in [T]}, (o_t)_{t \in [\ell']})\) with \(\ell, \ell' \geq 1\) and \(T \geq 0\).
  Each wire has one of three types: \(\MLWE{k,q}\) for ciphertexts under \(\vec{z}\), \(\MLWE{k_s,q}\) for ciphertexts under \(\vec{s}'\), which a key switch outputs, and a copy \(\MLWE{k,q}^{\mathsf{tv}}\) of \(\MLWE{k,q}\) for test vectors under \(\vec{z}\), which is kept apart because a bootstrapping reads a test vector and outputs a ciphertext.
  Wires \(0, \ldots, \ell - 1\) are inputs of type \(\MLWE{k,q}\), and instruction \(I_\tau\) defines wire \(\ell + \tau\) from earlier wires \(j, j', j_x < \ell + \tau\) as in \cref{tab:tfhe-instructions}, where \(\vec{w} \in \ZZ^{\ell + \tau}\), \(e \in \ZZ_q\), \(\kappa \in \ZZ\), \(v \in \ring_q\), \(\mathtt{pack}\) takes \(r \geq 1\) pairs \((j_x, u_x)\), \(x \in [r]\), with \(u_x \in \ring\), and \(\mathsf{T} = \MLWE{a,q}\) for \(a \in \set{k, k_s}\).
  The output wires \(o_t \in [\ell + T]\) have type \(\MLWE{k,q}\), and \(f\) has \(\nin(f) = \ell\) and \(\nout(f) = \ell'\).
  For \(\vec{x} \in \ZZ_p^\ell\), the noiseless phases \(\mu_j = \mu_j(\vec{x}) \in \ring_q\) are \(\mu_i \coloneqq \Delta \cdot x_i\) for \(i \in [\ell]\), and \(\mu_{\ell + \tau}\) as in \cref{tab:tfhe-instructions}.
  The program describes the function \(f\) with outputs \(f_t(\vec{x}) \coloneqq \round{p \cdot \cf_0(\mu_{o_t}(\vec{x})) / q} \bmod p\) for \(t \in [\ell']\).
  For \(m \geq 1\), \(\vec{w} \in \ZZ^m\) and a negacyclic \(g \colon \ZZ_p \to \ZZ_p\), the gate program \(\mathsf{gate}(\vec{w}, g)\) has \(m\) inputs, the instructions \((\mathtt{lin}, \vec{w}, 0)\), \((\mathtt{const}, \testv_g)\) and \((\mathtt{bs}, m, m + 1)\), and the output wire \(m + 2\).
\end{definition}

\begin{table}[tp]
  \centering
  \setlength{\tabcolsep}{4pt}
  \caption{Instructions of TFHE programs.}
  \label{tab:tfhe-instructions}
  \begin{tabular}{@{}llll@{}}
    \toprule
    Instruction & Inputs & Output & Phase \(\mu_{\ell + \tau}\) \\
    \midrule
    \((\mathtt{lin}, \vec{w}, e)\) & \(j \colon \mathsf{T}\), \(w_j \neq 0\) & \(\mathsf{T}\) & \(\sum_{j \in [\ell + \tau]} w_j \mu_j + e\) \\
    \((\mathtt{rot}, j, \kappa)\) & \(j \colon \mathsf{T}\) & \(\mathsf{T}\) & \(\zeta^{-\kappa} \mu_j\) \\
    \((\mathtt{const}, v)\) & none & \(\MLWE{k,q}^{\mathsf{tv}}\) & \(v\) \\
    \((\mathtt{pack}, (j_x, u_x))\) & \(j_x \colon \MLWE{k_s,q}\) & \(\MLWE{k,q}^{\mathsf{tv}}\) & \(\sum_{x \in [r]} u_x \cf_0(\mu_{j_x})\) \\
    \((\mathtt{bs}, j, j')\) & \(j \colon \MLWE{k,q}\), & \(\MLWE{k,q}\) & \(\zeta^{-\round{\conductor \cf_0(\mu_j) / q}} \mu_{j'}\) \\
    & \(j' \colon \MLWE{k,q}^{\mathsf{tv}}\) & & \\
    \((\mathtt{ks}, j)\) & \(j \colon \MLWE{k,q}\) & \(\MLWE{k_s,q}\) & \(\mu_j\) \\
    \bottomrule
  \end{tabular}
\end{table}

\begin{definition}[TFHE]\label{def:tfhe-scheme}
  \(\TFHE\) is the FHE scheme given in \cref{fig:tfhe-scheme}, for \(\cM \coloneqq \ZZ_p\), \(\cC \coloneqq \MLWE{k,q}\), and an efficiently decidable class \(\cF \subseteq \mathsf{Prog}_{\TFHE}\) of programs (\cref{def:tfhe-programs}).
\end{definition}

\begin{figure}[!tb]
  \centering
  \small
  \begin{pcvstack}[boxed]
    \pcsetargs{codesize=\small{}}
    \procedure[mode=text]{$\kgen(\secparam)$}{
      \(\vec{s} \gets \cD_{\vec{s}}\);\;
      \(\vec{s}' \coloneqq \cf^{-1}((\vec{s}, \veczero)) \in \ring^{k_s}\);\;
      \(\vec{z} \gets \cD_{\vec{z}}\) \\
      \pcfor \(i \in [N_\ek]\) \pcdo\, \(\ek_i \gets \Enc_{\mathsf{MLWE}}(\vec{z}, 0, \chi)\) \\
      \pcfor \(i \in [n]\) \pcdo\, \(\bk_i \gets \Enc_{\mathsf{MGSW}}(\vec{z}, s_i)\) \\
      \pcfor \((i, l) \in [k] \times [\ell_\ks]\) \pcdo\,
         \(\ksk_{i,l} \gets \Enc_{\mathsf{MLWE}}(\vec{s}', z_i \cdot (\gvec_\ks)_l, \chi_\ks)\) \\
      \pcfor \((i, l) \in [n] \times [\ell_\pks]\) \pcdo\,
         \(\pck_{i,l} \gets \Enc_{\mathsf{MLWE}}(\vec{z}, s_i \cdot (\gvec_\pks)_l, \chi)\) \\
      \pcreturn \((\pk, \sk) \coloneqq ((\ek, \bk, \ksk, \pck), (\vec{s}, \vec{z}))\)
    }
    \pcvspace
    \procedurepair{%
    \procedure[mode=text]{$\Enc_{\mathsf{MLWE}}(\vec{y}, x, \chi_e)$}{
      \pcassert \(\vec{y} \in \ring^m\)\\
      \(\vec{a} \getsr \ring_q^m\);\;
      \(e \gets \chi_e\) \\
      \pcreturn \((\vec{a}, \inner{\vec{a}}{\vec{y}} + x + e) \bmod q\)
    }}{%
    \procedure[mode=text]{$\Enc_{\mathsf{MGSW}}(\vec{z}, x)$}{
      \pcfor \(j \in [(k+1)\ell_\bs]\) \pcdo\, \(\vec{c}_j \gets \Enc_{\mathsf{MLWE}}(\vec{z}, 0, \chi)\) \\
      \(\mat{Z} \coloneqq (\vec{c}_j)_{j \in [(k+1)\ell_\bs]}\)\\
      \pcreturn \(\mat{Z} + x \cdot \mat{G}_\bs \bmod q\)
    }}
    \pcvspace
    \procedurepair{%
    \procedure[mode=text]{$\enc(\pk, x)$}{
      \pcparse \((\ek, \bk, \ksk, \pck) = \pk\);\;
      \(\vec{r} \gets \chi^{N_\ek}\)\\
      \(\vec{e}' \gets \chi^{k+1}\) \\
      \pcreturn \(\textstyle\sum_{i \in [N_\ek]} r_i \cdot \ek_i + \vec{e}' + (\veczero, \Delta \cdot x) \bmod q\)
    }}{%
    \procedure[mode=text]{$\dec(\sk, \ct)$}{
      \pcparse \((\vec{s}, \vec{z}) = \sk\)\\
      \pcreturn \(\round{p \cdot \cf_0(\phase_{\vec{z}}(\ct)) / q} \bmod p\)
    }}
    \pcvspace
    \procedure[mode=text]{$\Eval(\pk, f, (\ct_i)_{i \in [\ell]})$}{
      \pcparse \((\ek, \bk, \ksk, \pck) = \pk\);\;
      \pcparse \((1^\ell, (I_\tau)_{\tau \in [T]}, (o_t)_{t \in [\ell']}) = f\) \\
      \pcfor \(i \in [\ell]\) \pcdo\, \(c_i \coloneqq \ct_i\) \\
      \pcfor \(\tau \in [T]\) \pcdo \\
      \t \pcif \(I_\tau = (\mathtt{lin}, \vec{w}, e)\)\pcthen \(c_{\ell + \tau} \coloneqq \textstyle\sum_{j \colon w_j \neq 0} w_j \cdot c_j + (\veczero, e) \bmod q\) \\
      \t \pcif \(I_\tau = (\mathtt{rot}, j, \kappa)\)\pcthen \(c_{\ell + \tau} \coloneqq \zeta^{-\kappa} \cdot c_j \bmod q\) \\
      \t \pcif \(I_\tau = (\mathtt{const}, v)\)\pcthen \(c_{\ell + \tau} \coloneqq (0, \ldots, 0, v)\) \\
      \t \pcif \(I_\tau = (\mathtt{pack}, (j_x, u_x)_{x \in [r]})\)\pcthen \\
      \t\t \(\vec{c} \coloneqq \textstyle\sum_{x \in [r]} u_x \cdot \SampleExtract(c_{j_x}) \bmod q\) \\
      \t\t \(c_{\ell + \tau} \coloneqq \KeySwitch(\pck, \vec{c})\) \\
      \t \pcif \(I_\tau = (\mathtt{bs}, j, j')\)\pcthen \\
      \t\t \(\tilde{\ct} \coloneqq \ModSwitch(\SampleExtract(\KeySwitch(\ksk, c_j)))\) \\
      \t\t \(c_{\ell + \tau} \coloneqq \BlindRotate(\bk, c_{j'}, \tilde{\ct})\) \\
      \t \pcif \(I_\tau = (\mathtt{ks}, j)\)\pcthen \(c_{\ell + \tau} \coloneqq \KeySwitch(\ksk, c_j)\) \\
      \pcreturn \((c_{o_t})_{t \in [\ell']}\)
    }
  \end{pcvstack}
  \caption{The FHE scheme \(\TFHE\), with public-key encryption in the ring form of~\cite[Section~3 (ePrint)]{RSA:LinPei11}. Subroutines are in \cref{fig:tfhe}.}
  \label{fig:tfhe-scheme}
\end{figure}

\begin{definition}[Module LWE]\label{def:lwe}
  Let \(d, m, q \in \NN\), let \(\cD\) be a distribution over \(\ring^d\) and \(\chi'\) one over \(\ring\), all functions of \(\secpar\), and let \(\mathsf{par} \coloneqq (d, m, q, \cD, \chi')\).
  The advantage of an adversary \(\adv\) is
  \[
    \Adv^{\mathsf{mlwe}}_{\mathsf{par},\adv}(\secpar) \coloneqq
    \abs{
      \prob{\Exp\mhyphen\mathsf{MLWE}^0_{\mathsf{par},\adv}(\secparam) = 1}
        -
        \prob{\Exp\mhyphen\mathsf{MLWE}^1_{\mathsf{par},\adv}(\secparam) = 1}
    },
  \]
  with the experiments in \cref{fig:tfhe-assumptions}, and the module LWE assumption of rank \(d\) for these parameters holds if it is negligible for every PPT \(\adv\).
\end{definition}

\begin{definition}[Circular security of \(\TFHE\) keys]\label{def:tfhe-circ}
  \(\TFHE\) keys are circular secure if \(\Adv^{\mathsf{circ}}_{\TFHE,\adv}(\secpar) \le \negl\) for every PPT \(\adv\), where
  \[
    \Adv^{\mathsf{circ}}_{\TFHE,\adv}(\secpar) \coloneqq
    \abs{
      \prob{\Exp\mhyphen\mathsf{Circ}^0_{\TFHE,\adv}(\secparam) = 1}
        -
        \prob{\Exp\mhyphen\mathsf{Circ}^1_{\TFHE,\adv}(\secparam) = 1}
    },
  \]
  with the experiments in \cref{fig:tfhe-assumptions}.
\end{definition}

\begin{figure}[tp]
  \centering
  \begin{pcvstack}[boxed]
    \procedure[mode=text]{$\Exp\mhyphen\mathsf{MLWE}^b_{\mathsf{par},\adv}(\secparam)$}{
      \(\mat{A} \sample \ring_q^{m \times d}\);\;
      \(\vec{x} \gets \cD\);\;
      \(\vec{e} \gets {\chi'}^m\);\;
      \(\vec{y}_0 \coloneqq \mat{A} \vec{x} + \vec{e} \bmod q\) \\
      \(\vec{y}_1 \sample \ring_q^m\);\;
      \(b' \gets \adv(\mat{A}, \vec{y}_b)\);\;
      \pcreturn \(b'\)
    }
    \pcvspace
    \procedure[mode=text]{$\Exp\mhyphen\mathsf{Circ}^b_{\TFHE,\adv}(\secparam)$}{
      \((\pk, (\vec{s}, \vec{z})) \gets \kgen(\secparam)\);\;
      \(\vec{s}' \coloneqq \cf^{-1}((\vec{s}, \veczero))\) \\
      \pcif \(b = 1\) \pcthen \\
      \t \(\pcfor i \in [n]\) \pcdo\, \(\bk_i \gets \Enc_{\mathsf{MGSW}}(\vec{z}, 0)\) \\
      \t \(\pcfor (i, l) \in [k] \times [\ell_\ks]\) \pcdo\, \(\ksk_{i,l} \gets \Enc_{\mathsf{MLWE}}(\vec{s}', 0, \chi_\ks)\) \\
      \t \(\pcfor (i, l) \in [n] \times [\ell_\pks]\) \pcdo\, \(\pck_{i,l} \gets \Enc_{\mathsf{MLWE}}(\vec{z}, 0, \chi)\) \\
      \(b' \gets \adv(\pk)\);\;
      \pcreturn \(b'\)
    }
  \end{pcvstack}
  \caption{Experiments for module LWE, with \(\mathsf{par} = (d, m, q, \cD, \chi')\) as in \cref{def:lwe}, and for circular security of \(\TFHE\).}
  \label{fig:tfhe-assumptions}
\end{figure}

\begin{lemma}[IND-CPA security of \(\TFHE\)]\label{lem:tfhe-ind-cpa}
  Let \(\cD_{\vec{s}'}\) be the distribution of \(\vec{s}' \in \ring^{k_s}\) with \(\cf(\vec{s}') = (\vec{s}, \veczero)\) for \(\vec{s} \gets \cD_{\vec{s}}\).
  For every PPT adversary \(\adv\) whose queries to \(\Chal\oracle\) use at most \(Q\) distinct identifiers, there are PPT adversaries \(\bdv_0^b, \ldots, \bdv_3^b\) for \(b \in \bin\) with $\Adv^{\INDCPA}_{\TFHE,\adv}$ at most 
  \setlength{\multlinegap}{0pt}\begin{multline*}
     \hfill\sum_{b \in \bin} \Big(
      \Adv^{\mathsf{circ}}_{\TFHE,\bdv_0^b} 
      + \Adv^{\mathsf{mlwe}}_{k_s, k\ell_\ks, q, \cD_{\vec{s}'}, \chi_\ks, \bdv_1^b} 
      + \Adv^{\mathsf{mlwe}}_{k, m, q, \cD_{\vec{z}}, \chi, \bdv_2^b} 
      + Q \cdot \Adv^{\mathsf{mlwe}}_{N_\ek, k+1, q, \chi^{N_\ek}, \chi, \bdv_3^b}
    \Big),\hfill
  \end{multline*}
  all advantages taken at \(\secpar\), where \(m \coloneqq N_\ek + n(k+1)\ell_\bs + n\ell_\pks\).
  In particular \(\TFHE\) is IND-CPA secure (\cref{def:FHE-ind-cpa}) if its keys are circular secure and the three module LWE assumptions hold.
\end{lemma}
We prove \cref{lem:tfhe-ind-cpa} in \cref{app:tfhe}.

\subsection{A Relaxed Evaluation Relation for TFHE}\label{sec:tfhe-relation}

\(\Xi_{\TFHE}\) keeps the equations of an evaluation, but replaces the range of every decomposition digit and error by an \(\ell_2\) bound per bootstrapping, separately for its key switch and its blind rotation, which a norm-based argument proves cheaply (\cref{sec:tfhe-rok}).
We show that every trace it accepts still decrypts correctly, for programs with enough noise margin.

\begin{definition}[Relaxed \(\TFHE\) evaluation relation]\label{def:tfhe-relation}
  Let \(\boldsymbol{\beta}_\Xi \coloneqq (\beta_{\mathtt{ms}}, \beta_{d,\bs}, \beta_{\rho,\bs}, \beta_{d,\ks}, \beta_{\rho,\ks})\) be positive, all functions of \(\secpar\) computable in polynomial time.
  For a class \(\cF\) of programs as in \cref{def:tfhe-scheme}, \cref{fig:tfhe-relation} defines the relation \(\Xi_{\TFHE}[\cF]\) and its sub-relations \(\Xi_\ks\) and \(\Xi_\bs\) for the key switch and for the blind rotation with its modulus switch.
  The statement space of \(\Xi_{\TFHE}[\cF]\) consists of the \(((\pk, f), (\ct_i)_{i \in [\ell]}, (\ct'_t)_{t \in [\ell']})\) with \(f \in \cF\) and \(((\ct_i)_{i \in [\ell]}, (\ct'_t)_{t \in [\ell']}) \in \MLWE{k,q}^{\nin(f)} \times \MLWE{k,q}^{\nout(f)}\).
  All three have the trivial setup.
  We drop \(\pubparam\) from the tuples of the sub-relations.
\end{definition}

A non-empty witness is a trace of the evaluation. It holds the wires and, for every bootstrapping, the advice of its key switch and blind rotation, i.e.\ auxiliary values that the prover supplies and the relation constrains. Their decomposition digits and errors are bounded in \(\ell_2\) over the bootstrapping.

\begin{figure}[!tb]
  \centering
  \footnotesize
  \begin{pcvstack}[boxed]
    \pcsetargs{codesize=\footnotesize{}}
    \procedure[mode=text]{$\Xi_{\TFHE}[\cF](\pubparam, \stmt, \wit)$}{
      \pcparse \(((\pk, f), (\ct_i)_{i \in [\ell]}, (\ct'_t)_{t \in [\ell']}) = \stmt\) \\
      \pcparse \((\ek, \bk, \ksk, \pck) = \pk\) \\
      \pcparse \((1^\ell, (I_\tau)_{\tau \in [T]}, (o_t)_{t \in [\ell']}) = f \in \cF\) \\
      \pcassert \(((\ct_i)_{i \in [\ell]}, (\ct'_t)_{t \in [\ell']}) \in \MLWE{k,q}^{\ell} \times \MLWE{k,q}^{\ell'}\) \\
      \pcif \(\wit = \emptystring\) \pcthen \pcreturn \(((\ct'_t)_{t \in [\ell']} = \Eval(\pk, f, (\ct_i)_{i \in [\ell]}))\) \\
      \pcparse \((c_{\ell + \tau}, \wit_\tau)_{\tau \in [T]} = \wit\);\;
      \pcfor \(i \in [\ell]\) \pcdo\, \(c_i \coloneqq \ct_i\) \\
      \pcfor \(\tau \in [T]\) \pcdo \\
      \t \pcassert \(c_{\ell + \tau}\) has the type of wire \(\ell + \tau\) \\
      \t \pcif \(I_\tau = (\mathtt{lin}, \vec{w}, e)\) \pcthen \\
      \t\t \pcassert \(\wit_\tau = \emptystring \land c_{\ell + \tau} = \textstyle\sum_{j \colon w_j \neq 0} w_j \cdot c_j + (\veczero, e) \bmod q\) \\
      \t \pcif \(I_\tau = (\mathtt{rot}, j, \kappa)\) \pcthen \pcassert \(\wit_\tau = \emptystring \land c_{\ell + \tau} = \zeta^{-\kappa} \cdot c_j \bmod q\) \\
      \t \pcif \(I_\tau = (\mathtt{const}, v)\) \pcthen \pcassert \(\wit_\tau = \emptystring \land c_{\ell + \tau} = (0, \ldots, 0, v)\) \\
      \t \pcif \(I_\tau = (\mathtt{pack}, (j_x, u_x)_{x \in [r]})\) \pcthen \\
      \t\t \(\vec{c} \coloneqq \textstyle\sum_{x \in [r]} u_x \cdot \SampleExtract(c_{j_x}) \bmod q\) \\
      \t\t \pcassert \(\wit_\tau = \emptystring \land c_{\ell + \tau} = \KeySwitch(\pck, \vec{c})\) \\
      \t \pcif \(I_\tau = (\mathtt{bs}, j, j')\) \pcthen \\
      \t\t \pcparse \((\vec{c}', \wit_\ks, \wit_\bs) = \wit_\tau\);\;
      \pcassert \(\Xi_\ks(\ksk, (c_j, \vec{c}'), \wit_\ks) = 1\) \\
      \t\t \pcassert \(\Xi_\bs(\bk, (\SampleExtract(\vec{c}'), c_{j'}, c_{\ell + \tau}), \wit_\bs) = 1\) \\
      \t \pcif \(I_\tau = (\mathtt{ks}, j)\) \pcthen \pcassert \(\wit_\tau = \emptystring \land c_{\ell + \tau} = \KeySwitch(\ksk, c_j)\) \\
      \pcassert \(\forall t \in [\ell'] \colon \ct'_t = c_{o_t}\);\;
      \pcreturn \(1\)
    }
    \pcvspace
    \procedurepair{%
    \procedure[mode=text]{$\Xi_\bs(\bk, \stmt_\bs, \wit_\bs)$}{
      \pcparse \(((\vec{a}, b), \vec{v}, \acc) = \stmt_\bs\) \\\t \(\in \LWE{n,q} \times \MLWE{k,q} \times \MLWE{k,q}\) \\
      \pcparse \(((\tilde{\vec{a}}, \tilde{b}), (\vec{u}_i, \boldsymbol{\rho}_i)_{i \in [n]}) = \wit_\bs\) \\\t \(\in \ZZ_{\conductor}^{n+1} \times (\ring^{(k+1)\ell_\bs} \times \ring^{k+1})^n\) \\
      \pcassert \(\forall j \in [n] \colon \tilde{a}_j \in\) \\\t \(\conductor (a_j + h_{\mathsf{m}}) / q - 1/2 + [-\beta_{\mathtt{ms}}, \beta_{\mathtt{ms}}] + \conductor\ZZ\)\\
      \pcassert \(\tilde{b} \in \conductor (b + h_{\mathsf{b}}) / q - 1/2 + [-\beta_{\mathtt{ms}}, \beta_{\mathtt{ms}}] + \conductor\ZZ\) \\
      \(\acc_0 \coloneqq \zeta^{-\tilde{b}} \cdot \vec{v} \bmod q\) \\
      \pcfor \(i \in [n]\) \pcdo \\
      \t \pcassert \(\mat{G}_\bs \cdot \vec{u}_i - \boldsymbol{\rho}_i = (\zeta^{\tilde{a}_i} - 1) \cdot \acc_i \bmod q\) \\
      \t \(\acc_{i+1} \coloneqq \acc_i + \bk_i \cdot \vec{u}_i \bmod q\) \\
      \pcassert \(\norm{(\vec{u}_i)_{i \in [n]}} \leq \beta_{d,\bs}\) \\\t \(\land \norm{(\boldsymbol{\rho}_i)_{i \in [n]}} \leq \beta_{\rho,\bs} \land \acc = \acc_n\) \\
      \pcreturn \(1\)
    }}{%
    \procedure[mode=text]{$\Xi_\ks(\ksk, \stmt_\ks, \wit_\ks)$}{
      \pcparse \(((a'_0, \ldots, a'_{k-1}, b'), \vec{c}') = \stmt_\ks\) \\\t \(\in \MLWE{k,q} \times \MLWE{k_s,q}\) \\
      \pcparse \((\vec{d}_i, \rho_{\ks,i})_{i \in [k]} = \wit_\ks\) \\\t \(\in (\ring^{\ell_\ks} \times \ring)^{k}\) \\
      \pcassert \(\forall i \in [k] \colon \inner{\gvec_\ks}{\vec{d}_i} - \rho_{\ks,i} = a'_i \bmod q\) \\
      \pcassert \(\norm{(\vec{d}_i)_{i \in [k]}} \leq \beta_{d,\ks}\) \\\t \(\land \norm{(\rho_{\ks,i})_{i \in [k]}} \leq \beta_{\rho,\ks}\) \\
      \pcassert \(\vec{c}' = (\veczero, b')\) \\\t \( - \textstyle\sum_{i \in [k]} \sum_{l \in [\ell_\ks]} d_{i,l} \cdot \ksk_{i,l} \bmod q\) \\
      \pcreturn \(1\)
    }}
  \end{pcvstack}
  \caption{The relaxed TFHE evaluation relation \(\Xi_{\TFHE}\) and its sub-relations. Subroutines are in \cref{fig:tfhe,fig:tfhe-scheme}, wire types are as in \cref{def:tfhe-programs}.}
  \label{fig:tfhe-relation}
\end{figure}

A program is valid if the parameters leave enough noise margin for every trace accepted by \(\Xi_{\TFHE}\) to decrypt correctly (\cref{thm:tfhe-xi-correct}).
Validity is a worst-case noise analysis that tracks, for every wire \(j\), a noise bound \(N_j\) and the distance \(D_j\) of its noiseless phase from the grid \((q/p)(\ZZ + \theta_j)\), where \(\theta_j \in \{0, 1/2\}\), in the constant coefficient of a ciphertext and in every coefficient of a test vector, and \(\mathsf{Rot}\) in \cref{fig:tfhe-valid} bounds the other coefficients of a bootstrapping output.
For \(\theta \in \{0, 1/2\}\) and a real \(y\), let \(d_\theta(y)\) be the distance of \(y\) from \((q/p)(\ZZ + \theta)\), which is invariant under translation by \(q\), so that \(d_\theta\) is also defined on \(\ZZ_q\).
For \(v \in \ring\) or \(v \in \ring_q\) and an integer \(i\), let \(v_{[i]}\) be the coefficient \(i \bmod \varphi\) of \(v\), negated if \(i \bmod 2\varphi \geq \varphi\).

\begin{definition}[Valid programs]\label{def:tfhe-valid}
  Let \(\beta_\ring, \beta_{\ring,\ks} > 0\) be functions of \(\secpar\) such that every sample of \(\chi\), resp.\ \(\chi_\ks\), has \(\norm{\cdot}_\infty\) at most \(\beta_\ring\), resp.\ \(\beta_{\ring,\ks}\), let
  \[
    \boldsymbol{\beta} \coloneqq (\boldsymbol{\beta}_\Xi, \beta_\ring, \beta_{\ring,\ks}),
  \]
  with \(\boldsymbol{\beta}_\Xi\) as in \cref{def:tfhe-relation}, \(w_{\max} \coloneqq \max \mathcal{H}\), and
  \begin{align*}
    E_\mathsf{fresh} &\coloneqq (N_\ek \varphi \beta_\ring + k\varphi + 1) \beta_\ring, \\
    E_\bs &\coloneqq \sqrt{n (k+1) \ell_\bs \varphi} \beta_{d,\bs} \beta_\ring + \sqrt{w_{\max} (k\varphi + 1)} \beta_{\rho,\bs}, \\
    E_\ks &\coloneqq \sqrt{k \ell_\ks \varphi}\, \beta_{d,\ks} \beta_{\ring,\ks} + \sqrt{k\varphi}\, \beta_{\rho,\ks}, \\
    E_\pks &\coloneqq n \bigl(\varphi \beta_\ring \textstyle\sum_{l \in [\ell_\pks]} B_{\pks,l}/2 + B_{\rho,\pks}/2\bigr).
  \end{align*}
  For \(\mathtt{x} \in \{\bs, \ks\}\), with \(m_\bs \coloneqq n(k+1)\) and \(m_\ks \coloneqq k\), the honest decomposition digits and errors of a bootstrapping have \(\ell_2\) norms at most
  \[
    \beta^{\mathsf{hon}}_{d,\mathtt{x}} \coloneqq \sqrt{m_\mathtt{x} \varphi \textstyle\sum_{l \in [\ell_\mathtt{x}]} B_{\mathtt{x},l}^2/4}, \quad \beta^{\mathsf{hon}}_{\rho,\mathtt{x}} \coloneqq \sqrt{m_\mathtt{x} \varphi}\, B_{\rho,\mathtt{x}}/2,
  \]
  and we let \(\boldsymbol{\beta}^{\mathsf{hon}} \coloneqq (1/2 + \delta_{\mathtt{ms}}, \beta^{\mathsf{hon}}_{d,\bs}, \beta^{\mathsf{hon}}_{\rho,\bs}, \beta^{\mathsf{hon}}_{d,\ks}, \beta^{\mathsf{hon}}_{\rho,\ks})\), in the order of \(\boldsymbol{\beta}_\Xi\).
  We write \(\boldsymbol{\beta}_\Xi \ge \boldsymbol{\beta}^{\mathsf{hon}}\) if every bound in \(\boldsymbol{\beta}_\Xi\) is at least the corresponding bound in \(\boldsymbol{\beta}^{\mathsf{hon}}\).
  The set \(\mathsf{ValidProg}_{\TFHE}[\boldsymbol{\beta}] \subseteq \mathsf{Prog}_{\TFHE}\) of programs valid for \(\boldsymbol{\beta}\) consists of the \(f \in \mathsf{Prog}_{\TFHE}\) with \(\mathsf{ValidProg}_{\TFHE}[\boldsymbol{\beta}](f) = 1\) for the procedure in \cref{fig:tfhe-valid}.
\end{definition}

\begin{figure}[!tb]
  \centering
  \footnotesize
  \begin{pcvstack}[boxed]
    \pcsetargs{codesize=\footnotesize{}}
    \procedure[mode=text]{$\mathsf{ValidProg}_{\TFHE}[\boldsymbol{\beta}](f)$}{
      \pcparse \((1^\ell, (I_\tau)_{\tau \in [T]}, (o_t)_{t \in [\ell']}) = f \in \mathsf{Prog}_{\TFHE}\) \\
      \pcassert \(\boldsymbol{\beta}_\Xi \geq \boldsymbol{\beta}^{\mathsf{hon}}\) \\
      \pcfor \(i \in [\ell]\) \pcdo \\
      \t \((\theta_i, D_i, N_i) \coloneqq (0, p/4, E_\mathsf{fresh})\);\;
         \pcassert \(D_i + N_i < q/(2p)\) \\
      \pcfor \(\tau \in [T]\) \pcdo \\
      \t \pcif \(I_\tau = (\mathtt{lin}, \vec{w}, e)\) \pcthen \\
      \t\t \(\theta_{\ell + \tau} \coloneqq \round{2 (\textstyle\sum_{j \in [\ell + \tau]} w_j \theta_j + p e / q)}/2 \bmod 1\) \\
      \t\t \(D_{\ell + \tau} \coloneqq \textstyle\sum_{j \in [\ell + \tau]} \abs{w_j} D_j + d_{\theta_{\ell + \tau}}(e + (q/p) \sum_{j \in [\ell + \tau]} w_j \theta_j)\) \\
      \t\t \(N_{\ell + \tau} \coloneqq \textstyle\sum_{j \in [\ell + \tau]} \abs{w_j} N_j\) \\
      \t \pcif \(I_\tau = (\mathtt{rot}, j, \kappa)\) \pcthen \\
      \t\t \pcparse \((\mathtt{ks}, j_a) = I_{j - \ell}\);\;
           \((\theta_{\ell + \tau}, D_{\ell + \tau}, N') \coloneqq \mathsf{Rot}(j_a, \kappa)\) \\
      \t\t \(N_{\ell + \tau} \coloneqq N' + E_\ks\) \\
      \t \pcif \(I_\tau = (\mathtt{const}, v)\) \pcthen \\
      \t\t \(N_{\ell + \tau} \coloneqq 0\);\;
           \pcfor \(\theta \in \{0, 1/2\}\) \pcdo\, \(D^{(\theta)} \coloneqq \max_{i \in [\varphi]} d_\theta(\cf_i(v))\) \\
      \t \pcif \(I_\tau = (\mathtt{pack}, (j_x, u_x)_{x \in [r]})\) \pcthen \\
      \t\t \pcfor \(\theta \in \{0, 1/2\}\) \pcdo\, \(D^{(\theta)} \coloneqq \max_{i \in [\varphi]} \big(\textstyle\sum_{x \in [r]} \abs{\cf_i(u_x)} D_{j_x}+ d_\theta((q/p) \textstyle\sum_{x \in [r]} \cf_i(u_x) \theta_{j_x})\big)\) \\
      \t\t \(N_{\ell + \tau} \coloneqq \max_{i \in [\varphi]} \textstyle\sum_{x \in [r]} \abs{\cf_i(u_x)} N_{j_x} + E_\pks\) \\
      \t \pcif \(I_\tau \in \{(\mathtt{const}, \cdot), (\mathtt{pack}, \cdot)\}\) \pcthen \\
      \t\t \(\theta_{\ell + \tau} \coloneqq 0\) \pcif \(D^{(0)} \leq D^{(1/2)}\) \pcelse \(1/2\);\;
           \(D_{\ell + \tau} \coloneqq D^{(\theta_{\ell + \tau})}\) \\
      \t \pcif \(I_\tau = (\mathtt{bs}, j, j')\) \pcthen \((\theta_{\ell + \tau}, D_{\ell + \tau}, N_{\ell + \tau}) \coloneqq \mathsf{Rot}(\ell + \tau, 0)\) \\
      \t \pcif \(I_\tau = (\mathtt{ks}, j_a)\) \pcthen \((\theta_{\ell + \tau}, D_{\ell + \tau}, N_{\ell + \tau}) \coloneqq (\theta_{j_a}, D_{j_a}, N_{j_a} + E_\ks)\) \\
      \pcfor \(t \in [\ell']\) \pcdo\, \pcassert \(\theta_{o_t} = 0 \land D_{o_t} + N_{o_t} < q/(2p)\) \\
      \pcreturn \(1\)
    }
    \pcvspace
    \procedure[mode=text]{$\mathsf{Rot}(j_a, \kappa)$}{
      \pcparse \((\mathtt{bs}, j_1, j_2) = I_{j_a - \ell}\) \\
      \(\gamma \coloneqq (\conductor/q)(D_{j_1} + N_{j_1} + E_\ks) + \bar{\sigma}_h + (n+1)\beta_{\mathtt{ms}}\) \\
      \pcfor \(\omega \in [p]\) \pcdo\, \(\mathcal{W}_\omega \coloneqq \ZZ \cap [w_\omega - \gamma, w_\omega + \gamma]\) \\
      \t for \(w_\omega \coloneqq (\conductor/p)(\omega + \theta_{j_1})\) \\
      \pcif \(I_{j_2 - \ell} = (\mathtt{const}, v)\) \pcthen \\
      \t \(\eta \coloneqq \max_{\omega \in [p], \, c, c' \in \mathcal{W}_\omega} \abs{(v_{[\kappa + c]} - v_{[\kappa + c']}) \bmod^{\pm} q}\) \\
      \pcif \(I_{j_2 - \ell} = (\mathtt{pack}, (j_x, u_x)_{x \in [r]})\) \pcthen \\
      \t \pcfor \(\omega \in [p]\), \(x \in [r]\), \(c, c' \in \mathcal{W}_\omega\) \pcdo\, \pcassert \((u_x)_{[\kappa + c]} = (u_x)_{[\kappa + c']}\) \\
      \t \(\eta \coloneqq 0\) \\
      \pcreturn \((\theta_{j_2}, D_{j_2}, N_{j_2} + E_\bs + \eta)\)
    }
  \end{pcvstack}
  \caption{Validity of a TFHE program. \(\mathsf{Rot}\) reads the values computed so far by \(\mathsf{ValidProg}_{\TFHE}[\boldsymbol{\beta}]\).}
  \label{fig:tfhe-valid}
\end{figure}

\begin{theorem}[\(\Xi_{\TFHE}\)-correctness of \(\TFHE\)]\label{thm:tfhe-xi-correct}
  Let \(\Xi_{\TFHE}[\cdot]\) and \(\boldsymbol{\beta}\) be as in \cref{def:tfhe-relation,def:tfhe-valid}, and let \(\emptyset \neq \cF \subseteq \mathsf{ValidProg}_{\TFHE}[\boldsymbol{\beta}]\) be efficiently decidable.
  Then \(\TFHE\) for \(\cF\) is perfectly \(\Xi_{\TFHE}[\cF]\)-correct (\cref{def:FHE-correctness}).
\end{theorem}
We prove \cref{thm:tfhe-xi-correct} in \cref{app:tfhe-xi-correct}.
At the parameters of \cref{tab:params}, the digit term of \(E_\bs\) alone is at least \(2^{48.8} \beta_\ring > q/(2p) \approx 2^{46}\), so programs whose outputs depend on a bootstrapping are invalid and rely on \cref{rem:avg-case-noise}.

\begin{remark}[Comparison with \cite{JC:CGGI20}]\label{rem:tfhe-cggi}
  Our \(\TFHE\) differs from theirs in four ways.
  Encryption is public-key, in the ring form of \cite[Section~3 (ePrint)]{RSA:LinPei11}, so that IND-CPA security reduces to module LWE with secret \(\vec{r}\), whereas they encrypt with the secret key.
  Gate programs generalise their gate bootstrapping from Boolean gates to a weighted sum followed by any negacyclic lookup table, which is evaluated on all of \(\ZZ_p\) (\cref{lem:testv-negacyclic}), and \(\Eval\) evaluates general programs.
  The modulus \(q\) is prime rather than a multiple of \(p\), so the encoding is additive only up to the rounding error \(\delta\), which \cref{def:tfhe-valid} accounts for.
  A blind rotation outputs an MLWE ciphertext under \(\vec{z}\) whose phase is an \(\ring_q\) element, with the result in its constant coefficient.
  They read off this coefficient as an LWE ciphertext and switch it back to the LWE key, discarding the other coefficients.
  We instead keep the whole MLWE ciphertext under \(\vec{z}\) as the ciphertext and switch it to \(\vec{s}'\) only at the start of the next bootstrapping, so every coefficient stays available and, after a key switch, can be moved to the constant position by multiplying by a power of \(\zeta\) (the \(\mathtt{rot}\) instruction), so that several coefficients can be read after one key switch.
  Ciphertexts are therefore MLWE ciphertexts under \(\vec{z}\), and the module LWE assumption under \(\vec{s}'\), used for \(\ksk\), has a binary secret padded by \(k_s\varphi - n\) zeros, for which concrete parameters must be estimated.
  Our key switch from \(\vec{z}\) to \(\vec{s}'\) is the ring (MLWE-to-MLWE) analogue of their public key switching, whose input is TLWE~\cite[Alg.~2, Thm.~4.1]{JC:CGGI20}.
  Circular security is needed since \(\bk\) and \(\pck\) encrypt \(\vec{s}\) under \(\vec{z}\) while \(\ksk\) encrypts \(\vec{z}\) under \(\vec{s}'\).
  Finally, \cref{thm:tfhe-xi-correct} gives worst-case correctness for valid programs (\cref{def:tfhe-valid}), while their practical parameters, like ours, rest on average-case bounds under an independence heuristic.
\end{remark}

\begin{remark}[Implementation]
  We note that our implementation (\cref{tab:params}) departs from \cref{def:tfhe-scheme} in a few places that do not affect the argument.
  It samples \(\chi\) and \(\chi_\ks\) as rounded Gaussians of standard deviations \(\sigma\) and \(\sigma_\ks\), so \(\beta_\ring\) and \(\beta_{\ring,\ks}\) bound their samples only with overwhelming probability, it encrypts with the secret key, as \(\Enc_{\mathsf{MLWE}}(\vec{z}, \Delta x, \chi)\), and its packing key encrypts the coefficients of \(\vec{z}\) under \(\vec{z}\), for the optimised \(\mathsf{Repack}\) of \cref{fig:transfer-ops}.
  The relation and the argument do not depend on how the inputs were encrypted, and the verifier computes the \(\mathtt{pack}\) instructions itself, so these choices only change the noise of fresh ciphertexts, which is then at most \(\beta_\ring \le E_{\mathsf{fresh}}\), the noise of the packed test vector, and the work of the verifier.
  \Cref{lem:tfhe-ind-cpa} then needs circular security for this packing key.
\end{remark}

\subsection{Test Vectors and IND-CPA Security}\label{app:tfhe}
\begin{proof}[Proof of \cref{lem:testv-negacyclic}]
  It suffices to consider \(\mu \in [\conductor]\), since both sides depend on \(\mu\) only modulo \(\conductor\): \(\zeta^\conductor = 1\), and \(\round{(\mu + \conductor) p / \conductor} = \round{\mu p / \conductor} + p\).
  Let \(\mu \in [\conductor]\), and write \(\testv_g = \sum_{j \in [\varphi]} v_j \zeta^j\) with \(v_j = \Delta \cdot g(\round{jp/\conductor})\).
  For \(j \in [\varphi]\) the exponent \(e = j - \mu\) lies in \((-2\varphi, \varphi)\), and \(\zeta^e\) has constant coefficient \(1\) if \(e = 0\), \(-1\) if \(e = -\varphi\) (as \(\zeta^\varphi = -1\)), and \(0\) otherwise, since \(\zeta^e = \zeta^{e + 2\varphi}\) for \(e < -\varphi\) and \(\zeta^e = -\zeta^{e + \varphi}\) for \(-\varphi < e < 0\).
  If \(\mu < \varphi\), the constant coefficient of \(\zeta^{-\mu} \testv_g\) is therefore \(v_\mu\), which is the claim with \(\eta = 0\).
  If \(\mu \ge \varphi\), let \(y \coloneqq \round{\mu p / \conductor}\), so that \(\round{(\mu - \varphi) p / \conductor} = y - p/2\) as \(p/2 \in \ZZ\), and the constant coefficient is \(-v_{\mu - \varphi} = -\Delta \cdot g(y - p/2)\).
  By negacyclicity \(-g(y - p/2) \equiv g(y) \pmod p\), and both \(-g(y - p/2) \in (-p/2, p/2]\) and \(g(y) \in [-p/2, p/2)\), so \(-g(y - p/2) = g(y) + pc\) with \(c \in \bin\).
  Since \(\Delta p = q + p\delta\), it follows that \(-\Delta \cdot g(y - p/2) = \Delta \cdot g(y) + c \Delta p \equiv \Delta \cdot g(y) + c p \delta \pmod q\), and \(\eta \coloneqq c p \delta\) has \(\abs{\eta} \le p/2\).
  \qed
\end{proof}

\begin{proof}[Proof of \cref{lem:tfhe-ind-cpa}]
  Fix \(b\). In the first hybrid, replace the evaluation keys by encryptions of zero. The circular-security distinguisher \(\bdv_0^b\) forwards the supplied public key, simulates \(\Chal\oracle\) with bit \(b\) and returns the adversary's bit. It caches the first answer for each identifier, as do the following distinguishers.

  Next replace \(\ksk\) by uniform columns. Distinguisher \(\bdv_1^b\) uses the \(k\ell_\ks\) rows of its MLWE instance, adjoining the corresponding response to each row to form one ciphertext under \(\vec{s}'\). It samples \(\vec{z}\) independently to generate the other keys. Once \(\ksk\) is uniform, \(\bdv_2^b\) can similarly use its \(m\) rows under \(\vec{z}\) for the \(N_\ek\) encryption key columns, the \(n(k+1)\ell_\bs\) bootstrapping key columns and the \(n\ell_\pks\) packing key columns. All these columns now encrypt zero in the real MLWE case and are uniform in the random case.

  Finally replace the answers to new identifiers by independent uniform ciphertexts, in order of first use. For \(Q>0\), \(\bdv_3^b\) chooses a uniform position among the \(Q\) possible first uses and takes the \( (k+1)\times N_\ek\) matrix of its MLWE instance as the encryption key. It answers earlier queries with uniform ciphertexts and later ones by public encryption. At the chosen position it adds \((\veczero,\Delta x_b)\) to the MLWE response. With secret \(\vec r\gets\chi^{N_\ek}\) this gives precisely the encryption distribution, and a uniform response stays uniform. If the position is never reached the two simulations coincide. Telescoping thus costs \(Q\) times the distinguishing advantage, with no term for \(Q=0\). The final view is independent of \(b\). Summing the hybrid bounds for both bits proves the claim.
  \qed
\end{proof}

\subsection{Proof of \texorpdfstring{\cref{thm:tfhe-xi-correct}}{the correctness theorem}}\label{app:tfhe-xi-correct}
Throughout this subsection, \((\pk, \sk) \in \kgen(\secparam)\) with \(\pk = (\ek, \bk, \ksk, \pck)\) and \(\sk = (\vec{s}, \vec{z})\), and \(\boldsymbol{\beta}\) is as in \cref{def:tfhe-valid}.
We read \(\cf_i(x) = y\) modulo \(q\) for \(x \in \ring_q\) and \(y \in \ZZ\), and use the sample-extraction identity \(\phase_{\vec{s}}(\SampleExtract(\vec{c})) = \cf_0(\phase_{\vec{s}'}(\vec{c}))\) for \(\vec{c} \in \MLWE{k_s,q}\), which holds as \(\cf(\vec{s}')\) is zero beyond its first \(n\) entries~\cite[Section~4.2 (ePrint)]{JC:CGGI20}, and the following elementary facts.
\begin{enumerate}
  \item[(a)] For \(\theta \in \{0, 1/2\}\), reals \(y, d\) and \(a \in \ZZ\), \(d_\theta(y + (q/p) a + d) \leq d_\theta(y) + \abs{d}\) and \(d_\theta(-y) = d_\theta(y)\), since \((q/p)(\ZZ + \theta)\) is invariant under translation by \((q/p)\ZZ\) and under negation.
    If \(d_\theta(y) \leq D\), then \(y = (q/p)(a + \theta) + d\) for some \(a \in \ZZ\) and \(\abs{d} \leq D\).
  \item[(b)] For \(c \in \ZZ\), multiplication by \(\zeta^c\) permutes the coefficients up to sign and depends only on \(c \bmod \conductor\), so it preserves \(\norm{\cdot}_\infty\).
    For \(x, y \in \ring\), \(\norm{x y}_\infty \leq \varphi \norm{x}_\infty \norm{y}_\infty\), and \(\norm{x y}_\infty \leq h \norm{x}_\infty\) if \(\cf(y) \in \{-1, 0, 1\}^\varphi\) has \(h\) non-zero entries.
  \item[(c)] If an integer \(y\) satisfies \(y = (q/p) a + d + q t\) with \(a, t \in \ZZ\) and \(\abs{d} < q/(2p)\), then \(\round{p y / q} = a + p t\).
\end{enumerate}

\begin{lemma}[Fresh ciphertexts]\label{lem:tfhe-fresh}
  For \(x \in \ZZ_p\) and \(\ct \in \enc(\pk, x)\), there is an integer \(e\) with
  \begin{equation}\label{eq:tfhe-fresh}
    \begin{aligned}
      \cf_0(\phase_{\vec{z}}(\ct)) = \Delta x + e = (q/p) x + \delta x + e, \quad
      \abs{e} \leq N_\ek \varphi \beta_\ring^2 + \beta_\ring + k\varphi \beta_\ring = E_\mathsf{fresh},
    \end{aligned}
  \end{equation}
  and \(\abs{\delta x} \leq p/4\).
\end{lemma}
\begin{proof}
  Let \(\ct\) be computed from \(\vec{r}\) and \(\vec{e}'\).
  Each \(\ek_i\) has the form \((\vec{a}_i, \inner{\vec{a}_i}{\vec{z}} + e_i)\) with \(e_i\) a sample of \(\chi\), so
  \[
    \phase_{\vec{z}}(\ct) = \Delta x + \textstyle\sum_{i \in [N_\ek]} r_i e_i + e'_k - \sum_{j \in [k]} e'_j z_j.
  \]
  As \(\cf(\vec{z})\) has at most \(k\varphi\) non-zero entries, all in \(\{-1, 0, 1\}\), fact (b) gives the bound on \(e\), and \(\abs{\delta x} \leq p/4\) as \(x \in [-p/2, p/2)\).
  \qed
\end{proof}

\begin{lemma}[Blind rotation]\label{lem:tfhe-br}
  Let \(\beta_{\mathtt{ms}} \geq 1/2 + \delta_{\mathtt{ms}}\), and let \(\vec{c}_1 \in \MLWE{k_s,q}\) and \(\vec{v}, \acc \in \MLWE{k,q}\) satisfy
  \begin{gather*}
    \Xi_\bs(\bk, (\SampleExtract(\vec{c}_1), \vec{v}, \acc), \wit_\bs) = 1, \quad
    \wit_\bs = ((\tilde{\vec{a}}, \tilde{b}), (\vec{u}_i, \boldsymbol{\rho}_i)_{i \in [n]}),
  \end{gather*}
  and let \(c \coloneqq \tilde{b} - \sum_{i \in [n]} s_i \tilde{a}_i\) for integer representatives of \(\tilde{\vec{a}}\) and \(\tilde{b}\).
  Let \(\mu \in \ring_q\), \(\theta \in \{0, 1/2\}\) and \(D, N \geq 0\) be such that, for some integer \(e\),
  \[
    \cf_0(\phase_{\vec{s}'}(\vec{c}_1)) = \cf_0(\mu) + e, \quad \abs{e} \leq N, \quad d_\theta(\cf_0(\mu)) \leq D,
  \]
  and for \(\omega \in \ZZ\) let
  \begin{gather*}
    \mathcal{W}_\omega \coloneqq \ZZ \cap [w_\omega - \gamma, w_\omega + \gamma], \quad w_\omega \coloneqq (\conductor/p)(\omega + \theta), \\
    \gamma \coloneqq (\conductor/q)(D + N) + \bar{\sigma}_h + (n+1) \beta_{\mathtt{ms}}.
  \end{gather*}
  Then there are \(\omega \in \ZZ\), \(\hat{c} \in c + \conductor \ZZ\) and \(\nu \in \ring\) with
  \begin{gather*}
    \hat{c}, \round{\conductor \cf_0(\mu) / q} \in \mathcal{W}_\omega, \quad
    \phase_{\vec{z}}(\acc) = \zeta^{-\hat{c}} \cdot \phase_{\vec{z}}(\vec{v}) + \nu, \quad \norm{\nu}_\infty \leq E_\bs.
  \end{gather*}
\end{lemma}
\begin{proof}
  For the modulus switch, let \((\vec{a}, b) = \SampleExtract(\vec{c}_1)\) and fix integer representatives of \(\vec{a}\) and \(b\).
  The assertions of \(\Xi_\bs\) give \(\varepsilon_i\) with \(\abs{\varepsilon_i} \leq \beta_{\mathtt{ms}}\) and \(t_i \in \ZZ\) such that
  \begin{gather*}
    \tilde{a}_i = \conductor (a_i + h_{\mathsf{m}}) / q - 1/2 + \varepsilon_i + \conductor t_i \text{ for } i \in [n], \quad
    \tilde{b} = \conductor (b + h_{\mathsf{b}}) / q - 1/2 + \varepsilon_n + \conductor t_n.
  \end{gather*}
  As \(\vec{s}\) is binary, these give, with \(w \coloneqq \sum_{i \in [n]} s_i \in \mathcal{H}\),
  \begin{gather*}
    c = \conductor (b - \textstyle\sum_{i \in [n]} s_i a_i) / q + \sigma + \varepsilon + \conductor t, \quad t \in \ZZ, \\
    \sigma \coloneqq \conductor (h_{\mathsf{b}} - w h_{\mathsf{m}})/q + (w - 1)/2, \quad \abs{\sigma} \leq \bar{\sigma}_h, \quad
    \abs{\varepsilon} \leq (n+1) \beta_{\mathtt{ms}}.
  \end{gather*}
  By sample extraction, \(b - \sum_{i \in [n]} s_i a_i = \cf_0(\mu) + e + q t'\) for some \(t' \in \ZZ\), and by fact (a), \(\cf_0(\mu) = (q/p)(\omega + \theta) + d\) with \(\omega \in \ZZ\) and \(\abs{d} \leq D\), for the representative in \(\ZZ_q\).
  So, as \(\beta_{\mathtt{ms}} \geq 1/2\), \(\hat{c} \coloneqq c - \conductor (t + t')\) satisfies
  \begin{gather*}
    \abs{\hat{c} - w_\omega} \leq (\conductor/q)(D + N) + \bar{\sigma}_h + (n+1) \beta_{\mathtt{ms}} = \gamma, \\
    \abs{\round{\conductor \cf_0(\mu) / q} - w_\omega} \leq (\conductor/q) D + 1/2 \leq \gamma.
  \end{gather*}
  For the accumulator, \(\bk_i = \mat{Z}_i + s_i \mat{G}_\bs\), where the columns of \(\mat{Z}_i\) encrypt \(0\) under \(\vec{z}\) with noises \(e^{\bk}_{i,l}\), and \(\Xi_\bs\) asserts \(\mat{G}_\bs \vec{u}_i = (\zeta^{\tilde{a}_i} - 1) \acc_i + \boldsymbol{\rho}_i\) for its \(\acc_i\). As \(s_i \in \bin\),
  \[
    \begin{aligned}
      \phase_{\vec{z}}(\acc_{i+1}) &= (1 + s_i (\zeta^{\tilde{a}_i} - 1)) \phase_{\vec{z}}(\acc_i) + \nu_i 
      = \zeta^{s_i \tilde{a}_i} \phase_{\vec{z}}(\acc_i) + \nu_i, \\
      \nu_i &\coloneqq \textstyle\sum_{l \in [(k+1)\ell_\bs]} u_{i,l} e^{\bk}_{i,l} + s_i \phase_{\vec{z}}(\boldsymbol{\rho}_i).
    \end{aligned}
  \]
  With \(\acc_0 = \zeta^{-\tilde{b}} \vec{v}\) and \(\acc = \acc_n\), this gives \(\phase_{\vec{z}}(\acc) = \zeta^{-c} \cdot \phase_{\vec{z}}(\vec{v}) + \nu\) with \(\nu \coloneqq \sum_{i \in [n]} \zeta^{c_i} \nu_i\) for \(c_i \coloneqq \sum_{i < i' < n} s_{i'} \tilde{a}_{i'}\), and \(\zeta^{-c} = \zeta^{-\hat{c}}\).
  For \(x, y \in \ring\), each coefficient of \(x y\) is the inner product of \(\cf(x)\) with a signed permutation of \(\cf(y)\).
  So, as \(\norm{\zeta^{c_i} x} = \norm{x}\), each coefficient of \(\sum_{i \in [n]} \zeta^{c_i} \sum_{l \in [(k+1)\ell_\bs]} u_{i,l} e^{\bk}_{i,l}\) has absolute value at most \(\norm{(\vec{u}_i)_{i \in [n]}} \sqrt{n (k+1) \ell_\bs \varphi}\, \beta_\ring\).
  A coefficient of \(\zeta^{c_i} \phase_{\vec{z}}(\boldsymbol{\rho}_i)\) is the inner product of \(\cf(\boldsymbol{\rho}_i)\) with a vector of at most \(k\varphi + 1\) non-zero entries in \(\{\pm 1\}\), as \(\vec{z}\) is ternary. As \(\sum_{i \in [n]} s_i^2 = \sum_{i \in [n]} s_i \leq w_{\max}\), each coefficient of \(\sum_{i \in [n]} \zeta^{c_i} s_i \phase_{\vec{z}}(\boldsymbol{\rho}_i)\) has absolute value at most \(\sqrt{w_{\max} (k\varphi + 1)}\, \norm{(\boldsymbol{\rho}_i)_{i \in [n]}}\).
  The bounds \(\norm{(\vec{u}_i)_{i \in [n]}} \leq \beta_{d,\bs}\) and \(\norm{(\boldsymbol{\rho}_i)_{i \in [n]}} \leq \beta_{\rho,\bs}\) of \(\Xi_\bs\) give \(\norm{\nu}_\infty \leq E_\bs\).
  \qed
\end{proof}

\begin{lemma}[Key switching]\label{lem:tfhe-ks}
  Let \(K\) be \(\ksk\) or \(\pck\), which switch from \(\vec{y} = \vec{z}\) to \(\vec{y}' = \vec{s}'\), resp.\ from \(\vec{y} = \vec{s}\), read as \(n\) elements of \(\ZZ \subset \ring\), to \(\vec{y}' = \vec{z}\), with \(\gvec_K = \gvec_\ks\), resp.\ \(\gvec_\pks\).
  Let \(\vec{c} = (\alpha_0, \ldots, \alpha_{m-1}, b) \in \MLWE{m,q}\) with \(m = k\), resp.\ \(n\), let \(\vec{d}_i\) and \(\rho_i\) satisfy \(\inner{\gvec_K}{\vec{d}_i} - \rho_i = \alpha_i \bmod q\) for \(i \in [m]\), and let \(\vec{c}' \coloneqq (\veczero, b) - \sum_{i \in [m], l \in [\ell_K]} d_{i,l} K_{i,l}\).
  Then
  \begin{gather*}
    \phase_{\vec{y}'}(\vec{c}') = \phase_{\vec{y}}(\vec{c}) + \nu, \quad
    \nu \coloneqq -\textstyle\sum_{i \in [m]} y_i \rho_i - \sum_{i \in [m], l \in [\ell_K]} d_{i,l} e_{i,l},
  \end{gather*}
  where \(e_{i,l}\) is the noise of \(K_{i,l}\), and \(\norm{\nu}_\infty \leq E_\pks\) if \(K = \pck\), \(\vec{d}_i = \mat{G}_\pks^{-1}(\alpha_i)\) and \(\rho_i\) is its decomposition error, so that \(\vec{c}' = \KeySwitch(\pck, \vec{c})\), and \(\norm{\nu}_\infty \leq E_\ks\) if \(K = \ksk\) and \(\Xi_\ks(\ksk, (\vec{c}, \vec{c}'), (\vec{d}_i, \rho_i)_{i \in [k]}) = 1\).
\end{lemma}
\begin{proof}
  Each \(K_{i,l}\) has \(\phase_{\vec{y}'}(K_{i,l}) = y_i (\gvec_K)_l + e_{i,l}\), with \(e_{i,l}\) a sample of \(\chi_\ks\) for \(\ksk\) and of \(\chi\) for \(\pck\), so, as the phase is linear and \(\sum_{l \in [\ell_K]} d_{i,l} (\gvec_K)_l = \alpha_i + \rho_i\),
  \begin{align*}
    \phase_{\vec{y}'}(\vec{c}') &= b - \textstyle\sum_{i \in [m], l \in [\ell_K]} d_{i,l} (y_i (\gvec_K)_l + e_{i,l}) 
    = \phase_{\vec{y}}(\vec{c}) + \nu.
  \end{align*}
  For \(K = \pck\), the digits \(\vec{d}_i = \mat{G}_\pks^{-1}(\alpha_i)\) and their decomposition errors have \(\norm{d_{i,l}}_\infty \leq B_{\pks,l}/2\) and \(\norm{\rho_i}_\infty \leq B_{\rho,\pks}/2\) (\cref{sec:notation}), and \(\vec{s}\) is binary, so fact (b) gives \(\norm{\nu}_\infty \leq n \bigl(B_{\rho,\pks}/2 + \varphi \beta_\ring \textstyle\sum_{l \in [\ell_\pks]} B_{\pks,l}/2\bigr) = E_\pks\).
  For \(\ksk\), \(\Xi_\ks\) asserts the gadget equations, \(\norm{(\vec{d}_i)_{i \in [k]}} \leq \beta_{d,\ks}\) and \(\norm{(\rho_i)_{i \in [k]}} \leq \beta_{\rho,\ks}\), and \(\norm{\cf(\vec{z})} \leq \sqrt{k\varphi}\) as \(\vec{z}\) is ternary, so, as in the proof of \cref{lem:tfhe-br}, \(\norm{\nu}_\infty \leq \sqrt{k\varphi}\, \beta_{\rho,\ks} + \sqrt{k \ell_\ks \varphi}\, \beta_{\ring,\ks} \beta_{d,\ks} = E_\ks\).
  \qed
\end{proof}

\begin{lemma}[Honest traces]\label{lem:tfhe-honest}
  Let \(\boldsymbol{\beta}_\Xi \geq \boldsymbol{\beta}^{\mathsf{hon}}\).
  For \(\vec{c} \in \MLWE{k,q}\), the decomposition digits and errors of \(\KeySwitch(\ksk, \vec{c})\) are a witness of \(\Xi_\ks\) for \((\vec{c}, \KeySwitch(\ksk, \vec{c}))\).
  For \(\vec{c}, \vec{v} \in \MLWE{k,q}\), let \(\vec{c}' \coloneqq \KeySwitch(\ksk, \vec{c})\), \((\tilde{\vec{a}}, \tilde{b}) \coloneqq \ModSwitch(\SampleExtract(\vec{c}'))\) and \(\vec{c}'' \coloneqq \BlindRotate(\bk, \vec{v}, (\tilde{\vec{a}}, \tilde{b}))\). Then \((\tilde{\vec{a}}, \tilde{b})\) and the decomposition digits and errors of the external products in this blind rotation are a witness of \(\Xi_\bs\) for \((\SampleExtract(\vec{c}'), \vec{v}, \vec{c}'')\).
  Hence, if \(f \in \cF\), \((\ct_i)_{i \in [\ell]} \in \MLWE{k,q}^{\ell}\) and \((\ct'_t)_{t \in [\ell']} = \Eval(\pk, f, (\ct_i)_{i \in [\ell]})\), then \(\Xi_{\TFHE}[\cF]\) accepts \(((\pk, f),\allowbreak (\ct_i)_{i \in [\ell]},\allowbreak (\ct'_t)_{t \in [\ell']})\) with the trace \(\wit^*\) of this evaluation, made of the wires computed by \(\Eval\) and, for every \(\mathtt{bs}\), the key-switched ciphertext and the two witnesses above.
\end{lemma}
\begin{proof}
  The wires have the required types, and
  \[
    \CMux(\bk_i, \acc_i, \zeta^{\tilde{a}_i} \cdot \acc_i) = \acc_i + \bk_i \cdot \mat{G}_\bs^{-1}((\zeta^{\tilde{a}_i} - 1) \cdot \acc_i).
  \]
  For \(\mathtt{x} \in \{\bs, \ks\}\), the digits and errors of \(\mat{G}_{\mathtt{x}}^{-1}\) satisfy the gadget equations modulo \(q\) and, by \cref{sec:notation} for the \(n(k+1)\varphi\), resp.\ \(k\varphi\), coefficients decomposed in a bootstrapping, have \(\ell_2\) norms at most \(\beta^{\mathsf{hon}}_{d,\mathtt{x}} \leq \beta_{d,\mathtt{x}}\) and \(\beta^{\mathsf{hon}}_{\rho,\mathtt{x}} \leq \beta_{\rho,\mathtt{x}}\).
  For an input entry \(a\) of \(\ModSwitch\) with shift \(h \in \{h_{\mathsf{m}}, h_{\mathsf{b}}\}\), let \(a' \coloneqq (a + h) \bmod q\) and \(y \coloneqq \conductor a'/2^{T_q}\), so that the output entry is \(\tfloor{y}\), with \(\abs{\tfloor{y} - (y - 1/2)} \leq 1/2\).
  As \(\abs{a'} < q\), \(\abs{y - \conductor a'/q} = \conductor \abs{a'} (2^{T_q} - q)/(q 2^{T_q}) < \delta_{\mathtt{ms}}\), and \(\conductor a'/q \in \conductor (a + h)/q + \conductor \ZZ\), so \(\tfloor{y}\) is within \(1/2 + \delta_{\mathtt{ms}} \leq \beta_{\mathtt{ms}}\) of \(\conductor (a + h)/q - 1/2\) modulo \(\conductor\).
  \qed
\end{proof}

\begin{lemma}[Wire invariants]\label{lem:tfhe-wires}
  Fix \(\cF \subseteq \mathsf{ValidProg}_{\TFHE}[\boldsymbol{\beta}]\). Consider a tuple \[
    (\pubparam, ((\pk, f), (\ct_i)_{i \in [\ell]}, (\ct'_t)_{t \in [\ell']}), \wit) \in \Xi_{\TFHE}[\cF]
  \]
  with \(\wit \neq \emptystring\), and let \(x_i \in \ZZ_p\) and \(\ct_i \in \enc(\pk, x_i)\) for \(i \in [\ell]\).
  Let \((c_j)_{j \in [\ell + T]}\) be the wires of \(\Xi_{\TFHE}\) on this tuple, \(\mu_j = \mu_j(\vec{x})\) the noiseless phases for \(\vec{x} = (x_i)_{i \in [\ell]}\), and \(\theta_j, D_j, N_j\) the values computed by \(\mathsf{ValidProg}_{\TFHE}[\boldsymbol{\beta}](f)\), all of whose assertions hold.
  Then for every wire \(j\):
  \begin{enumerate}
    \item[(i)] For every \(i \in \mathcal{I}_j\), there is an integer \(e_i\) with
    \begin{gather*}
      \cf_i(\phase_{\vec{y}}(c_j)) = \cf_i(\mu_j) + e_i, \quad \abs{e_i} \leq N_j, \quad
      d_{\theta_j}(\cf_i(\mu_j)) \leq D_j,
    \end{gather*}
    where \(\vec{y} \coloneqq \vec{s}'\) if \(j\) has type \(\MLWE{k_s,q}\) and \(\vec{y} \coloneqq \vec{z}\) otherwise, and \(\mathcal{I}_j \coloneqq [\varphi]\) if \(j\) has type \(\MLWE{k,q}^{\mathsf{tv}}\) and \(\mathcal{I}_j \coloneqq \{0\}\) otherwise.
    \item[(ii)] If \(j\ge\ell\) and \(I_{j - \ell} = (\mathtt{bs}, j_1, j_2)\), then for every \(\kappa\) for which \(\mathsf{ValidProg}_{\TFHE}[\boldsymbol{\beta}](f)\) runs \(\mathsf{Rot}(j, \kappa)\), with output \((\theta', D', N')\), there is an integer \(e\) with
    \begin{gather*}
      \cf_0(\zeta^{-\kappa} \phase_{\vec{z}}(c_j)) = \cf_0(\zeta^{-\kappa} \mu_j) + e, \quad
      \abs{e} \leq N', \quad d_{\theta'}(\cf_0(\zeta^{-\kappa} \mu_j)) \leq D'.
    \end{gather*}
  \end{enumerate}
\end{lemma}
\begin{proof}
  By induction on \(j\), using \cref{lem:tfhe-br,lem:tfhe-ks} for the nonlinear instructions.
  In (i), fact (a) lets us write \(\cf_i(\mu_j) = (q/p)(a + \theta_j) + d\) with \(a \in \ZZ\) and \(\abs{d} \leq D_j\), for the representative in \(\ZZ_q\).

  \emph{Inputs.}
  For \(i \in [\ell]\), \(\mu_i = \Delta x_i\), and \cref{lem:tfhe-fresh} gives (i) with \((\theta_i, D_i, N_i) = (0, p/4, E_\mathsf{fresh})\).

  \emph{Instruction \(\mathtt{lin}\).}
  The phase is linear and \(\Xi_{\TFHE}\) asserts \(c_j = \sum_{j' \in [j]} w_{j'} c_{j'} + (\veczero, e)\), so, with \(e_{j'}\) the \(e_0\) of (i) for \(j'\),
  \begin{gather*}
    \cf_0(\phase_{\vec{y}}(c_j)) = \cf_0(\mu_j) + \textstyle\sum_{j' \in [j]} w_{j'} e_{j'}, \quad
    \abs{\textstyle\sum_{j' \in [j]} w_{j'} e_{j'}} \leq \textstyle\sum_{j' \in [j]} \abs{w_{j'}} N_{j'} = N_j.
  \end{gather*}
  Writing \(\cf_0(\mu_{j'}) = (q/p)(a_{j'} + \theta_{j'}) + d_{j'}\), fact (a) gives
  \[
    \begin{aligned}
      \cf_0(\mu_j) &= e + (q/p) \textstyle\sum_{j' \in [j]} w_{j'} \theta_{j'} 
       + (q/p) \textstyle\sum_{j' \in [j]} w_{j'} a_{j'} + \sum_{j' \in [j]} w_{j'} d_{j'}, \\
      d_{\theta_j}(\cf_0(\mu_j)) &\leq d_{\theta_j}(e + (q/p) \textstyle\sum_{j' \in [j]} w_{j'} \theta_{j'}) 
       + \textstyle\sum_{j' \in [j]} \abs{w_{j'}} D_{j'} = D_j.
    \end{aligned}
  \]

  \emph{Instruction \(\mathtt{const}\).}
  The phase is \(\phase_{\vec{z}}((0, \ldots, 0, v)) = v = \mu_j\), so (i) holds with \(N_j = 0\) and \(D_j = D^{(\theta_j)}\).

  \emph{Instruction \(\mathtt{pack}\).}
  The input to packing is \(\vec{c} = \sum_{x \in [r]} u_x \cdot \SampleExtract(c_{j_x})\).
  By sample extraction and \cref{lem:tfhe-ks},
  \begin{gather*}
    \phase_{\vec{z}}(c_j) = \textstyle\sum_{x \in [r]} u_x y_x + \nu, \quad \norm{\nu}_\infty \leq E_\pks, \quad
    y_x \coloneqq \cf_0(\phase_{\vec{s}'}(c_{j_x})).
  \end{gather*}
  Writing \(\cf_0(\mu_{j_x})\) as for \(\mathtt{lin}\), fact (a) gives, for \(i \in [\varphi]\),
  \[
    \begin{aligned}
      \cf_i(\textstyle\sum_{x \in [r]} u_x y_x) &= \textstyle\sum_{x \in [r]} \cf_i(u_x) (\cf_0(\mu_{j_x}) + e_{j_x}) 
      = \cf_i(\mu_j) + \textstyle\sum_{x \in [r]} \cf_i(u_x) e_{j_x}, \\
      d_{\theta_j}(\cf_i(\mu_j)) &\leq \textstyle\sum_{x \in [r]} \abs{\cf_i(u_x)} D_{j_x} 
       + d_{\theta_j}((q/p) \textstyle\sum_{x \in [r]} \cf_i(u_x) \theta_{j_x}) 
      \leq D^{(\theta_j)} = D_j,
    \end{aligned}
  \]
  and the first line and \(\nu\) give the noise bound \(N_j\).

  \emph{Instruction \(\mathtt{bs}\).}
  \(\mathsf{ValidProg}_{\TFHE}[\boldsymbol{\beta}]\) asserts the hypotheses of \cref{lem:tfhe-honest}, including \(\beta_{\mathtt{ms}} \geq 1/2 + \delta_{\mathtt{ms}}\), and \(\Xi_{\TFHE}\) asserts, for \((\vec{c}', \wit_\ks, \wit_\bs) = \wit_{j - \ell}\),
  \begin{gather*}
    \Xi_\ks(\ksk, (c_{j_1}, \vec{c}'), \wit_\ks) = 1, \quad
    \Xi_\bs(\bk, (\SampleExtract(\vec{c}'), c_{j_2}, c_j), \wit_\bs) = 1.
  \end{gather*}
  By (i) for \(j_1\) and \cref{lem:tfhe-ks}, the hypothesis of \cref{lem:tfhe-br} holds for \(\vec{c}_1 = \vec{c}'\) with \((\mu, \theta, D, N) = (\mu_{j_1}, \theta_{j_1}, D_{j_1}, N_{j_1} + E_\ks)\), for which its \(\gamma\) is that of \(\mathsf{Rot}(j, \cdot)\).
  So \cref{lem:tfhe-br}, (i) for \(j_2\) and fact (b) give \(\omega \in \ZZ\), \(c \in \ZZ\) and \(e_a \in \ring\) such that \(c\) and \(c^\circ \coloneqq \round{\conductor \cf_0(\mu_{j_1}) / q}\) lie in the window \(\mathcal{W}_\omega\) of \cref{lem:tfhe-br} and
  \[
    \phase_{\vec{z}}(c_j) = \zeta^{-c} \cdot \mu_{j_2} + e_a, \quad \norm{e_a}_\infty \leq N_{j_2} + E_\bs.
  \]
  Let \(\kappa\) be as in (ii). As \(\mu_j = \zeta^{-c^\circ} \mu_{j_2}\), fact (b) and \(\cf_0(\zeta^{-\kappa} \zeta^{-c} \cdot v) = v_{[\kappa + c]}\) for \(v \in \ring_q\) and \(\kappa, c \in \ZZ\) give
  \begin{gather*}
    \cf_0(\zeta^{-\kappa} \phase_{\vec{z}}(c_j)) = (\mu_{j_2})_{[\kappa + c]} + e', \quad \abs{e'} \leq N_{j_2} + E_\bs, \quad
    \cf_0(\zeta^{-\kappa} \mu_j) = (\mu_{j_2})_{[\kappa + c^\circ]}.
  \end{gather*}
  Since \(\mathcal{W}_{\omega+p} = \mathcal{W}_\omega + \conductor\) and \(v_{[i + \conductor]} = v_{[i]}\), the maxima over \(\omega \in [p]\) in \(\mathsf{Rot}(j, \kappa)\) are those over \(\omega \in \ZZ\).
  Then \(e \coloneqq e' + \eta'\) for \(\eta' \coloneqq ((\mu_{j_2})_{[\kappa + c]} - (\mu_{j_2})_{[\kappa + c^\circ]}) \bmod^{\pm} q\) has \(\abs{e} \leq N_{j_2} + E_\bs + \eta = N'\) if \(\abs{\eta'} \leq \eta\), for the \(\eta\) of \(\mathsf{Rot}(j, \kappa)\).
  As \(j_2\) has type \(\MLWE{k,q}^{\mathsf{tv}}\), either \(I_{j_2 - \ell} = (\mathtt{const}, v)\), and \(\mu_{j_2} = v\) and \(\abs{\eta'} \leq \eta\) by the definition of \(\eta\), or \(I_{j_2 - \ell} = (\mathtt{pack}, (j_x, u_x)_{x \in [r]})\), and \((\mu_{j_2})_{[i]} = \sum_{x \in [r]} \cf_0(\mu_{j_x}) \cdot (u_x)_{[i]}\), and \(\mathsf{Rot}(j, \kappa)\) asserts \((u_x)_{[\kappa + c]} = (u_x)_{[\kappa + c^\circ]}\), so \(\eta' = 0 = \eta\).
  As \((\mu_{j_2})_{[\kappa + c^\circ]} = \pm \cf_i(\mu_{j_2})\) for some \(i \in [\varphi]\), (i) for \(j_2\) and fact (a) give \(d_{\theta_{j_2}}(\cf_0(\zeta^{-\kappa} \mu_j)) \leq D_{j_2}\), and \((\theta', D') = (\theta_{j_2}, D_{j_2})\), which proves (ii).
  Then (ii) for \(\kappa = 0\) is (i) for \(j\), as \(\mathsf{ValidProg}_{\TFHE}[\boldsymbol{\beta}]\) sets \((\theta_j, D_j, N_j) = \mathsf{Rot}(j, 0)\).

  \emph{Instructions \(\mathtt{ks}\) and \(\mathtt{rot}\).}
  Let \(j'\) be a wire with \(I_{j' - \ell} = (\mathtt{ks}, j_a)\).
  By \cref{lem:tfhe-honest,lem:tfhe-ks}, \(\phase_{\vec{s}'}(c_{j'}) = \phase_{\vec{z}}(c_{j_a}) + \nu\) with \(\norm{\nu}_\infty \leq E_\ks\), and \(\mu_{j'} = \mu_{j_a}\), so (i) for \(j_a\) gives (i) for \(j'\) with \((\theta_{j'}, D_{j'}, N_{j'}) = (\theta_{j_a}, D_{j_a}, N_{j_a} + E_\ks)\), as set by \(\mathsf{ValidProg}_{\TFHE}[\boldsymbol{\beta}]\).
  For a wire \(j\) with \(I_{j - \ell} = (\mathtt{rot}, j', \kappa)\), \(\mathsf{ValidProg}_{\TFHE}[\boldsymbol{\beta}]\) parses \(j'\) as such a wire with \(I_{j_a - \ell} = (\mathtt{bs}, \cdot, \cdot)\) and sets \((\theta_j, D_j, N_j - E_\ks) = \mathsf{Rot}(j_a, \kappa)\), \(\Xi_{\TFHE}\) asserts \(c_j = \zeta^{-\kappa} c_{j'}\), and \(\mu_j = \zeta^{-\kappa} \mu_{j'} = \zeta^{-\kappa} \mu_{j_a}\).
  Hence \(\cf_0(\phase_{\vec{s}'}(c_j)) = \cf_0(\zeta^{-\kappa} \phase_{\vec{z}}(c_{j_a})) + \cf_0(\zeta^{-\kappa} \nu)\) with \(\abs{\cf_0(\zeta^{-\kappa} \nu)} \leq E_\ks\) by fact (b), and (ii) for \(j_a\) gives (i).
  \qed
\end{proof}

\begin{proof}[Proof of \cref{thm:tfhe-xi-correct}]
  The relation \(\Xi_{\TFHE}[\cF]\) is NP, as \(\cF\) is efficiently decidable, the bounds of \cref{def:tfhe-relation} are computable in polynomial time, and a witness consists of \(T \leq \abs{f}\) wires and advice whose entries lie in \(\ring_q\) or \(\ZZ_\conductor\) or are bounded in norm by the bounds of \cref{def:tfhe-relation}, so it has size polynomial in \(\secpar\) and \(\abs{f}\). By \cref{fig:tfhe-relation}, every tuple has a statement with \(f \in \cF\) and ciphertexts in \(\MLWE{k,q}^{\ell} \times \MLWE{k,q}^{\ell'}\), so it lies in the statement space of \cref{def:tfhe-relation} and, as \(\cC = \MLWE{k,q}\), of \cref{def:FHE-correctness}.
  We show the three conditions of \cref{def:FHE-correctness}, with both probabilities equal to \(0\).

  \emph{First condition.}
  Let \(x \in \ZZ_p\) and \(\ct \in \enc(\pk, x)\).
  Since \(\cF \neq \emptyset\) and programs have \(\ell \geq 1\), \(\mathsf{ValidProg}_{\TFHE}[\boldsymbol{\beta}]\) asserts \(p/4 + E_\mathsf{fresh} < q/(2p)\), so \(\dec(\sk, \ct) = x\) by \cref{lem:tfhe-fresh} and fact (c).

  \emph{Second condition.}
  For \(\wit = \emptystring\), \(\Xi_{\TFHE}[\cF]\) checks exactly that \(\pk\) parses, \(f \in \cF\), the ciphertexts lie in \(\MLWE{k,q}^{\ell} \times \MLWE{k,q}^{\ell'}\) and \((\ct'_t)_{t \in [\ell']} = \Eval(\pk, f, (\ct_i)_{i \in [\ell]})\), which holds for the tuples of the second condition by \cref{def:tfhe-programs}.

  \emph{Third condition.}
  Fix an output \((f, (x_i, \ct_i)_{i \in [\ell]}, (\ct'_t)_{t \in [\ell']}, \wit)\) of \(\adv\). Write the corresponding statement as \(\stmt \coloneqq ((\pk, f), (\ct_i)_{i \in [\ell]}, (\ct'_t)_{t \in [\ell']})\), and assume \((\pubparam, \stmt, \wit) \in \Xi_{\TFHE}[\cF]\), \(x_i \in \ZZ_p\) and, as \((x_i, \ct_i) \in Q\), \(\ct_i \in \enc(\pk, x_i)\).
  It suffices to show \(\dec(\sk, \ct'_t) = f_t(\vec{x})\) for every \(t \in [\ell']\), where \(\vec{x} = (x_i)_{i \in [\ell]}\).
  If \(\wit = \emptystring\), then \((\ct'_t)_{t \in [\ell']} = \Eval(\pk, f, (\ct_i)_{i \in [\ell]})\).
  For \(T = 0\), this means \(\ct'_t = \ct_{o_t}\), which decrypts to \(x_{o_t} = f_t(\vec{x})\) by the first condition and fact (c).
  For \(T \geq 1\), \(\Xi_{\TFHE}[\cF]\) accepts the same statement with the trace \(\wit^*\) of this evaluation, which is non-empty, by \cref{lem:tfhe-honest}, whose bounds are the first assertions of \(\mathsf{ValidProg}_{\TFHE}[\boldsymbol{\beta}](f)\).
  So we may assume \(\wit \neq \emptystring\), and let \(\mu_j\), \(\theta_j\), \(D_j\) and \(N_j\) be as in \cref{lem:tfhe-wires}.
  Let \(t \in [\ell']\).
  The procedure \(\mathsf{ValidProg}_{\TFHE}[\boldsymbol{\beta}]\) asserts \(\theta_{o_t} = 0\) and \(D_{o_t} + N_{o_t} < q/(2p)\).
  By \cref{lem:tfhe-wires}, item~(i), for \(o_t\) and fact (a), the representatives satisfy
  \[
    \cf_0(\mu_{o_t}) = (q/p) a + d,
    \quad
    \cf_0(\phase_{\vec{z}}(\ct'_t)) = (q/p) a + d + e + q t'
  \]
  for some \(a, t' \in \ZZ\), \(\abs{d} \leq D_{o_t}\) and \(\abs{e} \leq N_{o_t}\).
  By fact (c), \(f_t(\vec{x}) = a \bmod p = \dec(\sk, \ct'_t)\).
  \qed
\end{proof}

At the parameters of \cref{tab:params}, validity also fails independently of the noise of the inputs.
As \(\beta_{\mathtt{ms}} \geq 1/2\), the radius \(\gamma\) of \(\mathsf{Rot}\) is at least \((n+1)/2 > \conductor/2\), so every window \(\mathcal{W}_\omega\) contains all residues modulo \(\conductor\).
For a \(\mathtt{const}\) test vector, \(\eta\) is then the largest difference of two of its coefficients, about \(\Delta > q/(2p)\) unless it is constant, and the assertion for \(\mathtt{pack}\) forces \(u_x = 0\).
So only programs whose outputs are linear in their inputs are valid at these parameters, and this persists with the sharper bound \((w_{\max} + 1)\beta_{\mathtt{ms}} = 62.5\) in place of \((n+1)\beta_{\mathtt{ms}}\), as \(\gamma > \conductor/(2p) = 32\) still lets each window meet the coefficients of two adjacent messages.

\section{Reducing \texorpdfstring{\(\Xi_{\TFHE}\)}{Xi-TFHE} to \RoKoko}\label{sec:tfhe-rok}

\paragraph{The argument system.}
We prove membership in \(\Xi_{\TFHE}[\cF]\) with a chain of reductions of knowledge (\cref{def:rok}). The chain ends in \RoKoko~\cite{KLNOT26}, a lattice-based succinct argument for vectors over a cyclotomic ring, which we use as a black box~\cite[Sec.~8]{KLNOT26}.
The reductions before \RoKoko's only have to produce an instance of its functional-sumcheck relation \(\Xi^{\mathsf{sum}}_{\mathsf{COM}}\), in which the multilinear extensions (\cref{sec:tour-sumcheck}) of a committed witness and of its conjugate satisfy sumcheck claims and the witness has bounded \(\ell_2\)-norm~\cite[Sec.~4]{KLNOT26}.
\RoKoko's extractors recover a witness of norm at most \(\beta'\), which may exceed the bound \(\beta\) of an honest witness~\cite[Sec.~5]{KLNOT26}. The Fiat--Shamir transform makes the chain non-interactive (\cref{rem:rok-fs}).

\paragraph{The chain.}
The proof is the chain
\[
  \Xi_{\TFHE}[\cF] \xrightarrow{\Pi_{\mathsf{ARITH}}} \Xi_{\mathsf{arith}} \xrightarrow{\Pi_{\mathsf{BRIDGE}}} \Xi^{\mathsf{sum}}_{\mathsf{COM}} \xrightarrow{\text{\RoKoko}} \bin.
\]
\(\Pi_{\mathsf{ARITH}}\) encodes the evaluation trace as short ring elements subject to the constraints in \cref{sec:tour-summary}. The bridge descends to a smaller ring, commits to the trace and batches the constraints into sumcheck claims (\cref{def:tour-roks}).

We use the chain, made non-interactive, as the argument \(\Pi\) of \cref{sec:construction}.
Let \(\Xi^+_{\TFHE}[\cF]\) be \(\Xi_{\TFHE}[\cF]\) with \(\boldsymbol{\beta}_\Xi\) replaced by the larger bounds \(\boldsymbol{\beta}^+_\Xi\) that account for extraction (\cref{sec:tour-formal}).
By \cref{thm:tfhe-xi-correct}, \(\TFHE\) is \(\Xi^+_{\TFHE}[\cF]\)-correct for programs that are valid for \(\boldsymbol{\beta}^+ \coloneqq (\boldsymbol{\beta}^+_\Xi, \beta_\ring, \beta_{\ring,\ks})\), so the chain has to be knowledge sound towards \(\Xi^+_{\TFHE}[\cF]\) and correct on honest evaluations.
The chain needs no zero-knowledge, since anyone can compute the trace from the statement.

The parameter conditions (A1)--(A6) are given in \cref{sec:tour-formal}.

\paragraph{Statements.}
Let \(\Xi^{\mathsf{sis}}\) be the relation of short kernel vectors of \RoKoko's commitment key, the vanishing SIS (vSIS) problem~\cite[Def.~1, Sec.~4]{KLNOT26}. For a relation \(\Xi\) of the chain, \(\Xi[\beta]\) bounds the norm of the committed witness by \(\beta\), and \(\Xi[\beta'] \lor \Xi^{\mathsf{sis}}\) also accepts such a vector, which \RoKoko's extractor may find instead of a witness. A wire is public, and not committed, if the verifier computes it from the statement, and \(\cF\) is an efficiently decidable class of programs in which only linear instructions and bootstrappings read committed wires other than outputs (\cref{sec:tour-steps}).
In the knowledge error, \(J\) and \(J_{\mathsf{n}}\) are the numbers of batched linear and norm constraints, \(m_{\mathsf{cc}}\) and \(m_{\mathsf{n}}\) their repetitions, \(n_{\mathsf{zc}}\) the number of variables of the CMux sumcheck over the \(T_\bs\) bootstrappings, and \(\FF_{q^{\mathfrak{a}}}\) the subfield of the challenges of \(\Pi_{\mathsf{CMux}}\) (\cref{sec:tour-ct-batch,sec:tour-cmux-sumcheck,sec:tour-slots,sec:tour-sumcheck,sec:tour-descent}).
\Cref{tab:tour-roks} lists the reductions, rows 0--5 defined in \cref{def:tour-roks} and rows 6--8 \RoKoko's~\cite{KLNOT26}, with their knowledge errors under the hypotheses of \cref{thm:tour-ks}.

\begin{table}[tp]
  \centering
  \caption{The reductions of knowledge of the chain.}
  \label{tab:tour-roks}
  \vspace{0.3\baselineskip}
  \small
  \renewcommand{\arraystretch}{1.25}
  \setlength{\tabcolsep}{3pt}
  \adjustbox{max width=\linewidth}{%
  \begin{tabular}{@{}r l l l@{}}
    \toprule
    \# & RoK & Relations & Knowledge error \(\kappa\) \\
    \midrule
    0 & \(\Pi_{\mathsf{ARITH}}\) & \(\Xi_{\TFHE}[\cF] \to \Xi_{\mathsf{arith}}\) & \(0\) (towards \(\Xi^+_{\TFHE}[\cF]\)) \\
    1 & \(\check{\Pi}\) & \(\Xi_{\mathsf{arith}} \to \check{\Xi}_{\mathsf{arith}}\) & \(0\) \\
    2 & \(\Pi_{\mathsf{com}}\) & \(\check{\Xi}_{\mathsf{arith}} \to \Xi_1\) & \(0\) \\
    3 & \(\Pi_{\mathsf{cc}}\) & \(\Xi_1 \to \Xi_2\) & \((\log J / q)^{m_{\mathsf{cc}}} + (\log J_{\mathsf{n}} / q)^{m_{\mathsf{n}}}\) \\
    4 & \(\Pi_{\mathsf{CMux}}\) & \(\Xi_2 \to \Xi_3\) & \((1 + n_{\mathsf{zc}})/q^{\resdegsub} + (3n_{\mathsf{zc}} + 1)/q^{\mathfrak{a}}\) \\
    5 & \(\Pi_{\mathsf{enc}}\) & \(\Xi_3 \to \Xi^{\mathsf{sum}}_{\mathsf{COM}}\) & \(0\) \\
    6 & \(\Pi_{\mathsf{lin}}\) & \(\Xi^{\mathsf{sum}}_{\mathsf{COM}} \to \Xi^{\mathsf{lin}}_{\mathsf{COM}}\) & as in \cite[Lem.~11]{KLNOT26} \\
    7 & \(\Pi_{\mathsf{fold\text{-}split}} \circ \Pi_{\mathsf{proj}}\) & \(\Xi^{\mathsf{lin}}_{\mathsf{COM}} \to \Xi^{\mathsf{sum}}_{\mathsf{COM}}\) & as in \cite[Lem.~7--9]{KLNOT26} \\
    8 & \(\Pi_{\mathsf{final}}\) & \(\Xi^{\mathsf{lin}}_{\mathsf{COM}} \to \Xi_{\mathsf{acc}}\) & \(0\) \\
    \bottomrule
  \end{tabular}}
\end{table}

\begin{theorem}[Correctness]\label{thm:tour-correct}
  Under (A1)--(A6), \(\Pi_{\mathsf{BRIDGE}} \circ \Pi_{\mathsf{ARITH}} \colon \Xi_{\TFHE}[\cF] \to \Xi^{\mathsf{sum}}_{\mathsf{COM}}[\beta]\) is perfectly correct on the tuples whose witness is empty or an honest evaluation trace in which every collection meets its bound (\cref{lem:tour-arith}(1)).
\end{theorem}

\begin{theorem}[Knowledge Soundness]\label{thm:tour-ks}
  Under (A1) and (A4), if \(2\beta'^2 < q\), then \(\Pi_{\mathsf{BRIDGE}} \circ \Pi_{\mathsf{ARITH}}\) is knowledge sound from \(\Xi^+_{\TFHE}[\cF] \lor \Xi^{\mathsf{sis}}\) to \(\Xi^{\mathsf{sum}}_{\mathsf{COM}}[\beta'] \lor \Xi^{\mathsf{sis}}\), with knowledge error
  \[
    \kappa = \Bigl(\frac{\log J}{q}\Bigr)^{m_{\mathsf{cc}}} + \Bigl(\frac{\log J_{\mathsf{n}}}{q}\Bigr)^{m_{\mathsf{n}}} + \frac{1 + n_{\mathsf{zc}}}{q^{\resdegsub}} + \frac{3n_{\mathsf{zc}} + 1}{q^{\mathfrak{a}}},
  \]
  extraction overhead \(4\), independent of \(\secpar\), of the prover and of \(n\) and \(T_\bs\), and polynomial extraction time.
\end{theorem}
The error \(\kappa\) depends on the statement through \(f\), via \(J\), \(J_{\mathsf{n}}\) and \(n_{\mathsf{zc}}\), as allowed by \cref{def:rok-ks}. All intermediate statements contain the same \(f\), so the suprema in \cref{lem:rok-composition} equal these values.

The chain, made non-interactive, gives the soundness of the instantiated scheme.
Let \(\Xi^{\vee}[\cF] \coloneqq \Xi^+_{\TFHE}[\cF] \lor \Xi^{\mathsf{sis}}\), with the statement space of \(\Xi_{\TFHE}[\cF]\), and let \(\epsilon_{\mathsf{sis}}(\secpar, t)\) bound the probability that an adversary running in time at most \(t\) in \(\Exp\mhyphen\mathsf{Corr}\) (\cref{fig:FHE-correctness}) outputs a witness of \(\Xi^{\mathsf{sis}}\).
\begin{corollary}[Soundness of the instantiation]\label{cor:tour-sound}
  Let \(\emptyset \neq \cF \subseteq \mathsf{ValidProg}_{\TFHE}[\boldsymbol{\beta}^+]\) be as above.
  If the Fiat--Shamir transform of the chain is knowledge sound for \(\Xi^{\vee}[\cF]\) and \((\cZ_\FHE, \cO_\FHE)\), then \(\vFHE\) for \(\TFHE\) and this transform has the soundness error of \cref{thm:vfhe-soundness} with \(\epsilon_{\mathsf{corr}} = \epsilon_{\mathsf{sis}}\).
\end{corollary}
We prove \cref{cor:tour-sound} in \cref{sec:tour-formal}.
Under the vSIS assumption~\cite[Def.~1]{KLNOT26} for the parameters of \(\Xi^{\mathsf{sis}}\), \(\epsilon_{\mathsf{sis}}(\secpar, t(\secpar))\) is negligible for every polynomial \(t\), and the transform's knowledge soundness is heuristic (\cref{rem:rok-fs}).

\begin{remark}[Verifier cost]\label{rem:tour-verifier}
  The verifier reads \(\bk\) once to weight the CMux sumcheck, independently of the number of blind rotations, computes the weights of (E5) and (E6) in time linear in \(\abs{f}\), and reads \(\ksk\) once per \(\mathtt{bs}\) instruction, i.e.\ \(320\) ring elements at the parameters of \cref{tab:params}, against \(64{,}800\) ring products for one blind rotation.
  So the verifier of our instantiation is linear in \(\abs{f}\), and its time measured in \cref{tab:bench-rounds} is almost constant in the number of bootstrappings.
\end{remark}

\subsection{Constant Coefficients and Random Combinations}\label{sec:tour-ct}
\begin{lemma}\label{lem:tour-ct}
  For \(a, b \in \ring\), \(\cf_0(a \bar{b}) = \inner{\cf(a)}{\cf(b)}\)~\cite[Lem.~2.4 (ePrint)]{C:LyuNguPla22}, and \(\cf_0(\zeta^{-i} a) = \cf_i(a)\) for every \(i \in [\varphi]\).
  Hence \(\cf_0(\inner{\vec{a}}{\bar{\vec{b}}}) = \inner{\cf(\vec{a})}{\cf(\vec{b})}\) for vectors \(\vec{a}, \vec{b} \in \ring^m\).
  In particular, \(\cf_0(x \bar{x}) = \norm{x}^2\) and \(\cf_0(x \bar{\mathsf{1}}) = \sum_{i \in [\varphi]} \cf_i(x)\) for \(x \in \ring\) and the all-ones element \(\mathsf{1} \coloneqq \sum_{i \in [\varphi]} \zeta^i\).
\end{lemma}
\begin{proof}
  For \(i, j \in [\varphi]\), the exponent \(j - i\) lies in \((-\varphi, \varphi)\).
  The constant coefficient of \(\zeta^{j-i}\) is \(1\) if \(j = i\) and \(0\) otherwise, since \(\zeta^{c} = -\zeta^{c + \varphi}\) with \(0 < c + \varphi < \varphi\) for \(-\varphi < c < 0\).
  Writing \(a = \sum_{j \in [\varphi]} a_j \zeta^j\), we get \(\cf_0(\zeta^{-i} a) = a_i\).
  Writing \(b = \sum_{i \in [\varphi]} b_i \zeta^i\), so that \(\bar{b} = \sum_{i \in [\varphi]} b_i \zeta^{-i}\), we get \(\cf_0(a \bar{b}) = \sum_{i \in [\varphi]} b_i \cf_0(\zeta^{-i} a) = \sum_{i \in [\varphi]} a_i b_i\).
  The vector version follows by summing over the entries.
  \qed
\end{proof}

\begin{lemma}[Random Combinations]\label{lem:tour-rlc}
  \leavevmode
  \begin{enumerate}
    \item Let \(\Gamma_0, \ldots, \Gamma_{m-1} \in \ring_q\), not all zero, and let \(\boldsymbol{\xi} \in \ring_q^m\) be uniform.
    Then \(\prob{\sum_{i \in [m]} \xi_i \Gamma_i = 0} \le q^{-\mathfrak{e}}\).
    \item Let \(J = 2^m\), let \(\boldsymbol{\Gamma} \in \ZZ_q^J\) be non-zero, and let \(\vec{r} \in \ZZ_q^m\) be uniform.
    Then \(\prob{\sum_{j \in [J]} \eq(\vec{r}, j) \Gamma_j = 0} \le m/q\), where \(\eq\) is defined in \cref{sec:tour-sumcheck} and \(j\) is identified with its bit string.
  \end{enumerate}
\end{lemma}
\begin{proof}
  Both items reduce to statements over a field. For (1), we work slot by slot in \(\FF_{q^{\mathfrak{e}}}\), using the slot decomposition~\cite[Sec.~2.1]{EPRINT:KLOT25}, under which a uniform element of \(\ring_q\) has independent uniform slot components. For (2), we work in the field \(\ZZ_q\), as \(q\) is prime.
  (1) Some \(\Gamma_{i}\) is non-zero in some slot, where it is an invertible element \(d\) of \(\FF_{q^{\mathfrak{e}}}\).
  In that slot the sum is \(\xi_{i} d\) plus a term independent of \(\xi_{i}\), and \(\xi_{i} d\) is uniform in \(\FF_{q^{\mathfrak{e}}}\), so the slot is zero with probability exactly \(q^{-\mathfrak{e}}\).
  (2) The sum is the multilinear extension of \(\boldsymbol{\Gamma}\) evaluated at \(\vec{r}\)~\cite[Lem.~3.6]{Thaler23}.
  It is a non-zero polynomial, since it agrees with \(\boldsymbol{\Gamma} \neq \veczero\) on \(\bin^m\), of total degree at most \(m\), so the Schwartz--Zippel lemma~\cite[Lem.~3.3]{Thaler23} over the field \(\ZZ_q\) gives the bound.
  \qed
\end{proof}

\subsection{The Arithmetized Relation}\label{sec:tour-steps}
TFHE is the scheme of \cref{def:tfhe-scheme}, with the notation of \cref{sec:notation,sec:tfhe,sec:tfhe-relation}.

Until \(\check{\Pi}\) (\cref{sec:tour-descent}), the argument system uses the ring and modulus of TFHE.

We define the arithmetized relation \(\Xi_{\mathsf{arith}}\) for TFHE programs (\cref{def:tfhe-programs}), and with it the reduction \(\Pi_{\mathsf{ARITH}} \colon \Xi_{\TFHE}[\cF] \to \Xi_{\mathsf{arith}}\).
Its witness, the arithmetized trace, consists of the non-public wires and the advice of the \(\mathtt{bs}\) instructions, which \(\Pi_{\mathsf{com}}\) commits to later, and its constraints are the families (E1)--(E7) of \cref{sec:tour-summary}.
\begin{itemize}
  \item \emph{Public wires.} The input wires \(c_i = \ct_i\), known from the statement, the wires of \(\mathtt{const}\) instructions, known from \(f\), and the wire of every other instruction except \(\mathtt{bs}\) whose input wires are all public or output wires are public and are not committed. The verifier computes the last ones as \(\Eval\) does. An instruction reading an output wire \(c_{o_t}\) reads the claimed output \(\ct'_t\) in its place, which the constraint \(c_{o_t} = \ct'_t\) justifies.
  \item \emph{Verifier-side instructions.} We take \(\cF\) to contain only programs in which every \(\mathtt{rot}\), \(\mathtt{pack}\) and \(\mathtt{ks}\) instruction reads public or output wires only, so that, by the previous rule, their wires are public and they contribute no constraints. The key switch of a bootstrapping is part of the \(\mathtt{bs}\) instruction (\cref{sec:tour-ks}). In particular, every wire of type \(\MLWE{k,q}^{\mathsf{tv}}\) is public, since it is the wire of a \(\mathtt{const}\) or \(\mathtt{pack}\) instruction.
  \item \emph{Committed wires.} The wire of every other instruction is committed, through the \(B_{\mathsf{com}}\)-ary digits of its coefficients (\cref{sec:tour-norms}).
  \item \emph{Advice.} The \(\mathtt{bs}\) instructions add the advice of \cref{sec:tour-ks,sec:tour-ms,sec:tour-onehot,sec:tour-cmux}.
\end{itemize}
Constraints are stated directly on the wires they read, public or committed. The claimed outputs are tied to their wires by \(c_{o_t} = \ct'_t\), which is part of (E6) for a committed output wire and checked by the verifier for a public wire.

\subsubsection{The \texorpdfstring{\(B_{\mathsf{com}}\)}{Bcom}-ary digits and norm constraints.}\label{sec:tour-norms}
Ciphertexts have large coefficients. The prover commits to a ciphertext \(\vec{c}\) through the balanced \(B_{\mathsf{com}}\)-ary decomposition of \(\vec{c}\) in \((-q/2, q/2)\), i.e.\ \(\vec{c} = \sum_{l \in [D_{\mathsf{com}}]} B_{\mathsf{com}}^l \vec{c}^{(l)}\) with \(B_{\mathsf{com}}\)-ary digits \(\vec{c}^{(l)}\) whose coefficients lie in \([-B_{\mathsf{com}}/2, B_{\mathsf{com}}/2]\), so that every committed element is short. Then \(D_{\mathsf{com}}\) digits suffice once \((B_{\mathsf{com}}/2)(B_{\mathsf{com}}^{D_{\mathsf{com}}} - 1)/(B_{\mathsf{com}} - 1) \ge q/2\), e.g.\ \(D_{\mathsf{com}} = 7\) for \(B_{\mathsf{com}} = 2^8\) and \(q < 2^{50}\).
The relation accepts any \(B_{\mathsf{com}}\)-ary digits in this range with this sum, since only \(\vec{c} \bmod q\) enters the constraints.

\Cref{def:tfhe-relation} bounds, for every bootstrapping, the \(\ell_2\)-norm of all its decomposition digits and that of all its errors, separately for the blind rotation and for the key switch.
These values are committed through balanced \(B_{\mathsf{com}}\)-ary digits as well. A value \(\vec{u}\) with \(\norm{\vec{u}}_\infty < B_{\mathsf{com}}^{D}/2\) is \(\vec{u} = \sum_{\kappa \in [D]} B_{\mathsf{com}}^\kappa \vec{u}^{(\kappa)}\) over \(\ZZ\), with \(B_{\mathsf{com}}\)-ary digits whose coefficients lie in the accepted range \([-B_{\mathsf{com}}/2, B_{\mathsf{com}}/2]\).
For one bootstrapping and one of its four kinds of bounded values, namely the decomposition digits \((\vec{u}_i)_{i \in [n]}\) and the errors \((\boldsymbol{\rho}_i)_{i \in [n]}\) of the blind rotation and the decomposition digits \((\vec{d}_v)_{v \in [k]}\) and the errors \((\rho_{\ks,v})_{v \in [k]}\) of the key switch, the \(B_{\mathsf{com}}\)-ary digits at one position \(\kappa\) form a \emph{collection} \(G\).
Each collection has a public bound \(E_G\), which depends only on the kind of values and the position \(\kappa\), not on the bootstrapping, and the prover commits to a \emph{slack} element \(s_G \in \ring\) with \(\norm{s_G}^2 = E_G - \sum_{w \in G} \norm{w}^2\), which exists when the squared norm \(\sum_{w \in G} \norm{w}^2\) of the collection is at most \(E_G\), by Lagrange's four-square theorem, as \(\varphi \ge 4\).
The implementation sets each \(E_G\) to the mean of the honest squared norm plus eight standard deviations, below the worst case of (A6) (\cref{sec:tour-formal}), so an honest trace exceeds some bound, and the prover aborts, with probability about \(2^{-47}\) per bootstrapping.
The constraint of the collection is the constant-coefficient statement
\[
  \cf_0\bigl(\textstyle\sum_{w \in G} w \bar{w} + s_G \bar{s}_G\bigr) = E_G \bmod q.
\]
The squared norms of the collections are then bounded by \cref{lem:tour-norm}.

\subsubsection{The key switch.}\label{sec:tour-ks}
An instruction \((\mathtt{bs}, j, j')\) reads a ciphertext wire \(c_j = (a'_0, \ldots, a'_{k-1}, b') \in \MLWE{k,q}\), public or committed, and a public test-vector wire \(c_{j'}\) (\cref{sec:tour-steps}).
The advice of its key switch is the key-switched ciphertext \(\vec{c}' \in \MLWE{k_s,q}\), committed through the \(B_{\mathsf{com}}\)-ary digits of its coefficients, and the decomposition digits \(\vec{d}_v \in \ring^{\ell_\ks}\) and errors \(\rho_{\ks,v} \in \ring\), \(v \in [k]\), committed through their \(B_{\mathsf{com}}\)-ary digits and the slack elements of their collections (\cref{sec:tour-norms}). Their constraints are (E5) and (E7).

\subsubsection{Reading a ring ciphertext as an LWE ciphertext.}\label{sec:tour-packing}
For the key-switched ciphertext \(\vec{c}' = (\hat{a}_0, \ldots, \hat{a}_{k_s-1}, \hat{b}) \in \MLWE{k_s,q}\) of a bootstrapping (\cref{sec:tour-ks}), \(\SampleExtract(\vec{c}') = (\vec{a}, b)\) of \cref{fig:tfhe} has the entries \(a_{m\varphi + i} = \cf_i(\bar{\hat{a}}_m) = \cf_0(\zeta^{-i} \bar{\hat{a}}_m)\) for \(m\varphi + i < n\) and \(b = \cf_0(\hat{b})\), since \(\cf_0(\bar{x}) = \cf_0(x)\) and \(\cf_i(\bar{x}) = -\cf_{\varphi-i}(x)\) for \(i \neq 0\) (\cref{lem:tour-ct}).
Conjugation is \(\ZZ_q\)-linear, so each entry is the constant coefficient of an element linear in \(\vec{c}'\), hence in committed elements.

\subsubsection{Modulus switching by binary decomposition.}\label{sec:tour-ms}
For every entry \(c\) of \((\vec{a}, b)\), with the shift \(h = h_{\mathsf{m}}\) for the mask entries and \(h = h_{\mathsf{b}}\) for the body, the prover commits to the bits \(\pi_t\) of \((c + h) \bmod q\), and the switched value is linear in them. As \(2^{T_q} > q\), binary \(\pi_t\) with \(\sum_{t \in [T_q]} 2^t \pi_t = c + h \bmod q\) may also be the bits of the representative plus \(q\).
\begin{lemma}[Modulus Switch by Binary Decomposition]\label{lem:tour-ms}
  Let \(\beta^+_{\mathtt{ms}} \coloneqq \max(\beta_{\mathtt{ms}}, 1/2) + \conductor(2^{T_q} - q)/q\).
  Let \(c, h \in \ZZ_q\), let \(\pi_0, \ldots, \pi_{T_q - 1} \in \bin\) with \(\sum_{t \in [T_q]} 2^t \pi_t = c + h \bmod q\), and let \(\tilde{c} \coloneqq \sum_{t \in [\log \conductor]} 2^t \pi_{T_q - \log \conductor + t}\).
  \begin{enumerate}
    \item If the \(\pi_t\) are the bits of \((c + h) \bmod q\), then \(\tilde{c}\) is the output of \(\ModSwitch\) for the entry \(c\) with shift \(h\).
    \item In any case, \(\tilde{c} \in [\conductor]\) and \(\tilde{c} \in \conductor (c + h)/q - 1/2 + [-\beta^+_{\mathtt{ms}}, \beta^+_{\mathtt{ms}}] + \conductor\ZZ\).
  \end{enumerate}
\end{lemma}
\begin{proof}
  (1) This is the definition of \(\ModSwitch\) (\cref{fig:tfhe}).
  (2) Let \(x \coloneqq \sum_{t \in [T_q]} 2^t \pi_t \in [0, 2^{T_q})\), so that \(\tilde{c} = \tfloor{x / 2^{T_q - \log \conductor}} \in [\conductor]\) and \(\conductor x/q = \conductor(c + h)/q + \conductor m\) for some \(m \in \ZZ\).
  Then \(\conductor x/q - x/2^{T_q - \log \conductor} = x \conductor (2^{T_q} - q)/(q 2^{T_q}) \in [0, \conductor (2^{T_q} - q)/q)\), and \(\tilde{c} \in (x/2^{T_q - \log \conductor} - 1, x/2^{T_q - \log \conductor}]\), so \(\tilde{c} - (\conductor x/q - 1/2) \in (-1/2 - \conductor(2^{T_q} - q)/q, 1/2]\).
  \qed
\end{proof}

\paragraph{Binary decomposition.}
Write \(\vec{c}' = (\hat{a}_0, \ldots, \hat{a}_{k_s-1}, \hat{b})\), so that the mask entry \(x = m\varphi + i'\) is \(a_x = \cf_{i'}(\bar{\hat{a}}_m)\) and the body is \(b = \cf_0(\hat{b})\) (\cref{sec:tour-packing}).
The bits of all coefficients of \(\bar{\hat{a}}_m + h_{\mathsf{m}} \mathsf{1}\) are committed through their \emph{exact binary decomposition}, binary elements \(\pi_{m,t}\), \(t \in [T_q]\), where coefficient \(i'\) of \(\pi_{m,t}\) is bit \(t\) of \((\cf_{i'}(\bar{\hat{a}}_m) + h_{\mathsf{m}}) \bmod q\), including the unused positions \(m\varphi+i'\ge n\) of the last block, with \(\mathsf{1}\) as in \cref{lem:tour-ct}. This decomposition is not balanced, as its digits are the bits in \(\bin\) of a representative in \([0, q)\).
The \(T_q\) bits of the representative of \(b + h_{\mathsf{b}}\) are the coefficients \(0, \ldots, T_q - 1\) of one more binary element \(\pi_{\mathsf{b}}\), as \(T_q \le \varphi\).
With \(\psi \coloneqq \sum_{t \in [T_q]} 2^t \zeta^t\) and \(\psi' \coloneqq \sum_{t \in [\log \conductor]} 2^t \zeta^{T_q - \log \conductor + t}\), \cref{lem:tour-ct} gives \(\cf_0(\pi_{\mathsf{b}} \bar{\psi}) = \sum_{t \in [T_q]} 2^t \cf_t(\pi_{\mathsf{b}})\), the integer \(\cf_0(\pi_{\mathsf{b}} \bar{\psi}')\) of its top \(\log \conductor\) bits, and \(\cf_0(\zeta^{-i'} \pi_{m,t}) = \cf_{i'}(\pi_{m,t})\). The constraints (E2) of \cref{sec:tour-summary} state that these bits are those of the shifted entries and that their top bits are the switched values.

\subsubsection{The switched values in the exponent.}\label{sec:tour-onehot}
\(\BlindRotate\) multiplies by \(\zeta^{-\tilde{b}}\) and \(\zeta^{\tilde{a}_i}\) (\cref{fig:tfhe}). The prover commits to each such root of unity \(\zeta^{\tilde{c}}\) through a \emph{one-hot} vector \(\vec{e} \in \bin^{\conductor}\), with \(e_j = 1\) exactly for \(j = \tilde{c}\), split into two ring elements with \(\cf(e^{(0)}) = (e_0, \ldots, e_{\varphi-1})\) and \(\cf(e^{(1)}) = (e_\varphi, \ldots, e_{\conductor-1})\).
With \(\mathsf{1}\) as in \cref{lem:tour-ct} and \(\vartheta \coloneqq \sum_{j \in [\varphi]} j \zeta^j\), the switched value is the derived integer
\[
  \tilde{c} \coloneqq \cf_0(P), \qquad P \coloneqq (e^{(0)} + e^{(1)}) \bar{\vartheta} + \varphi e^{(1)} \bar{\mathsf{1}}.
\]

\begin{lemma}[One-Hot Exponents]\label{lem:tour-onehot}
  Let \(\conductor < q\). If \(\vec{e}\) is binary and \(\cf_0\bigl((e^{(0)} + e^{(1)}) \bar{\mathsf{1}}\bigr) = 1 \bmod q\), then \(\vec{e}\) is the unit vector with index \(\tilde{c} = \cf_0(P) \in [\conductor]\), and \(\zeta^{\tilde{c}} = e^{(0)} - e^{(1)}\) in \(\ring\).
\end{lemma}
\begin{proof}
  By \cref{lem:tour-ct}, the two constant coefficients are \(\sum_{j \in [\conductor]} e_j\) and \(\sum_{j \in [\varphi]} j e_j + \sum_{j \in [\varphi]} (j + \varphi) e_{\varphi + j} = \sum_{j \in [\conductor]} j e_j\).
  As \(\vec{e}\) is binary, the first is an integer in \([0, \conductor]\), and \(\conductor < q\), so it equals \(1\) over \(\ZZ\) and \(\vec{e}\) is the unit vector with some index \(y \in [\conductor]\), which is \(\tilde{c}\) by the second.
  If \(y < \varphi\), then \(e^{(0)} = \zeta^y\) and \(e^{(1)} = 0\). Otherwise, \(e^{(1)} = \zeta^{y - \varphi} = -\zeta^{y}\).
  \qed
\end{proof}
So \(\zeta^{\tilde{c}}\), \(\zeta^{-\tilde{c}} = \overline{\zeta^{\tilde{c}}}\) and \(P\) are linear in committed elements.
We index these objects by the entry \(x \in [n+1]\) they belong to, as in \(\vec{e}_x\), \(e^{(0)}_x\), \(e^{(1)}_x\), \(P_x\) and \(\tilde{c}_x\), and write \(\tilde{a}_x = \tilde{c}_x\) for the switched mask entries, \(x \in [n]\), and \(\tilde{b} = \tilde{c}_n\) for the switched body, as in \cref{fig:tfhe-relation}.

\subsubsection{The CMux chain.}\label{sec:tour-cmux}
The advice of the CMux steps \(\acc_{i+1} = \acc_i + \bk_i \cdot \mat{G}_\bs^{-1}\bigl((\zeta^{\tilde{a}_i} - 1)\acc_i\bigr)\) of \(\BlindRotate\) (\cref{fig:tfhe}) is the decomposition digits \(\vec{u}_i \in \ring^{(k+1)\ell_\bs}\) and errors \(\boldsymbol{\rho}_i \in \ring^{k+1}\), committed through their \(B_{\mathsf{com}}\)-ary digits and the slack elements of their collections (\cref{sec:tour-norms}).
The accumulators are the derived values \(\acc_0 \coloneqq \overline{\zeta^{\tilde{b}}} \cdot c_{j'}\) and \(\acc_i \coloneqq \acc_0 + \sum_{i'' \in [i]} \bk_{i''} \vec{u}_{i''}\), linear in committed elements as \(c_{j'}\) and \(\bk\) are public and \(\zeta^{-\tilde{b}} = \overline{e^{(0)}_n - e^{(1)}_n}\).

\subsubsection{The constraints of \texorpdfstring{\(\Xi_{\mathsf{arith}}\)}{Xi-arith}.}\label{sec:tour-summary}
\paragraph{Committed elements.}
The trace \(\vec{y}\) consists of the committed wires, i.e.\ the wires of the \(\mathtt{lin}\) and \(\mathtt{bs}\) instructions that are not public (\cref{sec:tour-steps}), and of the advice, which is, for every \(\mathtt{bs}\), the key-switched ciphertext \(\vec{c}'\), the \(B_{\mathsf{com}}\)-ary digits of \(\vec{d}_v, \rho_{\ks,v}\), the binary elements \(\pi_{m,t}\) and \(\pi_{\mathsf{b}}\), the one-hot pairs \(e^{(0)}_x, e^{(1)}_x\), the \(B_{\mathsf{com}}\)-ary digits of \(\vec{u}_i, \boldsymbol{\rho}_i\), and the slack element of every collection (\cref{sec:tour-norms}).
The wires, the key-switched ciphertexts and the decomposition digits and errors are committed through their balanced \(B_{\mathsf{com}}\)-ary digits, so the committed elements are exactly these \(B_{\mathsf{com}}\)-ary digits, the bits and the slack elements above, zero-padded to the length \(m_{\mathsf{tr}}\) of (A4).

\paragraph{Public data.}
The statement is public. It consists of \(\pk = (\ek, \bk, \ksk, \pck)\), the program \(f\) (with its weights and constants \(e\), rotations, constant test vectors and packing elements \(u_x\)), the input ciphertexts \((\ct_i)_{i \in [\ell]}\) and the claimed outputs \((\ct'_t)_{t \in [\ell']}\).
So are the fixed elements and constants of the construction, namely \(\zeta\), \(\mathsf{1}\), \(\vartheta\), \(\psi\), \(\psi'\), the shifts \(h_{\mathsf{m}}, h_{\mathsf{b}}\), \(B_{\mathsf{com}}\), \(\mat{G}_\bs\), \(\gvec_\ks\), \(\gvec_\pks\), the bounds \(\beta_{d,\mathtt{x}}, \beta_{\rho,\mathtt{x}}\) for \(\mathtt{x} \in \{\bs, \ks\}\), the bounds \(E_G\) of the collections (\cref{sec:tour-norms}), and the right-hand sides \(\gamma_j\) of the constant-coefficient statements (indexed in \cref{sec:tour-ct-batch}).

\paragraph{The equations.}
Fix an instruction \(I_\tau\), which defines wire \(\ell + \tau\), and drop \(\tau\) from the advice.
A ciphertext wire is written \(c_j = (a'_0, \ldots, a'_{k-1}, b')\) and the key-switched ciphertext of a bootstrapping \(\vec{c}' = (\hat{a}_0, \ldots, \hat{a}_{k_s-1}, \hat{b})\), and \(\psi\) and \(\psi'\) are as in \cref{sec:tour-ms}.
The following values are derived, i.e.\ linear in committed elements: \(\tilde{a}_x = \cf_0(P_x)\) for \(x \in [n]\) and \(\tilde{b} = \cf_0(P_n)\), with \(P_x \coloneqq (e^{(0)}_x + e^{(1)}_x) \bar{\vartheta} + \varphi e^{(1)}_x \bar{\mathsf{1}}\) for \(x \in [n+1]\), the roots of unity \(\zeta^{\tilde{a}_x} = e^{(0)}_x - e^{(1)}_x\) and \(\zeta^{\tilde{b}} = e^{(0)}_n - e^{(1)}_n\), the top bits \(\hat{\pi}_m \coloneqq \sum_{t \in [\log \conductor]} 2^t \pi_{m, T_q - \log \conductor + t}\) for \(m \in [k_s]\), the accumulators \(\acc_i = \acc_0 + \sum_{i'' \in [i]} \bk_{i''} \vec{u}_{i''}\), and \(\vec{u}_i\), \(\boldsymbol{\rho}_i\), \(\vec{d}_v\) and \(\rho_{\ks,v}\), from their \(B_{\mathsf{com}}\)-ary digits.
For every bit vector \(\vec{b}\) of the trace, i.e.\ every binary element \(\pi_{m,t}\), \(\pi_{\mathsf{b}}\) and one-hot pair,
\begin{align*}
  &\text{(E1)} &&\cf_0\bigl(\inner{\vec{b}}{\bar{\vec{b}} - \bar{\vecone}}\bigr) = 0 \bmod q.
\end{align*}
For \((\mathtt{bs}, j, j')\), with \(x = m\varphi + i'\) for the mask entries,
\begin{align*}
  &\text{(E2)} &&\textstyle\sum_{t \in [T_q]} 2^t \pi_{m,t} = \bar{\hat{a}}_m + h_{\mathsf{m}} \mathsf{1} \bmod q \quad (m \in [k_s]), \\
  & &&\cf_0(\pi_{\mathsf{b}} \bar{\psi}) = \cf_0(\hat{b}) + h_{\mathsf{b}} \bmod q, \\
  & &&\cf_0(P_x - \zeta^{-i'} \hat{\pi}_m) = 0 \bmod q \quad (x \in [n]), \\
  & &&\cf_0(P_n - \pi_{\mathsf{b}} \bar{\psi}') = 0 \bmod q, \\
  &\text{(E3)} &&\cf_0\bigl((e^{(0)}_x + e^{(1)}_x) \bar{\mathsf{1}}\bigr) = 1 \bmod q \quad (x \in [n+1]), \\
  &\text{(E4)} &&\acc_0 = \overline{\zeta^{\tilde{b}}} \cdot c_{j'} \bmod q, \\
  & &&\mat{G}_\bs \vec{u}_i - \boldsymbol{\rho}_i = (\zeta^{\tilde{a}_i} - 1) \acc_i \bmod q \quad (i \in [n]), \\
  & &&c_{\ell+\tau} = \acc_n \bmod q,
\end{align*}
and, for its key switch,
\begin{align*}
  &\text{(E5)} &&\inner{\gvec_\ks}{\vec{d}_v} - \rho_{\ks,v} = a'_v \bmod q \quad (v \in [k]), \\
  & &&\vec{c}' = (\veczero, b') - \textstyle\sum_{v \in [k],\ l \in [\ell_\ks]} d_{v,l} \ksk_{v,l} \bmod q,
\end{align*}
and, for every collection \(G\) of its decomposition digits and errors, with slack element \(s_G\) and bound \(E_G\) (\cref{sec:tour-norms}),
\begin{align*}
  &\text{(E7)} &&\cf_0\bigl(\textstyle\sum_{w \in G} w \bar{w} + s_G \bar{s}_G\bigr) = E_G \bmod q.
\end{align*}
For \((\mathtt{lin}, \vec{w}, e)\) with a committed wire, and the outputs \(t \in [\ell']\) on committed wires,
\begin{align*}
  &\text{(E6)} &&c_{\ell+\tau} = \textstyle\sum_{j \in [\ell + \tau],\ w_j \neq 0} w_j c_j + (\veczero, e) \bmod q, \\
  & &&c_{o_t} = \ct'_t.
\end{align*}
A value ``from its \(B_{\mathsf{com}}\)-ary digits'' is \(\vec{v} = \sum_{\kappa \in [D]} B_{\mathsf{com}}^\kappa \vec{v}^{(\kappa)}\) for its \(D\) digits \(\vec{v}^{(\kappa)}\) (\cref{sec:tour-norms}), and (E7) bounds its \(\ell_2\)-norm over the bootstrapping by \cref{lem:tour-norm} when the trace has \(2\norm{\vec{y}}^2 < q\).
The \(\mathtt{const}\) instructions and the instructions with public wires contribute no equation, and an output on a public wire is checked by the verifier directly. Since output wires have type \(\MLWE{k,q}\) (\cref{def:tfhe-programs}), no output is the wire of a \(\mathtt{const}\).
(E5), (E6) and the relations \(\sum_{t \in [T_q]} 2^t \pi_{m,t} = \bar{\hat{a}}_m + h_{\mathsf{m}} \mathsf{1}\) of (E2) are linear.
(E1), the rest of (E2), (E3) and (E7) are constant-coefficient statements.
Apart from the bit checks (E1) and the norm constraints (E7), which are quadratic constant-coefficient statements, (E4) is the only quadratic family, through its CMux steps, while its start and stop equations are linear.
In addition, the argument system proves that the committed trace is short (\cref{sec:tfhe-rok}).

\paragraph{Small committed integers.}\label{sec:tour-small}
The constraints of \(\Xi_{\mathsf{arith}}\) hold modulo \(q\), whereas the bit checks (E1) and the norm constraints (E7) are statements over \(\ZZ\).
The two lemmas below lift them under a bound on the norm of the committed elements.
In the soundness proof they are applied to an extracted trace, whose norm is at most the bound \(\beta'\) of \cref{sec:tfhe-rok}, so their hypotheses hold if \(2\beta'^2 < q\).

\begin{lemma}[{\cite[Lem.~5.2 (ePrint)]{C:LyuNguPla22} and~\cite[Sec.~6 (ePrint)]{C:BeuSei23}}]\label{lem:tour-binary}
  Let \(\vec{b} \in \ring^m\) with coefficients \(b_0, \ldots, b_{N-1} \in \ZZ\), where \(N = m\varphi\), let \(\vecone \coloneqq (\mathsf{1}, \ldots, \mathsf{1}) \in \ring^m\), the vector all of whose coefficients are \(1\), and suppose \(2\norm{\vec{b}}^2 < q\).
  If \(\cf_0(\inner{\vec{b}}{\bar{\vec{b}} - \bar{\vecone}}) = 0 \bmod q\), then every \(b_j \in \bin\).
\end{lemma}
\begin{proof}
  By \cref{lem:tour-ct}, the constant coefficient is \(\sum_{j \in [N]} b_j (b_j - 1)\) over \(\ZZ\).
  Every term is a non-negative integer, at most \(2 b_j^2\), so the sum lies in \([0, q)\).
  Being \(0\) modulo \(q\), it is \(0\), so every term is \(0\).
  \qed
\end{proof}

\begin{lemma}[Norm Bounds]\label{lem:tour-norm}
  Let \(G\) be a finite list of elements of \(\ring\), \(s \in \ring\) and \(E \in [0, q)\) an integer, with \(\sum_{w \in G} \norm{w}^2 + \norm{s}^2 < q\).
  If \(\cf_0\bigl(\sum_{w \in G} w \bar{w} + s \bar{s}\bigr) = E \bmod q\), then \(\sum_{w \in G} \norm{w}^2 \le E\).
  Consequently, if \(\vec{u} = \sum_{\kappa \in [D]} B^\kappa \vec{u}^{(\kappa)}\), where the entries of \(\vec{u}^{(\kappa)}\) belong to such a list \(G_\kappa\) with bound \(E_\kappa\), then \(\norm{\vec{u}} \le \sum_{\kappa \in [D]} B^\kappa \sqrt{E_\kappa}\).
\end{lemma}
\begin{proof}
  By \cref{lem:tour-ct}, \(\cf_0(w \bar{w}) = \norm{w}^2\), so the constant coefficient is the integer \(\sum_{w \in G} \norm{w}^2 + \norm{s}^2 \in [0, q)\).
  Being congruent to \(E \in [0, q)\) modulo \(q\), it equals \(E\), and \(\norm{s}^2 \ge 0\) gives the first claim.
  The second follows from the triangle inequality, as \(\norm{\vec{u}^{(\kappa)}}^2 \le \sum_{w \in G_\kappa} \norm{w}^2 \le E_\kappa\).
  \qed
\end{proof}

\subsubsection{Parameters.}\label{sec:tour-params}
We take the prime \(q = 2^{50} - 447\).
It has \(\mathfrak{e} = 8\) in \(\ring\), and \(q = 65 \pmod{256}\), so that \(\resdegsub = 4\) in \RoKoko's ring of conductor \(256\) (\cref{sec:tour-descent}).

For this \(q\), \(T_q = 50\) and \(\conductor = 512\), we get, for \(\beta_{\mathtt{ms}} \ge 1/2\) as under (A5), \(\beta^+_{\mathtt{ms}} - \beta_{\mathtt{ms}} = 512 \cdot 447/q < 2^{-32}\).
We use \(n = 800\), \(k = 8\) and \(\varphi = 256\) (hence \(k_s = 4\) and \(\conductor = 512\)), the shifts \(h_{\mathsf{m}} = h_{\mathsf{b}} = 2^{40}\), the gadgets \(((2^{29}), 2^{21})\) for \(\mathtt{bs}\) and \(((2^3, 2^3, 2^3, 2^3, 2^2, 2^2, 2^2, 2^2), 2^{30})\) for \(\mathtt{ks}\), this \(q\), and \(B_{\mathsf{com}} = 2^8\), with slack elements whose coefficients lie below \(2^{13}\). The key-switched ciphertext then has \(k_s + 1 = 5\) ring elements, and the decomposition digits and errors \(\vec{u}_i\), \(\boldsymbol{\rho}_i\), \(\vec{d}_v\) and \(\rho_{\ks,v}\) take \(4\), \(3\), \(1\) and \(4\) \(B_{\mathsf{com}}\)-ary digits, hence \(12\) collections per bootstrapping, and the witness of one \(\mathtt{lin}\) and one \(\mathtt{bs}\) with committed input wires, has \(52{,}472\) short elements, \(1{,}803\) of them binary and \(50{,}400\) of them \(B_{\mathsf{com}}\)-ary digits of the \(\vec{u}_i\) and \(\boldsymbol{\rho}_i\).
All gadgets, including \(((2^4, \ldots, 2^4), 2^{30})\) of length \(5\) for \(\mathtt{pack}\), have \(B_\rho \prod_{j \in [\ell]} B_j = 2^{50} > q\), so \(\Eval\) is defined.
The \(n + 1 = 801\) entries of a blind rotation then take \(k_s T_q + 1 = 201\) binary elements.

\subsection{Reduction from Our TFHE Arithmetization to \RoKoko}\label{sec:tour-succinct}
In \(\Pi_{\mathsf{BRIDGE}}\) (\cref{def:tour-roks}), \(\Pi_{\mathsf{com}}\) commits to the trace with \RoKoko's commitment~\cite[Fig.~1]{KLNOT26}, and \(\Pi_{\mathsf{enc}}\) writes the other claims as sumcheck claims of \(\Xi^{\mathsf{sum}}_{\mathsf{COM}}\).

\subsubsection{Batching constant-coefficient statements.}\label{sec:tour-ct-batch}
The reduction \(\Pi_{\mathsf{cc}}\) replaces the constant-coefficient constraints (E1), (E3), (E7) and those of (E2) by a few elements that the prover sends (\cref{def:tour-roks}).
The bit checks (E1) need no challenge. The prover sends the sum \(Y_{\mathsf{bin}}\) of their elements \(\inner{\vec{b}}{\bar{\vec{b}} - \bar{\vecone}}\), whose constant coefficient is the sum of \(b(b-1)\) over all committed bits \(b\) (\cref{lem:tour-ct}), so \cref{lem:tour-binary}, applied to all bits at once, shows that every bit is in \(\bin\) once \(\cf_0(Y_{\mathsf{bin}}) = 0\) and \(2\beta'^2 < q\).
The linear statements \(\cf_0(Q_j) = \gamma_j\), \(j \in [J]\), and the norm constraints \(\cf_0(Z_g) = E_g\), \(g \in [J_{\mathsf{n}}]\), with \(Z_g \coloneqq \sum_{w \in G_g} w \bar{w} + s_g \bar{s}_g\), are each combined with the weights \(\eq(\vec{r}, \cdot)\) of a challenge \(\vec{r}\) over \(\ZZ_q\), in \(m_{\mathsf{cc}}\) and \(m_{\mathsf{n}}\) repetitions into the elements \(Y^{(s)}\) and \(T^{(s)}\).
The weights are scalars, so the constant coefficient of a combination is the combination of the constant coefficients, as \(\cf_0(c x) = c \cf_0(x)\) for \(c \in \ZZ_q\), an identity that need not hold for \(c \in \ring_q \setminus \ZZ_q\). \Cref{lem:tour-rlc}(2) then gives the errors of \cref{lem:tour-batch-errors}.
This is the aggregation step of~\cite[Sec.~4.3]{C:LyuNguPla22} and~\cite[Sec.~5.2]{C:BeuSei23}, which use independent uniform challenges. The structured choice \(\eq(\vec{r}, j)\) costs a factor \(\log J\) in the error, but the verifier sends only \(\log J\) scalars per repetition and the weights form a tensor product.
Sending \(Y^{(s)}\), \(T^{(s)}\) and \(Y_{\mathsf{bin}}\) reveals their other coefficients (\cref{sec:tfhe-rok}).
The implementation batches slightly differently, within the bound of \cref{lem:tour-batch-errors} up to an additive \(q^{-\resdegsub}\).

\subsubsection{The blind-rotation constraints in one sumcheck.}\label{sec:tour-cmux-sumcheck}
The reduction \(\Pi_{\mathsf{CMux}}\) takes as input the constraints (E4) of all \(\mathtt{bs}\) instructions with a committed wire (\cref{sec:tour-cmux}), namely the start equation, the \(n\) CMux steps and the stop equation of each.
Let \(T_\bs\) be the number of \(\mathtt{bs}\) instructions of \(f\) with a committed wire, indexed by \(\nu \in [T_\bs]\), and write \(c_{\mathsf{tv},\nu}\) for the test-vector wire that instruction \(\nu\) reads, \(c_{\mathsf{bs},\nu}\) for the wire it defines, and \(\acc_{\nu,i} \coloneqq \acc_{\nu,0} + \sum_{i' \in [i]} \bk_{i'} \vec{u}_{\nu,i'}\).
Each equation has \(k+1\) components.

\paragraph{One row per equation.}
The verifier draws a uniform \(\boldsymbol{\xi} \in \ring_q^{k+1}\), the same for all equations, and the components of each are combined into one equation \(M(\nu, i) A(\nu, i) = L(\nu, i)\), indexed by \(\nu \in [T_\bs]\) and \(i \in [\hat{n}]\) for a power of two \(\hat{n} \ge n + 2\).
Namely, \((M(\nu, i), A(\nu, i), L(\nu, i)) \coloneqq (\zeta^{\tilde{a}_{\nu,i}} - 1, \inner{\boldsymbol{\xi}}{\acc_{\nu,i}}, \inner{\boldsymbol{\xi}}{\mat{G}_\bs \vec{u}_{\nu,i} - \boldsymbol{\rho}_{\nu,i}})\) for the CMux steps \(i \in [n]\), and the stop equation is the row \(i = n\), with \((1, \inner{\boldsymbol{\xi}}{\acc_{\nu,n}}, \inner{\boldsymbol{\xi}}{c_{\mathsf{bs},\nu}})\).
The rows \(n < i < \hat{n} - 1\) are padding, \((0, \inner{\boldsymbol{\xi}}{\acc_{\nu,n}}, 0)\), and the row \(i = \hat{n} - 1\) is the start equation, \((\overline{\zeta^{\tilde{b}_\nu}}, \inner{\boldsymbol{\xi}}{c_{\mathsf{tv},\nu}}, \inner{\boldsymbol{\xi}}{\acc_{\nu,0}})\).
As \(M(\nu, i)\) is a single ring element, \(M A - L\) is \(\boldsymbol{\xi}^\tr\) applied to the difference of the two sides of the equation, so a violated equation passes with probability at most \(q^{-\mathfrak{e}}\) by \cref{lem:tour-rlc}(1).
\(T_\bs\) is padded to a power of two with \(\mathtt{bs}\) instructions whose rows are zero.

\paragraph{Zero-check.}
We view \(M\), \(A\) and \(L\) as functions on the \(n_{\mathsf{zc}} \coloneqq \log(T_\bs\hat{n})\) bits of \((\nu, i)\), with multilinear extensions \(\widetilde{M}, \widetilde{A}, \widetilde{L}\).
The verifier draws a uniform \(\boldsymbol{\upsilon} \in \ring_q^{n_{\mathsf{zc}}}\), and the parties run the sumcheck protocol on
\[
  \sum_{\nu \in [T_\bs]} \sum_{i \in [\hat{n}]} \eq\bigl(\boldsymbol{\upsilon}, (\nu, i)\bigr) \bigl(\widetilde{M} \widetilde{A} - \widetilde{L}\bigr)(\nu, i) = 0 \bmod q,
\]
whose summand has degree \(3\) in each variable.
By the zero-check argument of \cref{sec:tour-sumcheck}, run in each slot, a violated equation makes the zero-check sum vanish at \(\boldsymbol{\upsilon}\) with probability at most \(n_{\mathsf{zc}}/q^{\mathfrak{e}}\).
The sumcheck itself is run as in \RoKoko, which draws the challenges from a subfield \(\FF_{q^{\mathfrak{a}}} \subseteq \ring_q\), \(\mathfrak{a} \mid \mathfrak{e}\), and sends elements of \(\FF_{q^{\mathfrak{a}}}\) by applying \(\Phi = \boldsymbol{\sigma}^\tr \mathsf{sl}_{\mathfrak{a}} \colon \ring_q \to \FF_{q^{\mathfrak{a}}}\), where \(\mathsf{sl}_{\mathfrak{a}}\) views each slot as an \(\FF_{q^{\mathfrak{a}}}\)-vector space and \(\boldsymbol{\sigma}\) is random, with soundness error \(3n_{\mathsf{zc}}/q^{\mathfrak{a}}\) for a fixed \(\boldsymbol{\sigma}\)~\cite[Sec.~7, App.~C.1, Lem.~13]{KLNOT26}.

\paragraph{The final values are linear.}
The sumcheck ends at a random point \((\boldsymbol{\iota}_{\mathsf{b}}, \boldsymbol{\iota}_{\mathsf{s}})\), with \(\boldsymbol{\iota}_{\mathsf{b}}\) in the variables of \(\nu\) and \(\boldsymbol{\iota}_{\mathsf{s}}\) in those of \(i\), at which the verifier needs the values of \(\widetilde{M}\), \(\widetilde{A}\) and \(\widetilde{L}\).
The prover sends their values \(M^*\), \(A^*\) and \(L^*\), which are absorbed into the transcript before any later challenge, and the verifier checks the last round against \(\Phi\bigl(\eq(\boldsymbol{\upsilon}, (\boldsymbol{\iota}_{\mathsf{b}}, \boldsymbol{\iota}_{\mathsf{s}}))(M^* A^* - L^*)\bigr)\).
It remains to prove that \(M^*\), \(A^*\) and \(L^*\) are correct. Each is a \emph{linear} function of committed elements and public data, so it becomes an evaluation claim for the argument system.
For \(M^*\) and \(L^*\) this is immediate, as \(\zeta^{\tilde{a}_{\nu,i}}\) and \(\overline{\zeta^{\tilde{b}_\nu}}\) are linear in the one-hot vectors (\cref{lem:tour-onehot}), \(L\) is linear in the \(B_{\mathsf{com}}\)-ary digits of \(\vec{u}_{\nu,i}\) and \(\boldsymbol{\rho}_{\nu,i}\), in the committed \(c_{\mathsf{bs},\nu}\) and in the derived \(\acc_{\nu,0}\), which is linear in committed elements (\cref{sec:tour-cmux}), and the public weights \(\eq(\boldsymbol{\iota}_{\mathsf{s}}, i)\) select the row type.
For \(A^*\), substitute \(\acc_{\nu,i}\) and exchange the sums:
\begin{align*}
  A^* = \sum_{\nu \in [T_\bs]} \eq(\boldsymbol{\iota}_{\mathsf{b}}, \nu) \Bigl( &(1 - \epsilon_{\mathsf{s}}) \inner{\boldsymbol{\xi}}{\acc_{\nu,0}} + \epsilon_{\mathsf{s}} \inner{\boldsymbol{\xi}}{c_{\mathsf{tv},\nu}} 
  + \sum_{i' \in [n]} \mathsf{gt}(\boldsymbol{\iota}_{\mathsf{s}}, i') \, \boldsymbol{\xi}^\tr \bk_{i'} \vec{u}_{\nu,i'} \Bigr),
\end{align*}
with \(\epsilon_{\mathsf{s}} \coloneqq \eq(\boldsymbol{\iota}_{\mathsf{s}}, \hat{n} - 1)\) and \(\mathsf{gt}(\boldsymbol{\iota}_{\mathsf{s}}, i') \coloneqq \sum_{i \in [\hat{n} - 1],\ i > i'} \eq(\boldsymbol{\iota}_{\mathsf{s}}, i)\), using \(\sum_{i \in [\hat{n}]} \eq(\boldsymbol{\iota}_{\mathsf{s}}, i) = 1\) and that \(\vec{u}_{\nu,i'}\) enters \(\acc_{\nu,\min(i, n)}\) exactly for \(i' < i\).
As \(c_{\mathsf{tv},\nu}\) is public (\cref{sec:tour-steps}), its term is public.
The weight on the decomposition digits \(\vec{u}_{\nu,i'}\) is \(\eq(\boldsymbol{\iota}_{\mathsf{b}}, \nu)\, \boldsymbol{\omega}_{i'}\) with \(\boldsymbol{\omega}_{i'} \coloneqq \mathsf{gt}(\boldsymbol{\iota}_{\mathsf{s}}, i')\, \boldsymbol{\xi}^\tr \bk_{i'}\), and \(\boldsymbol{\omega}_{i'}\) is the same for every \(\nu\).

The stop equation \(c_{\mathsf{bs},\nu} = \acc_{\nu,n}\) is a row of the zero-check, so its \(\bk\)-weights are the \(\boldsymbol{\omega}_{i'}\) of the CMux steps, and the verifier reads \(\bk\) once for all blind rotations. As \(c_{\mathsf{bs},\nu}\) is committed, the constraints of the instructions that read it, such as the key switch of the next bootstrapping (\cref{sec:tour-ks}), contain \(c_{\mathsf{bs},\nu}\) and not \(\bk\).

\subsection{A Smaller Argument Ring}\label{sec:tour-descent}
The first reduction of \(\Pi_{\mathsf{BRIDGE}}\), the \emph{descent} \(\check{\Pi}\), moves the trace from the TFHE ring to the ring of the argument. If the two rings coincide, it is the identity.
Let \(h \ge 0\) with \(2^h \mid \varphi\) be such that the argument ring has degree \(\varphi/2^h \ge 2\), let \(W \coloneqq \zeta^{2^h}\) and \(\ringsub \coloneqq \ZZ[W] \cong \ZZ[X]/\langle X^{\varphi/2^h} + 1\rangle\), so that \(\ring\) is a free \(\ringsub\)-module with basis \(1, \zeta, \ldots, \zeta^{2^h - 1}\), and \(\ring \cong \ringsub[Y]/\langle Y^{2^h} - W\rangle\).
\RoKoko's implementation uses the ring of conductor \(256\) and degree \(128\)~\cite[Sec.~9]{KLNOT26}, while TFHE's ring has degree \(\varphi = 256\) for the parameters of \cref{sec:tour-params}, so that we only use \(h = 1\), and \(h = 0\) is the identity case.
Every \(a \in \ring\) has unique \emph{\(\ringsub\)-coefficients} \(\cf_{\ringsub,j}(a) \in \ringsub\), \(j \in [2^h]\), with \(a = \sum_{j \in [2^h]} \zeta^j \cf_{\ringsub,j}(a)\), where \(\cf_{\ringsub,j}(a)\) holds the coefficients of \(a\) whose index is \(j\) modulo \(2^h\). We write \(\cf_{\ringsub}(a) \coloneqq (\cf_{\ringsub,j}(a))_{j \in [2^h]} \in \ringsub^{2^h}\), extended to vectors by concatenation, and \(a_j \coloneqq \cf_{\ringsub,j}(a)\) where no confusion arises.
Let \(\resdegsub\) be the multiplicative order of \(q\) modulo the conductor \(2\varphi/2^h\) of \(\ringsub\), so that \(\ringsub_q \cong \FF_{q^{\resdegsub}}^{\varphi/(2^h\resdegsub)}\) and \(\resdegsub = \mathfrak{e}\) for \(h = 0\). \Cref{lem:tour-ct,lem:tour-rlc} and \cref{sec:tour-sumcheck} hold in \(\ringsub\) with \(W\), \(\varphi/2^h\) and \(\resdegsub\) in place of \(\zeta\), \(\varphi\) and \(\mathfrak{e}\).

\begin{example}[\(h = 1\)]
  With \(a = a_0 + \zeta a_1\) and \(b = b_0 + \zeta b_1\), we get \(ab = (a_0 b_0 + W a_1 b_1) + \zeta (a_0 b_1 + a_1 b_0)\), since \(\zeta^2 = W\).
\end{example}

In general, \(ab = \sum_{l \in [2^h]} \zeta^l \bigl( \sum_{j, j' \in [2^h],\ j + j' = l} a_j b_{j'} + W \sum_{j, j' \in [2^h],\ j + j' = l + 2^h} a_j b_{j'} \bigr)\), so a product in \(\ring\) is \(2^{2h}\) products in \(\ringsub\), while norms, bits and \(B_{\mathsf{com}}\)-ary digits carry over coefficient by coefficient.
Conjugation stays linear. For \(h = 1\), \(\bar{a} = \bar{a}_0 + \zeta W^{-1} \bar{a}_1\), with the conjugation of \(\ringsub\) on the right and \(W^{-1} = -W^{\varphi/2 - 1}\).
A relation \(\Gamma = \sum_{j \in [2^h]} \zeta^j \Gamma_j = 0\) in \(\ring_q\) is the same as the \(2^h\) relations \(\Gamma_j = 0\) in \(\ringsub_q\).

\begin{lemma}[Constant Coefficients over \texorpdfstring{\(\ringsub\)}{the Subring}]\label{lem:tour-desc-cf}
  For \(a, b \in \ring\), \(\cf_0(a \bar{b}) = \sum_{j \in [2^h]} \cf_0(a_j \bar{b}_j)\), with the conjugation of \(\ring\) on the left and that of \(\ringsub\) on the right.
\end{lemma}
\begin{proof}
  By \cref{lem:tour-ct} in \(\ring\), the left-hand side is \(\inner{\cf(a)}{\cf(b)}\).
  The coefficients of \(a_j\), resp.\ \(b_j\), are those of \(a\), resp.\ \(b\), with index \(j\) modulo \(2^h\), so this is \(\sum_{j \in [2^h]} \inner{\cf(a_j)}{\cf(b_j)}\), the right-hand side by \cref{lem:tour-ct} in \(\ringsub\).
  \qed
\end{proof}

\paragraph{The reduction.}
\(\check{\Pi} \colon \Xi_{\mathsf{arith}} \to \check{\Xi}_{\mathsf{arith}}\) has no messages. The prover replaces the arithmetized trace \(\vec{y}\) by \(\cf_{\ringsub}(\vec{y})\), a vector over \(\ringsub\) of length \(2^h m_{\mathsf{tr}}\), and the statement is unchanged.
The relation \(\check{\Xi}_{\mathsf{arith}}\) contains \(\cf_{\ringsub}(\vec{y})\) exactly if \(\Xi_{\mathsf{arith}}\) contains \(\vec{y}\), and both have the same norm, so \(\check{\Pi}\) is perfectly correct and knowledge sound with error \(0\) and overhead \(1\) (\cref{lem:tour-desc}).
Over \(\ringsub\), the constraints become equations in the \(\ringsub\)-coefficients of the trace:
\begin{itemize}
  \item A linear relation in \(\ring_q\), such as (E5), (E6) and the mask relations of (E2), becomes its \(2^h\) \(\ringsub\)-coefficients, each linear in the \(\ringsub\)-coefficients of the trace and their conjugates with public coefficients in \(\ringsub_q\).
  \item A constant-coefficient statement \(\cf_0(Q) = \gamma\) of (E1)--(E3) or (E7), where \(Q\) is a sum of public multiples of committed elements \(y_p\), of their conjugates and of products \(y_p \bar{y}_p\), becomes \(\cf_0(\check{Q}) = \gamma\) for a \(\check{Q} \in \ringsub_q\) of the same form in the \(\ringsub\)-coefficients, by \cref{lem:tour-desc-cf} applied to every term (with \(a\) or \(b\) public for the linear terms). In particular, the bit check \(\cf_0(b \bar{b} - b \bar{\mathsf{1}}) = 0\) becomes \(\sum_{j \in [2^h]} \cf_0(b_j \bar{b}_j - b_j \overline{\mathsf{1}_j}) = 0\), with \(\mathsf{1}_j\) the \(\ringsub\)-coefficients of \(\mathsf{1}\), which contains only products of a \(\ringsub\)-coefficient with its own conjugate.
  \item The CMux steps of (E4) are products of committed elements of \(\ring\), whose \(\ringsub\)-coefficients contain products of different \(\ringsub\)-coefficients. The reduction \(\Pi_{\mathsf{CMux}}\) handles them below.
\end{itemize}
From \(\Pi_{\mathsf{com}}\) on, all reductions run over \(\ringsub\). The reduction \(\Pi_{\mathsf{com}}\) commits to \(\cf_{\ringsub}(\vec{y})\), \(\Pi_{\mathsf{cc}}\) sums the bit checks and batches the statements \(\cf_0(\check{Q}_j) = \gamma_j\), with \(Y_{\mathsf{bin}}, Y^{(s)}, T^{(s)} \in \ringsub_q\) and the same error, and \(\Pi_{\mathsf{enc}}\) encodes the claims over \(\ringsub\), where they keep the form required there (\cref{def:tour-roks}).
Since the descent happens before \(\Pi_{\mathsf{cc}}\), the relations defining \(Y_{\mathsf{bin}}\) and the \(T^{(s)}\) contain products only of a \(\ringsub\)-coefficient with its own conjugate, and those defining the \(Y^{(s)}\) are linear, which is the form of \(\Xi^{\mathsf{sum}}_{\mathsf{COM}}\)~\cite[Sec.~4]{KLNOT26}.

\paragraph{\(\Pi_{\mathsf{CMux}}\) over \(\ringsub\).}
The verifier still draws \(\boldsymbol{\xi} \in \ring_q^{k+1}\), and \(M\), \(A\) and \(L\) are defined as in \cref{sec:tour-cmux-sumcheck}, with values in \(\ring_q\).
The top \(\ringsub\)-coefficient of \(\Gamma \coloneqq MA - L = \sum_{r \in [k+1]} \xi_r \Gamma_r\), where \(\Gamma_r\) is entry \(r\) of the difference of the two sides of an equation of (E4), is
\begin{align*}
  \Gamma_{2^h - 1} &= \sum_{\substack{j, j' \in [2^h] \\ j + j' = 2^h - 1}} M_j A_{j'} - L_{2^h - 1} 
  = \sum_{r \in [k+1]} \sum_{j \in [2^h]} \xi_{r, 2^h - 1 - j}\, \Gamma_{r, j},
\end{align*}
as only \(j + j' = 2^h - 1\) contributes to the top \(\ringsub\)-coefficient of a product.
The \(\ringsub\)-coefficients \(\xi_{r,j}\) are independent and uniform in \(\ringsub_q\), so by \cref{lem:tour-rlc}(1) in \(\ringsub_q\) a violated equation gives \(\Gamma_{2^h - 1} = 0\) with probability at most \(q^{-\resdegsub}\).
The zero-check runs on \(\Gamma_{2^h - 1}\), with \(\widetilde{M}_j\), \(\widetilde{A}_j\), \(\widetilde{L}_{2^h - 1}\) the multilinear extensions of the \(\ringsub\)-coefficient tables, \(\boldsymbol{\upsilon} \in \ringsub^{n_{\mathsf{zc}}}_q\), and \(\Phi\) and \(\mathsf{sl}_{\mathfrak{a}}\) of \(\ringsub_q\) for some \(\mathfrak{a} \mid \resdegsub\). Its summand still has degree \(3\) in each variable, and a violation makes it vanish at \(\boldsymbol{\upsilon}\) with probability at most \(n_{\mathsf{zc}}/q^{\resdegsub}\).
The prover sends the \(2^{h+1} + 1\) values \(M^*_j, A^*_j\) for \(j \in [2^h]\) and \(L^*_{2^h - 1}\) in place of \(M^*, A^*, L^*\), and they become \(2^{h+1} + 1\) evaluation claims, linear in the \(\ringsub\)-coefficients of the trace as in \cref{sec:tour-cmux-sumcheck}.
For \(h = 0\), this is \(\Pi_{\mathsf{CMux}}\) of \cref{sec:tour-cmux-sumcheck}.

\paragraph{Lazy descent.}
The implementation keeps the constraints over \(\ring\) and checks, for each family of relations \(\Gamma = 0\) in \(\ring_q\), only the top \(\ringsub\)-coefficient of \(\lambda \Gamma\), with \(h = 1\) and \(\lambda = \lambda_0 + \zeta\lambda_1\) for independent uniform \(\lambda_0, \lambda_1 \in \FF_{q^{\resdegsub}}\) embedded in every slot. This is \(\check{\Pi}\) followed by a random combination of the two \(\ringsub\)-coefficients \(\Gamma_0, \Gamma_1\) of each family, which adds a knowledge error \(q^{-\resdegsub}\) per family, as \((\lambda_0, \lambda_1) \mapsto \lambda_1 \Gamma_0 + \lambda_0 \Gamma_1\) is a non-zero linear form in a slot where \(\Gamma\) is non-zero.
It likewise draws each entry of \(\boldsymbol{\xi}\) of \(\Pi_{\mathsf{CMux}}\) as one element of \(\FF_{q^{\resdegsub}}\) in every slot, for which the same per-slot argument gives the bound of a uniform \(\boldsymbol{\xi}\), and combines the equations of each family with \(\eq\)-weights at a fresh point of \(\FF_{q^{\resdegsub}}^{v}\), which adds at most \(v/q^{\resdegsub}\) per family by the Schwartz--Zippel lemma.
It commits to the whole trace before the first challenge, and every challenge hashes all earlier messages, so each \(\lambda\) is drawn after the values it tests are fixed.
It also runs \(\Pi_{\mathsf{CMux}}\) before \(\Pi_{\mathsf{cc}}\), which gives the same errors, as each leaves the constraints of the other unchanged and the proof of \cref{lem:tour-batch-errors} uses only the constraints that a reduction replaces.

\subsection{The Reductions and Their Proofs}\label{sec:tour-formal}
We prove \cref{thm:tour-correct,thm:tour-ks}, i.e.\ correctness and knowledge soundness of \(\Pi_{\mathsf{BRIDGE}} \circ \Pi_{\mathsf{ARITH}} \colon \Xi_{\TFHE}[\cF] \to \Xi^{\mathsf{sum}}_{\mathsf{COM}}\), for any \(h \ge 0\) (\cref{sec:tour-descent}), the part of the chain of \cref{tab:tour-roks} defined here.
\RoKoko's reductions continue it and have their own statements~\cite[Lem.~7--9, 11]{KLNOT26}.

\paragraph{Relations.}
Fix the public parameters \(\pubparam\), which contain the TFHE parameters \(\partfhe\) of \cref{sec:tfhe}, the bounds of \cref{def:tfhe-relation} and \RoKoko's commitment key \(\mathsf{ck}\), commitment parameters \(\mathrm{par}_{\mathsf{com}}\) and bound \(\beta_{\aux}\) on the opening information~\cite[Sec.~3.5, Fig.~1]{KLNOT26}.
Formally, the two relations of a RoK have the same setup (\cref{def:rok}), so every relation of the chain, including \(\Xi_{\TFHE}[\cF]\), whose setup \cref{def:tfhe-relation} takes to be trivial, and \(\Xi^{\vee}[\cF]\) of \cref{cor:tour-sound}, has the setup that samples these parameters. Only \RoKoko's relations and \(\Xi^{\mathsf{sis}}\) depend on \(\mathsf{ck}\).
Fix also an efficiently decidable class \(\cF \subseteq \mathsf{Prog}_{\TFHE}\) of programs as in \cref{sec:tour-steps}.
A statement of every relation below up to \(\check{\Xi}_{\mathsf{arith}}\) is \(\stmt = ((\pk, f), (\ct_i)_{i \in [\ell]}, (\ct'_t)_{t \in [\ell']})\), with \(\pk = (\ek, \bk, \ksk, \pck)\) and \(f = (1^\ell, (I_\tau)_{\tau \in [T]}, (o_t)_{t \in [\ell']}) \in \cF\).
We write \(\stmt_j\) for a statement of the relation \(\Xi_j\) below. \Cref{tab:tour-roks} lists the reductions in the order of the definition below.
For a norm bound \(\beta\), we use the following relations. Where they occur, \(\vec{y} \in \ring^{m_{\mathsf{tr}}}\) is the arithmetized trace, from \(\check{\Xi}_{\mathsf{arith}}\) on replaced by \(\cf_{\ringsub}(\vec{y}) \in \ringsub^{2^h m_{\mathsf{tr}}}\) (\cref{sec:tour-descent}), and \(\aux\) the opening information of \RoKoko's commitment \(\mathsf{COM}\)~\cite[Fig.~1]{KLNOT26} over \(\ringsub\).
In a relation below with bound \(\beta\), \(\mathsf{COM}.\mathsf{Verify}\) is \(\mathsf{Verify}_{\mathrm{par}_{\mathsf{com}}, \beta, \beta_{\aux}}\) of~\cite[Fig.~1]{KLNOT26}, as in \RoKoko's relations~\cite[Sec.~4]{KLNOT26}.
For a commitment key \(\mathsf{ck}\), a pair \((\vec{y}, \aux)\) is a \emph{\(\beta\)-opening} of a commitment \(\mathsf{com}\) if \(\mathsf{COM}.\mathsf{Verify}(\mathsf{ck}, \mathsf{com}, \vec{y}, \aux) = 1\), \(\norm{\vec{y}} \le \beta\) and \(\norm{\aux} \le \beta_{\aux}\).
\begin{itemize}
  \item \(\Xi_{\TFHE}[\cF]\) is the relation of \cref{def:tfhe-relation}, and \(\Xi^+_{\TFHE}[\cF]\) is the same relation with \(\boldsymbol{\beta}_\Xi\) replaced by \(\boldsymbol{\beta}^+_\Xi\), whose components are \(\beta^+_{\mathtt{ms}} = \max(\beta_{\mathtt{ms}}, 1/2) + \conductor(2^{T_q} - q)/q\) (\cref{lem:tour-ms}) and, for \(\mathtt{x} \in \{\bs, \ks\}\), \(\beta^+_{d,\mathtt{x}} \coloneqq \max\bigl(\beta_{d,\mathtt{x}}, \sum_{\kappa \in [D_{d,\mathtt{x}}]} B_{\mathsf{com}}^\kappa \sqrt{E_{d,\mathtt{x},\kappa}}\bigr)\) and \(\beta^+_{\rho,\mathtt{x}} \coloneqq \max\bigl(\beta_{\rho,\mathtt{x}}, \sum_{\kappa \in [D_{\rho,\mathtt{x}}]} B_{\mathsf{com}}^\kappa \sqrt{E_{\rho,\mathtt{x},\kappa}}\bigr)\), where \(E_{d,\mathtt{x},\kappa}\) and \(E_{\rho,\mathtt{x},\kappa}\) are the bounds of the collections of the decomposition digits and of the errors of \(\mathtt{x}\) at \(B_{\mathsf{com}}\)-ary digit position \(\kappa\) (\cref{lem:tour-norm}).
  \item \(\Xi_{\mathsf{arith}}[\beta]\) contains \((\pubparam, \stmt, \vec{y})\) iff \(\norm{\vec{y}} \le \beta\) and \(C_{\mathsf{arith}}(\stmt, \vec{y})\) holds, where \(C_{\mathsf{arith}}\) states that \(\pk\) parses as \((\ek, \bk, \ksk, \pck)\), \(f \in \cF\), the ciphertexts in \(\stmt\) are in \(\MLWE{k,q}\), (E1)--(E7) of \cref{sec:tour-summary} hold for every instruction with a committed wire and every output, and \(\ct'_t = c_{o_t}\) for the outputs whose wire is public.
  \item \(\check{\Xi}_{\mathsf{arith}}[\beta]\) contains \((\pubparam, \stmt, \check{\vec{y}})\) iff \(\check{\vec{y}} = \cf_{\ringsub}(\vec{y})\) for a \(\vec{y}\) with \((\pubparam, \stmt, \vec{y}) \in \Xi_{\mathsf{arith}}[\beta]\). Its condition \(\check{C}_{\mathsf{arith}}(\stmt, \check{\vec{y}})\) is \(C_{\mathsf{arith}}\) read over \(\ringsub\) as in \cref{sec:tour-descent}. For \(h = 0\), \(\check{\Xi}_{\mathsf{arith}} = \Xi_{\mathsf{arith}}\).
  \item For \(j \in \{1, 2, 3\}\), \(\Xi_j[\beta]\) contains \((\pubparam, \stmt_j, (\vec{y}, \aux))\) iff \((\vec{y}, \aux)\) is a \(\beta\)-opening of the commitment \(\mathsf{com}\) in \(\stmt_j\) and \(C_j(\stmt_j, \vec{y})\) holds, where \(C_1 \coloneqq \check{C}_{\mathsf{arith}}\), \(C_2\) is \(C_1\) with the bit checks (E1) replaced by the relation defining \(Y_{\mathsf{bin}}\), the constant-coefficient statements of (E2) and (E3) by the relations defining the \(Y^{(s)}\), and the norm constraints (E7) by the relations defining the \(T^{(s)}\), and \(C_3\) is \(C_2\) with (E4) replaced by the evaluation claims of \(\Pi_{\mathsf{CMux}}\).
  \item \(\Xi^{\mathsf{sum}}_{\mathsf{COM}}[\beta]\) is \RoKoko's functional-sumcheck relation~\cite[Sec.~4]{KLNOT26} with \(\beta_{\mathsf{w}} = \beta_{\mathsf{y}} = \beta\), the bound \(\beta_{\aux}\) on \(\aux\) as in \(\Xi_1, \Xi_2, \Xi_3\), and \(\delta_{\mathsf{sc}} = 3\).
  \item \(\Xi^{\mathsf{sis}}\) is \RoKoko's SIS relation~\cite[Sec.~4]{KLNOT26} with parameters including\par\nobreak\noindent \(\mathrm{par}_{\mathsf{break}}[\mathrm{par}_{\mathsf{com}}, 2^h m_{\mathsf{tr}}, \beta', \beta_{\aux}]\) of~\cite[Lem.~4]{KLNOT26} and \((n_0, m_{\mathsf{w}}, 2\beta')\).
\end{itemize}
For knowledge soundness we use, for each relation \(\Xi[\beta]\) above, the relation \(\Xi[\beta'] \lor \Xi^{\mathsf{sis}}\), with the statement space of \(\Xi[\beta']\), which contains \((\pubparam, \stmt, \wit)\) if \((\pubparam, \stmt, \wit) \in \Xi[\beta']\) or \(\wit\) is a solution of \(\Xi^{\mathsf{sis}}\) for \(\mathsf{ck}\), and \(\Xi^+_{\TFHE}[\cF] \lor \Xi^{\mathsf{sis}}\) likewise.
All are efficiently decidable.

\paragraph{Assumptions.}
(A1) \(q\) is an odd prime, \(\conductor = 2\varphi < q\), \(\varphi \ge 4\), \(T_q \le \varphi\) (so the body bits fit in one ring element), every bound \(E_G\) is an integer in \([0, q)\), and the numbers \(D_{\mathsf{com}}\), \(D_{d,\mathtt{x}}\) and \(D_{\rho,\mathtt{x}}\) of \(B_{\mathsf{com}}\)-ary digits of the ciphertexts, the decomposition digits and errors, for \(\mathtt{x} \in \{\bs, \ks\}\), satisfy \((B_{\mathsf{com}}/2)(B_{\mathsf{com}}^{D} - 1)/(B_{\mathsf{com}} - 1) \ge q/2\), \(\ge \max_{j \in [\ell_{\mathtt{x}}]} B_{\mathtt{x},j}/2\) and \(\ge B_{\rho,\mathtt{x}}/2\), respectively.
(A2) \(\beta^2 \ge (B_{\mathsf{com}}/2)^2 m_{\mathsf{tr}}\varphi + \sum_{G \in \mathcal{G}} E_G\), where \(m_{\mathsf{tr}}\varphi\) is the number of coefficients of the arithmetized trace and \(\mathcal{G}\) is the set of all collections.
(A3) For \((\mathsf{com}, \aux) \gets \mathsf{COM}.\mathsf{Com}(\mathsf{ck}, \vec{y})\) with \(\norm{\vec{y}} \le \beta\), \((\vec{y}, \aux)\) is a \(\beta\)-opening of \(\mathsf{com}\).
By construction of \(\mathsf{COM}\)~\cite[Fig.~1]{KLNOT26}, this holds if \(\beta_{\aux} = \beta_x[\mathrm{par}_{\mathsf{com}}]\), \RoKoko's bound on the opening information. \RoKoko uses it as perfect correctness of \(\mathsf{COM}\) in the proof of~\cite[Lem.~9]{KLNOT26}.
(A4) \(\hat{n} \ge n + 2\), and \(T_\bs\), \(\hat{n}\), the number \(J\) of constant-coefficient statements of (E2) and (E3), the number \(J_{\mathsf{n}}\) of collections, the number \(k_{\mathsf{sc}}\) of claims of \(\Xi_3\) and the trace length \(m_{\mathsf{tr}} = 2^{n_{\mathsf{w}}}\) are powers of two, after padding with trivial instances and zero entries, and \(2^h m_{\mathsf{tr}} = m_{\mathsf{w}} r\) with \(m_{\mathsf{w}}\) and \(r\) powers of two~\cite[Sec.~4, Fig.~6]{KLNOT26}.
(A5) \(\boldsymbol{\beta}_\Xi \ge \boldsymbol{\beta}^{\mathsf{hon}}\), the first assertion of \cref{fig:tfhe-valid}.
(A6) Every bound \(E_G\) is at least the squared norm of every collection of balanced \(B_{\mathsf{com}}\)-ary digits of decomposition digits and errors with coefficients within the ranges of \cref{sec:notation}, e.g.\ \(E_G \ge \abs{G}\varphi\, c_G^2\) for a bound \(c_G\) on the coefficients of the \(B_{\mathsf{com}}\)-ary digits in \(G\).
(A1) and (A4) are used for both correctness and knowledge soundness, (A2), (A3) and (A6) for correctness only, and (A5) for the empty witness.
The condition \(2\beta'^2 < q\) of \cref{thm:tour-ks} bounds the size of programs for a fixed \(q\), as \(\beta^2\) grows linearly with the number of bootstrappings under (A2). At the implemented parameters, \RoKoko's extracted bound on \(\mat{W}\) is at most about \(2^{24}\), below \(\sqrt{q/2} \approx 2^{24.5}\).

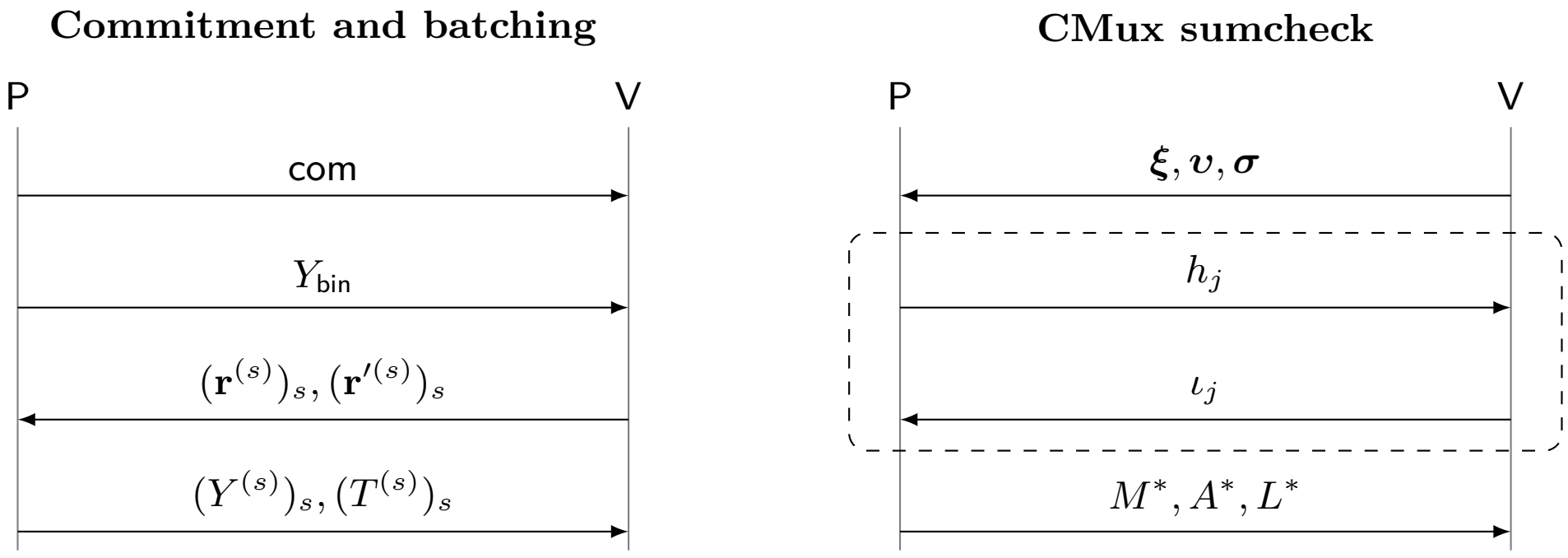
\begin{figure}[tp]
  \centering
  \begin{tikzpicture}[x=.01\linewidth,y=1cm,>=latex,font=\small]
    \foreach \x/\titletext in {2/{Commitment and batching},54/{CMux sumcheck}} {
      \begin{scope}[shift={(\x,0)}]
        \node at (21,0) {\textbf{\titletext}};
        \node at (3,-.55) {\(\prover\)};
        \node at (39,-.55) {\(\verifier\)};
        \draw[thin,gray] (3,-.8) -- (3,-4.2) (39,-.8) -- (39,-4.2);
      \end{scope}
    }
    \draw[->] (5,-1.35) -- node[above] {\(\mathsf{com}\)} (41,-1.35);
    \draw[->] (5,-2.25) -- node[above] {\(Y_{\mathsf{bin}}\)} (41,-2.25);
    \draw[<-] (5,-3.15) -- node[above] {\((\vec r^{(s)})_s,(\vec r'^{(s)})_s\)} (41,-3.15);
    \draw[->] (5,-4.05) -- node[above] {\((Y^{(s)})_s,(T^{(s)})_s\)} (41,-4.05);
    \draw[<-] (57,-1.35) -- node[above] {\(\boldsymbol{\xi},\boldsymbol{\upsilon},\boldsymbol{\sigma}\)} (93,-1.35);
    \draw[rounded corners,thin,dashed] (54,-1.65) rectangle (96,-3.4);
    \draw[->] (57,-2.25) -- node[above] {\(h_j\)} (93,-2.25);
    \draw[<-] (57,-3.15) -- node[above] {\(\iota_j\)} (93,-3.15);
    \draw[->] (57,-4.05) -- node[above] {\(M^*,A^*,L^*\)} (93,-4.05);
  \end{tikzpicture}
  \caption{Messages of \(\Pi_{\mathsf{BRIDGE}}\) for \(h=0\), read down the left panel, then down the right. Repeat the dashed pair for \(j\in[n_{\mathsf{zc}}]\) in order. For \(h>0\), the last message contains the evaluations of the descended components specified in \cref{sec:tour-descent}.}
  \label{fig:bridge-messages}
\end{figure}

\paragraph{Reductions.}
In each reduction, the verifier computes the output statement and the prover the output witness.
\Cref{fig:bridge-messages} shows the order of the messages before the Fiat--Shamir transform. Every verifier outputs \(\bot\) on input \(\bot\), consistent with \cref{lem:rok-composition}.

\begin{definition}[RoK Chain]\label{def:tour-roks}
  \leavevmode
  \begin{description}
    \item[{\(\Pi_{\mathsf{ARITH}} \colon \Xi_{\TFHE}[\cF] \to \Xi_{\mathsf{arith}}\)}:]
    No messages.
    The prover uses the trace \((c_{\ell + \tau}, \wit_\tau)_{\tau \in [T]}\) of \cref{fig:tfhe-relation}, or, for the empty witness, the trace of \(\Eval\) with the decomposition digits of \(\KeySwitch\) and of the external products, their errors, and the outputs of \(\ModSwitch\).
    The prover includes in \(\vec{y}\) the balanced \(B_{\mathsf{com}}\)-ary digits (\cref{sec:tour-norms}) of the representatives in \((-q/2, q/2)\) of the committed wires \(c_{\ell + \tau}\) (\cref{sec:tour-steps}), and computes the advice as follows.
    For \(I_\tau = (\mathtt{bs}, j, j')\) with \(\wit_\tau = (\vec{c}', \wit_\ks, \wit_\bs)\), \(\wit_\bs = ((\tilde{\vec{a}}, \tilde{b}), (\vec{u}_i, \boldsymbol{\rho}_i)_{i \in [n]})\), the LWE view \((\vec{a}, b) = \SampleExtract(\vec{c}')\) of \cref{sec:tour-packing} and \(a_n \coloneqq b\), the advice is the following:
    \begin{itemize}
      \item the balanced \(B_{\mathsf{com}}\)-ary digits of the representatives in \((-q/2, q/2)\) of \(\vec{c}'\),
      \item the balanced \(B_{\mathsf{com}}\)-ary digits of the decomposition digits and errors in \(\wit_\ks\),
      \item \(e^{(0)}_x, e^{(1)}_x\) encoding the one-hot vector of \(\tilde{c}_x \in [\conductor]\), where \(\tilde{c}_x \coloneqq \tilde{a}_x\) for \(x \in [n]\) and \(\tilde{c}_n \coloneqq \tilde{b}\),
      \item the binary elements \(\pi_{m,t}\) and \(\pi_{\mathsf{b}}\) of \cref{sec:tour-ms},
      \item the balanced \(B_{\mathsf{com}}\)-ary digits of \(\vec{u}_i\) and \(\boldsymbol{\rho}_i\),
      \item the slack element of every collection (\cref{sec:tour-norms}).
    \end{itemize}
    The output witness is the arithmetized trace \(\vec{y}\) made of these committed wires and advice, zero-padded to the length \(m_{\mathsf{tr}} = 2^{n_{\mathsf{w}}}\) of (A4), and the output statement is \(\stmt\).

    \item[{\(\check{\Pi} \colon \Xi_{\mathsf{arith}} \to \check{\Xi}_{\mathsf{arith}}\)}:]
    No messages.
    The output statement is \(\stmt\), and the output witness is \(\check{\vec{y}} \coloneqq \cf_{\ringsub}(\vec{y})\) (\cref{sec:tour-descent}). For \(h = 0\), \(\check{\Pi}\) is the identity.
    From here on we write \(\vec{y}\) for \(\cf_{\ringsub}(\vec{y})\).

    \item[{\(\Pi_{\mathsf{com}} \colon \check{\Xi}_{\mathsf{arith}} \to \Xi_1\)}:]
    The prover computes \((\mathsf{com}, \aux) \gets \mathsf{COM}.\mathsf{Com}(\mathsf{ck}, \vec{y})\)~\cite[Fig.~1]{KLNOT26} and sends \(\mathsf{com}\). There are no challenges.
    The output statement is \((\stmt, \mathsf{com})\), and the output witness \((\vec{y}, \aux)\).

    \item[{\(\Pi_{\mathsf{cc}} \colon \Xi_1 \to \Xi_2\)}:]
    Let \(\cf_0(Q_j) = \gamma_j\), \(j \in [J]\), be the constant-coefficient statements of (E2) and (E3) (\cref{sec:tour-ct-batch}).
    Let \(\cf_0(Z_g) = E_g\), \(g \in [J_{\mathsf{n}}]\), be the norm constraints (E7).
    The prover sends \(Y_{\mathsf{bin}}\), the sum of the elements \(\inner{\vec{b}}{\bar{\vec{b}} - \bar{\vecone}}\) of the bit checks (E1). The verifier sends \(\vec{r}^{(s)} \getsr \ZZ_q^{\log J}\) for \(s \in [m_{\mathsf{cc}}]\) and \(\vec{r}'^{(s)} \getsr \ZZ_q^{\log J_{\mathsf{n}}}\) for \(s \in [m_{\mathsf{n}}]\), and the prover replies \(Y^{(s)} = \sum_{j \in [J]} \eq(\vec{r}^{(s)}, j)\, Q_j\) and \(T^{(s)} = \sum_{g \in [J_{\mathsf{n}}]} \eq(\vec{r}'^{(s)}, g)\, Z_g\).
    The output statement is \((\stmt_1, Y_{\mathsf{bin}}, (\vec{r}^{(s)}, Y^{(s)})_{s \in [m_{\mathsf{cc}}]}, (\vec{r}'^{(s)}, T^{(s)})_{s \in [m_{\mathsf{n}}]})\) if \(\cf_0(Y_{\mathsf{bin}}) = 0\), \(\cf_0(Y^{(s)}) = \sum_{j \in [J]} \eq(\vec{r}^{(s)}, j)\, \gamma_j\) for all \(s \in [m_{\mathsf{cc}}]\) and \(\cf_0(T^{(s)}) = \sum_{g \in [J_{\mathsf{n}}]} \eq(\vec{r}'^{(s)}, g)\, E_g\) for all \(s \in [m_{\mathsf{n}}]\), and \(\bot\) otherwise. The output witness is \((\vec{y}, \aux)\).

    \item[{\(\Pi_{\mathsf{CMux}} \colon \Xi_2 \to \Xi_3\)}:]
    We state it for \(h = 0\). For \(h \ge 1\), the sumcheck runs on the top \(\ringsub\)-coefficient of \(\widetilde{M}\widetilde{A} - \widetilde{L}\), and \(M^*, A^*, L^*\) are replaced by \(M^*_j, A^*_j\), \(j \in [2^h]\), and \(L^*_{2^h - 1}\), as in \cref{sec:tour-descent}, with \(\boldsymbol{\upsilon}\), \(\boldsymbol{\sigma}\) and \(\Phi\) over \(\ringsub_q\) and \(\mathfrak{a} \mid \resdegsub\).
    The verifier sends \(\boldsymbol{\xi} \getsr \ring_q^{k+1}\), \(\boldsymbol{\upsilon} \getsr \ring_q^{n_{\mathsf{zc}}}\) and \(\boldsymbol{\sigma} \getsr (\FF_{q^{\mathfrak{a}}})^{\varphi/\mathfrak{a}}\). The challenge \(\boldsymbol{\xi}\) defines \(A\) and \(L\) of \cref{sec:tour-cmux-sumcheck}, and \(\boldsymbol{\sigma}\) defines \(\Phi = \boldsymbol{\sigma}^\tr \mathsf{sl}_{\mathfrak{a}}\).
    The parties run the sumcheck protocol with linear map \(\Phi\)~\cite[Sec.~7, App.~C.1, Lem.~13]{KLNOT26} on \(\sum_{\vec{b} \in \bin^{n_{\mathsf{zc}}}} \eq(\boldsymbol{\upsilon}, \vec{b})(\widetilde{M}\widetilde{A} - \widetilde{L})(\vec{b}) = 0\). In round \(j \in [n_{\mathsf{zc}}]\), the prover sends \(h_j \in \FF_{q^{\mathfrak{a}}}[Z]_{\le 3}\) and the verifier replies \(\iota_j \getsr \FF_{q^{\mathfrak{a}}}\).
    Finally the prover sends \(M^*, A^*, L^* \in \ring_q\).
    With \((\boldsymbol{\iota}_{\mathsf{b}}, \boldsymbol{\iota}_{\mathsf{s}}) = (\iota_j)_{j \in [n_{\mathsf{zc}}]}\), the output statement is \((\stmt_2, \boldsymbol{\xi}, \boldsymbol{\iota}_{\mathsf{b}}, \boldsymbol{\iota}_{\mathsf{s}}, M^*, A^*, L^*)\) if \(h_0(0) + h_0(1) = 0\), \(h_j(0) + h_j(1) = h_{j-1}(\iota_{j-1})\) for \(1 \le j < n_{\mathsf{zc}}\), and \(h_{n_{\mathsf{zc}}-1}(\iota_{n_{\mathsf{zc}}-1}) = \Phi\bigl(\eq(\boldsymbol{\upsilon}, (\boldsymbol{\iota}_{\mathsf{b}}, \boldsymbol{\iota}_{\mathsf{s}}))(M^*A^* - L^*)\bigr)\), and \(\bot\) otherwise. The output witness is \((\vec{y}, \aux)\).

    \item[{\(\Pi_{\mathsf{enc}} \colon \Xi_3 \to \Xi^{\mathsf{sum}}_{\mathsf{COM}}\)}:]
    No messages.
    The verifier outputs \(\bot\) unless the statement-only conditions of \(C_{\mathsf{arith}}\), i.e.\ its conjuncts that do not involve \(\vec{y}\), hold for the statement \(\stmt\) in its input.
    Otherwise the output statement is \((\mathsf{com}, \mat{F}, \mat{F}, (f^{(i)}_{\mathsf{sc}})_{i \in [k_{\mathsf{sc}}]})\), with \(\mat{F} \coloneqq \mat{A}_{n_0, m_{\mathsf{w}}}\) the matrix of the vSIS family \(\mathsf{ck} = \mat{A}\) with the first rank \(n_0\) of \(\mathrm{par}_{\mathsf{com}}\) and \(m_{\mathsf{w}}\) columns, \(\delta_{\mathsf{sc}} = 3\) and one \(f^{(i)}_{\mathsf{sc}}\) per claim of \(\Xi_3\), including the trivial claims of (A4). A claim \(\sum_{p \in [2^h m_{\mathsf{tr}}]} (c_p y_p \bar{y}_p + d_p y_p + d'_p \bar{y}_p) = t\) becomes \(\mathsf{MLE}[\vec{c}]\,\mathsf{x}_0\mathsf{x}_1 + \mathsf{MLE}[\vec{d}]\,\mathsf{x}_0 + \mathsf{MLE}[\vec{d}']\,\mathsf{x}_1 - t\,\eq(\mathsf{y}, \vec{0})\), in the notation of~\cite[Sec.~4]{KLNOT26}.
    Every claim of \(\Xi_3\) has this form, since the relations defining \(Y_{\mathsf{bin}}\) and the \(T^{(s)}\) are sums of terms \(y_p \bar{y}_p\) and \(y_p\), and the relations defining the \(Y^{(s)}\), the claims on \(M^*, A^*, L^*\) and the remaining constraints of \(C_3\) are linear (\cref{sec:tour-summary,sec:tour-ct-batch,sec:tour-cmux-sumcheck}).
    The output witness is \((\mat{W}, \mat{Y}, \aux)\) with column-wise vectorisations \(\vectt(\mat{W}) = \vectt(\mat{Y}) = \vec{y}\).
  \end{description}
  \(\Pi_{\mathsf{BRIDGE}} \coloneqq \Pi_{\mathsf{enc}} \circ \Pi_{\mathsf{CMux}} \circ \Pi_{\mathsf{cc}} \circ \Pi_{\mathsf{com}} \circ \check{\Pi}\) is their sequential composition (\cref{lem:rok-composition}).
\end{definition}

From \(\Xi^{\mathsf{sum}}_{\mathsf{COM}}\) on, \RoKoko is used as a black box~\cite[Sec.~8]{KLNOT26}.
\RoKoko's \(\Pi_{\mathsf{lin}} \colon \Xi^{\mathsf{sum}}_{\mathsf{COM}} \to \Xi^{\mathsf{lin}}_{\mathsf{COM}}\), into its committed-linear relation~\cite[Sec.~4]{KLNOT26}, batches the \(k_{\mathsf{sc}}\) sumcheck claims with the weights \(\eq(i, \boldsymbol{\gamma})\) for a random \(\boldsymbol{\gamma}\), with \(i\) identified with its bit string, and runs one sumcheck with a random map \(\Phi = \boldsymbol{\sigma}^\tr \mathsf{sl}_{\mathfrak{a}}\), which ends in linear claims~\cite[Fig.~6, Lem.~11]{KLNOT26}.
A projection \(\Pi_{\mathsf{proj}}\), one of \(\Pi_{\mathsf{proj\text{-}c}}\) and \(\Pi_{\mathsf{proj\text{-}f}}\)~\cite[Figs.~2~\&~3, Lem.~7~\&~8]{KLNOT26}, followed by \(\Pi_{\mathsf{fold\text{-}split}}\)~\cite[Lem.~9]{KLNOT26}, maps \(\Xi^{\mathsf{lin}}_{\mathsf{COM}}\) back to \(\Xi^{\mathsf{sum}}_{\mathsf{COM}}\) and, under the assumptions of~\cite[Sec.~8.1]{KLNOT26}, shortens the witness by a factor \(\Omega(\rho)\)~\cite[Tab.~4]{KLNOT26} (the parameter \(\rho\) of~\cite[Sec.~8.1]{KLNOT26}, unrelated to the decomposition errors).
The instance output by \(\Pi_{\mathsf{enc}}\), with \(\mat{W} = \mat{Y}\) and the recursive commitment of \(\mathsf{ck}\), is not of the form assumed in~\cite[Sec.~8.1]{KLNOT26}, which takes a commitment of depth \(1\). The first \(\Pi_{\mathsf{fold\text{-}split}}\) carries the committed \(\mat{Y}\) in its witness~\cite[Lem.~9]{KLNOT26}, so the shrinking starts from the second iteration.
\(\Pi_{\mathsf{lin}}\) and \(\Pi_{\mathsf{fold\text{-}split}} \circ \Pi_{\mathsf{proj}}\) alternate until the witness is short.
The final step of~\cite[Sec.~8]{KLNOT26}, written as a RoK, is \(\Pi_{\mathsf{final}} \colon \Xi^{\mathsf{lin}}_{\mathsf{COM}} \to \Xi_{\mathsf{acc}} \coloneqq \{(\pubparam, 1, \emptystring)\}\).
In it, the prover sends the witness in the clear, and the verifier outputs \(1\) if it satisfies \(\Xi^{\mathsf{lin}}_{\mathsf{COM}}\) and \(\bot\) otherwise.
The correctness and knowledge errors of \(\Pi_{\mathsf{lin}}\), \(\Pi_{\mathsf{proj}}\) and \(\Pi_{\mathsf{fold\text{-}split}}\) are those of the cited lemmas. In particular, both projections have a non-zero correctness error~\cite[Lem.~7, 8]{KLNOT26}.
\cite{KLNOT26} proves each of them knowledge sound with an expected polynomial-time extractor~\cite[Def.~3]{KLNOT26}, but states its running time only informally in the proofs and gives no theorem for their composition~\cite[Sec.~8]{KLNOT26}.
We therefore do not bound the extraction time of the whole chain, and \cref{cor:tour-sound} assumes its knowledge soundness directly.
The implementation uses \RoKoko's ring of degree \(128\) modulo \(q = 2^{50} - 447\), whose residue degree is \(\resdegsub = 4\) instead of \(2\)~\cite[Sec.~9.1]{KLNOT26}, and challenges of \(\Pi_{\mathsf{fold\text{-}split}}\) with fixed-weight ternary coefficients and bounded operator norm. The knowledge error of \(\Pi_{\mathsf{fold\text{-}split}}\)~\cite[Lem.~9]{KLNOT26} then also depends on the probability that two challenges have a non-invertible difference, which the heuristic of~\cite[Sec.~9.1]{KLNOT26} estimates at about \(\varphi/(2^h\resdegsub q^{\resdegsub}) \approx 2^{-195}\), and which we do not bound rigorously for this distribution.
\(\Pi_{\mathsf{final}}\) is perfectly correct and has knowledge error \(0\), since its extractor outputs the witness sent in the clear.

\begin{lemma}[Arithmetization]\label{lem:tour-arith}
  \leavevmode
  \begin{enumerate}
    \item Under (A1), (A2), (A5) and (A6), \(\Pi_{\mathsf{ARITH}} \colon \Xi_{\TFHE}[\cF] \to \Xi_{\mathsf{arith}}[\beta]\) is perfectly correct on the tuples whose witness is empty or a trace that agrees with the verifier on the public wires, whose switched values are the outputs of \(\ModSwitch\), whose decomposition digits and errors have coefficients of absolute value at most \(\max_{j \in [\ell_{\mathtt{x}}]} B_{\mathtt{x},j}/2\) and \(B_{\rho,\mathtt{x}}/2\), and in which every collection \(G\) (\cref{sec:tour-norms}) has squared norm at most \(E_G\).
    \item Under (A1), if \(2\beta'^2 < q\), then \(\Pi_{\mathsf{ARITH}}\) is knowledge sound from \(\Xi^+_{\TFHE}[\cF] \lor \Xi^{\mathsf{sis}}\) to \(\Xi_{\mathsf{arith}}[\beta'] \lor \Xi^{\mathsf{sis}}\), with knowledge error \(0\), extraction overhead \(1\), and polynomial extraction time.
  \end{enumerate}
\end{lemma}
\begin{proof}
  The proof goes instruction by instruction. The equations are those of \cref{sec:tour-summary}.
  For the key-switched ciphertext \(\vec{c}' = (\hat{a}_0, \ldots, \hat{a}_{k_s-1}, \hat{b})\) of a bootstrapping, the entries of its LWE view \((\vec{a}, b) = \SampleExtract(\vec{c}')\) are \(a_{m\varphi + i} = \cf_0(\zeta^{-i} \bar{\hat{a}}_m)\) for \(m\varphi+i<n\) and \(b = \cf_0(\hat{b})\) (\cref{sec:tour-packing}), and we write \(a_n \coloneqq b\).

  (1) Let \((\pubparam, \stmt, \wit) \in \Xi_{\TFHE}[\cF]\).
  If \(\wit = \emptystring\), the trace \(\wit^*\) of \(\Eval\), with the decomposition digits of \(\KeySwitch\) and of the external products, their errors, and the outputs of \(\ModSwitch\), is a witness for the same statement by (A5) and \cref{lem:tfhe-honest}, using the condition \(q \le B_{\rho,\mathtt{x}} \prod_{j \in [\ell_{\mathtt{x}}]} B_{\mathtt{x},j}\) of \cref{sec:tfhe}.
  Its public wires are the verifier's, since both are computed as in \(\Eval\).
  So let \(\wit = (c_{\ell + \tau}, \wit_\tau)_{\tau \in [T]}\) be a trace, which agrees with the verifier on the public wires and whose switched values are the outputs of \(\ModSwitch\), by hypothesis.
  Let \(\vec{y}\) be the arithmetized trace computed from it by the prover of \cref{def:tour-roks}.
  The \(B_{\mathsf{com}}\)-ary digits that this prover computes exist by (A1), as the decomposition digits and errors of \(\wit\) are integer vectors within these coefficient bounds, and recombining the \(B_{\mathsf{com}}\)-ary digits gives them back.
  The slack elements exist by the hypothesis on the squared norms of the collections, which holds for the trace of \(\Eval\) by (A6) (\cref{sec:tour-norms}), so (E7) holds.
  Now (E1) holds by \cref{lem:tour-ct}, since every committed bit lies in \(\bin\). (E3) holds by \cref{lem:tour-ct}, as \(\vec{e}_x\) has a single entry \(1\). Then \cref{lem:tour-onehot} and (A1) give \(\cf_0(P_x) = \tilde{c}_x\) and \(\zeta^{\tilde{c}_x} = e^{(0)}_x - e^{(1)}_x\), and (E2) holds, as the binary elements are the binary decompositions of the representatives of the shifted entries and their top bits are the switched values by \cref{lem:tour-ms}(1) and the hypothesis on \(\wit\).
  For (E4), the start equation holds by definition of the derived \(\acc_0\), which is \(\acc_0\) of \(\Xi_\bs\), the CMux steps are the assertions of \(\Xi_\bs\), and the stop equation is its last assertion \(c_{\ell+\tau} = \acc_n\).
  (E5) consists of the assertions of \(\Xi_\ks\) for the statement \((c_j, \vec{c}')\).
  (E6) consists of the assertions of \(\Xi_{\TFHE}\) for \(\mathtt{lin}\) and the outputs on committed wires, and the output checks on public wires are the remaining output assertions.
  Finally, every committed coefficient outside the slack elements is a bit or a coefficient of a balanced \(B_{\mathsf{com}}\)-ary digit, so of absolute value at most \(B_{\mathsf{com}}/2\), and every slack element has \(\norm{s_G}^2 \le E_G\), so \(\norm{\vec{y}} \le \beta\) by (A2), and the conditions on \(\pk\), \(f\) and the statement are those of \(\Xi_{\TFHE}[\cF]\).

  (2) The extractor runs \(\prover^*\) once on \(\stmt\) and obtains its output witness \(\vec{y}\).
  If \(\vec{y}\) solves \(\Xi^{\mathsf{sis}}\), it outputs \(\vec{y}\).
  Otherwise it outputs the trace \(\wit = (c_{\ell + \tau}, \wit_\tau)_{\tau \in [T]}\) whose wires are the committed wires of \(\vec{y}\), reduced modulo \(q\), and the public wires.
  Its \(\wit_\tau\) are \(\emptystring\) for \(\mathtt{lin}\), \(\mathtt{rot}\), \(\mathtt{const}\), \(\mathtt{ks}\) and \(\mathtt{pack}\), and \((\vec{c}', \wit_\ks, ((\tilde{\vec{a}}, \tilde{b}), (\vec{u}_i, \boldsymbol{\rho}_i)_{i \in [n]}))\) for \(\mathtt{bs}\), with \(\vec{c}'\) recomposed from its \(B_{\mathsf{com}}\)-ary digits and reduced modulo \(q\), \(\wit_\ks\) the derived decomposition digits and errors of its key switch, with the switched values \(\tilde{c}_x = \cf_0(P_x)\) reduced into \([\conductor]\).
  This takes polynomial time.
  It remains to show that if \((\pubparam, \stmt, \vec{y}) \in \Xi_{\mathsf{arith}}[\beta']\), then \(\wit\) is a witness of \(\Xi^+_{\TFHE}[\cF]\) for \(\stmt\). In that case the extractor succeeds whenever \(\prover^*\) does, which gives knowledge error \(0\).
  Every bit vector \(\vec{b}\) of \(\vec{y}\) has \(2\norm{\vec{b}}^2 \le 2\beta'^2 < q\), so by (E1) and \cref{lem:tour-binary} all bits are in \(\bin\).
  By (E3) and \cref{lem:tour-onehot}, each \(\vec{e}_x\) is a unit vector, \(\tilde{c}_x = \cf_0(P_x) \in [\conductor]\), and \(\zeta^{\tilde{c}_x} = e^{(0)}_x - e^{(1)}_x\).
  By (E2) and \cref{lem:tour-ct}, the bits of every entry \(x\) in the binary elements satisfy the hypothesis of \cref{lem:tour-ms} for \(c = a_x\) and its shift, and \(\tilde{c}_x = \cf_0(P_x)\) is their top bits.
  So \cref{lem:tour-ms}(2) gives the window assertions of \(\Xi_\bs\) with \(\beta^+_{\mathtt{ms}}\).
  By (E7), \(2\beta'^2 < q\) and \cref{lem:tour-norm}, the decomposition digits and errors derived from the \(B_{\mathsf{com}}\)-ary digits are integer vectors within the bounds \(\beta^+_{d,\mathtt{x}}, \beta^+_{\rho,\mathtt{x}}\) of \(\Xi^+_{\TFHE}\).
  By the start equation of (E4), which holds by definition as \(c_{j'}\) is public, \(\acc_0\) is the initial accumulator \(\zeta^{-\tilde{b}} \cdot c_{j'}\) of \(\Xi_\bs\), so the CMux steps and the stop equation of (E4) are the remaining assertions of \(\Xi_\bs\).
  (E5) gives the assertions of \(\Xi_\ks\) for \((c_j, \vec{c}')\).
  (E6) and the output checks give the assertions of \(\Xi_{\TFHE}\) for \(\mathtt{lin}\) and the outputs, the assertions of the instructions with public wires hold by construction, the types hold as committed wires have \(k + 1\) entries and key-switched ciphertexts \(k_s + 1\), and the conditions on \(\pk\), \(f\) and the statement are in \(C_{\mathsf{arith}}\).
  \qed
\end{proof}

\begin{lemma}[Descent]\label{lem:tour-desc}
  \(\check{\Pi} \colon \Xi_{\mathsf{arith}}[\beta] \to \check{\Xi}_{\mathsf{arith}}[\beta]\) is perfectly correct and knowledge sound from \(\Xi_{\mathsf{arith}}[\beta'] \lor \Xi^{\mathsf{sis}}\) to \(\check{\Xi}_{\mathsf{arith}}[\beta'] \lor \Xi^{\mathsf{sis}}\), with knowledge error \(0\), extraction overhead \(1\), and polynomial extraction time, for all \(h \ge 0\) and \(\beta\).
\end{lemma}
\begin{proof}
  The map \(\cf_{\ringsub}\) is a bijection from \(\ring^{m_{\mathsf{tr}}}\) to \(\ringsub^{2^h m_{\mathsf{tr}}}\) that keeps every coefficient, hence the norm, and \(\check{\Xi}_{\mathsf{arith}}[\beta]\) is the image of \(\Xi_{\mathsf{arith}}[\beta]\) under it, with the same statements.
  So the honest output lies in \(\check{\Xi}_{\mathsf{arith}}[\beta]\) whenever the input lies in \(\Xi_{\mathsf{arith}}[\beta]\).
  The extractor runs \(\prover^*\) once, outputs a solution of \(\Xi^{\mathsf{sis}}\) unchanged, and otherwise maps the output witness back by the inverse of \(\cf_{\ringsub}\), which lies in \(\Xi_{\mathsf{arith}}[\beta']\) whenever the output lies in \(\check{\Xi}_{\mathsf{arith}}[\beta']\).
  \qed
\end{proof}

\begin{proof}[Proof of \cref{thm:tour-correct}]
  By \cref{lem:rok-composition}(1), it suffices to show that each reduction in rows 0--5 is perfectly correct between consecutive relations of \cref{tab:tour-roks}, with bound \(\beta\).

  For \(\Pi_{\mathsf{ARITH}}\), this is \cref{lem:tour-arith}(1).
  For \(\check{\Pi}\), this is \cref{lem:tour-desc}.
  For \(\Pi_{\mathsf{com}}\), it follows from (A3).
  For \(\Pi_{\mathsf{cc}}\), the honest \(Y_{\mathsf{bin}}\), \(Y^{(s)}\) and \(T^{(s)}\) satisfy the relations of \(\Xi_2\) by definition, \(\cf_0(Y_{\mathsf{bin}}) = 0\) by \(\ZZ_q\)-linearity of \(x \mapsto \cf_0(x)\) and the bit checks of \(\Xi_1\), and \(\cf_0(Y^{(s)}) = \sum_{j \in [J]} \eq(\vec{r}^{(s)}, j) \cf_0(Q_j) = \sum_{j \in [J]} \eq(\vec{r}^{(s)}, j)\, \gamma_j\) by \(\ZZ_q\)-linearity of \(x \mapsto \cf_0(x)\) and the constant-coefficient statements of \(\Xi_1\), and likewise \(\cf_0(T^{(s)}) = \sum_{g \in [J_{\mathsf{n}}]} \eq(\vec{r}'^{(s)}, g)\, E_g\) by the norm constraints (E7) of \(\Xi_1\), so the verifier does not output \(\bot\).
  For \(\Pi_{\mathsf{CMux}}\), by (E4) and the padding, \(\widetilde{M}\widetilde{A} - \widetilde{L}\), and hence its top \(\ringsub\)-coefficient, vanishes on \(\bin^{n_{\mathsf{zc}}}\), so the claimed sum \(0\) is correct, the sumcheck with linear map is perfectly correct~\cite[Lem.~13]{KLNOT26}, and the honest \(M^*, A^*, L^*\) satisfy the three evaluation claims by definition.
  For \(\Pi_{\mathsf{enc}}\), the verifier does not output \(\bot\), as the statement-only conditions of \(C_{\mathsf{arith}}\) are part of the condition of \(\Xi_3\).
  On \(\vec{b} \in \bin^{n_{\mathsf{w}} + h}\), every multilinear extension agrees with its vector and \(\eq(\vec{b}, \vec{0}) = [\vec{b} = \vec{0}]\), so \(\sum_{\vec{b} \in \bin^{n_{\mathsf{w}} + h}} f^{(i)}_{\mathsf{sc}}(\mathsf{MLE}[\vec{y}], \mathsf{MLE}[\bar{\vec{y}}])(\vec{b}) = \sum_{p \in [2^h m_{\mathsf{tr}}]} (c_p y_p \bar{y}_p + d_p y_p + d'_p \bar{y}_p) - t\), and each claim of \(\Xi_3\) holds if and only if its sumcheck claim does.
  With \(\mat{F} = \mat{H}\) and \(\vectt(\mat{W}) = \vectt(\mat{Y}) = \vec{y}\), the remaining conditions of \(\Xi^{\mathsf{sum}}_{\mathsf{COM}}[\beta]\) are those of \(\Xi_3[\beta]\).
  \qed
\end{proof}

The reductions \(\Pi_{\mathsf{cc}}\) and \(\Pi_{\mathsf{CMux}}\) both satisfy the hypotheses of \cref{lem:tour-batch-ks}.

\begin{lemma}[Batching]\label{lem:tour-batch-ks}
  Let \(\Xi_a[\beta']\) and \(\Xi_b[\beta']\) be relations whose statements contain a commitment \(\mathsf{com}\) and whose witnesses are \((\vec{y}, \aux)\), with \((\pubparam, \stmt, (\vec{y}, \aux)) \in \Xi_\bullet[\beta']\) iff \((\vec{y}, \aux)\) is a \(\beta'\)-opening of \(\mathsf{com}\) and \(C_\bullet(\stmt, \vec{y})\), for efficiently decidable predicates \(C_a, C_b\).
  Let \(\Pi \colon \Xi_a \to \Xi_b\) be a \(k_\Pi\)-round RoK in which the honest prover outputs its input witness, and the verifier outputs \(\bot\) or a statement \(\stmt_b\) that extends \(\stmt_a\) by part of the transcript, with the same \(\mathsf{com}\).
  Suppose that for every \(\stmt_a\), every \(\hat{\vec{y}}\) with \(\norm{\hat{\vec{y}}} \le \beta'\) and \(\neg C_a(\stmt_a, \hat{\vec{y}})\), and every prover \(\prover^*\),
  \[
    \prob{\stmt_b \neq \bot \land C_b(\stmt_b, \hat{\vec{y}})} \le \kappa,
  \]
  where \(\stmt_b\) is the output of \(\verifier\) when interacting with \(\prover^*\) on \(\stmt_a\).
  Then \(\Pi\) is knowledge sound from \(\Xi_a[\beta'] \lor \Xi^{\mathsf{sis}}\) to \(\Xi_b[\beta'] \lor \Xi^{\mathsf{sis}}\) with knowledge error \(\kappa\), extraction overhead \(2\), and extraction time \(2(k_\Pi + 1 + t_{\verifier} + t_{\mathsf{dec}}) + t_{\mathsf{break}}\), where \(t_{\verifier}\) is the running time of \(\verifier\), \(t_{\mathsf{dec}}\) bounds the time to decide the relations and \(C_a\), and \(t_{\mathsf{break}}\) is the time of the reduction of~\cite[Lem.~4]{KLNOT26}.
\end{lemma}
\begin{proof}
  Fix \(\pubparam\), \(\stmt_a\) and a deterministic prover \(\prover^*\).
  A run of \(\prover^*\) with uniform challenges \(c\) yields \(\stmt_b(c)\) and an output witness \(\wit(c)\).
  Let \(\mathsf{Win}(c)\) be the event that \((\pubparam, \stmt_b(c), \wit(c)) \in \Xi_b[\beta'] \lor \Xi^{\mathsf{sis}}\), let \(\mathsf{Win}_b(c)\) be the event that it lies in \(\Xi_b[\beta']\), in which case we write \(\wit(c) = (\vec{y}(c), \aux(c))\), and let \(p \coloneqq \prob{\mathsf{Win}}\).
  The extractor \(\ext\) runs \(\prover^*\) once with fresh challenges \(c\).
  If \(\neg \mathsf{Win}(c)\), it outputs \(\wit(c)\).
  If \(\wit(c)\) solves \(\Xi^{\mathsf{sis}}\), it outputs \(\wit(c)\).
  If \(\mathsf{Win}_b(c)\) and \(C_a(\stmt_a, \vec{y}(c))\), it outputs \(\wit(c)\), which lies in \(\Xi_a[\beta']\), as the commitment and the norm conditions are the same in both relations.
  Otherwise it reruns \(\prover^*\) with fresh challenges \(c'\) until \(\mathsf{Win}(c')\).
  If \(\wit(c')\) solves \(\Xi^{\mathsf{sis}}\), it outputs it.
  If \(\vec{y}(c') \neq \vec{y}(c)\), then \((\vec{y}(c), \aux(c))\) and \((\vec{y}(c'), \aux(c'))\) are two openings of the same \(\mathsf{com}\) of norm at most \(\beta'\), and \(\ext\) outputs the resulting solution of \(\Xi^{\mathsf{sis}}\)~\cite[Lem.~4]{KLNOT26}.
  Otherwise it outputs \(\wit(c)\).

  \emph{Overhead.} The rerun loop is entered with probability at most \(p\) and then takes \(1/p\) runs in expectation, so the expected number of runs is at most \(1 + p \cdot (1/p) = 2\). Each run takes \(k_\Pi + 1\) answers of \(\prover^*\), one run of \(\verifier\) and one decision, which gives the stated time.

  \emph{Error.}
  If \(\mathsf{Win}(c)\) holds, \(\ext\) fails to output a witness of \(\Xi_a[\beta'] \lor \Xi^{\mathsf{sis}}\) only in the event \(F\) that \(\mathsf{Bad}(c) \coloneqq \mathsf{Win}_b(c) \land \neg C_a(\stmt_a, \vec{y}(c))\) holds and the rerun ends with \(\mathsf{Win}_b(c')\) and \(\vec{y}(c') = \vec{y}(c)\).
  Let \(\mathcal{Y}\) be the set of values that \(\vec{y}(c)\) takes with non-zero probability. For a fixed \(\hat{\vec{y}} \in \mathcal{Y}\), let \(a_{\hat{\vec{y}}} \coloneqq \prob{\mathsf{Bad}(c) \land \vec{y}(c) = \hat{\vec{y}}}\) and \(b_{\hat{\vec{y}}} \coloneqq \prob{\mathsf{Win}_b(c) \land \vec{y}(c) = \hat{\vec{y}}}\).
  The event in \(a_{\hat{\vec{y}}}\) implies \(\stmt_b(c) \neq \bot\), \(C_b(\stmt_b(c), \hat{\vec{y}})\) and \(\neg C_a(\stmt_a, \hat{\vec{y}})\), so \(a_{\hat{\vec{y}}} \le \kappa\) by hypothesis, applied to the fixed \(\hat{\vec{y}}\), which has \(\norm{\hat{\vec{y}}} \le \beta'\) as \(\mathsf{Win}_b(c)\) holds, and to \(\prover^*\).
  The rerun returns \(c'\) distributed as a uniform challenge conditioned on \(\mathsf{Win}\), independent of \(c\), so
  \[
    \prob{F} = \sum_{\hat{\vec{y}} \in \mathcal{Y}} a_{\hat{\vec{y}}} \cdot \frac{b_{\hat{\vec{y}}}}{p} \le \frac{\kappa}{p} \sum_{\hat{\vec{y}} \in \mathcal{Y}} b_{\hat{\vec{y}}} \le \kappa,
  \]
  as \(\sum_{\hat{\vec{y}} \in \mathcal{Y}} b_{\hat{\vec{y}}} \le p\).
  Hence \(\ext\) outputs a witness of \(\Xi_a[\beta'] \lor \Xi^{\mathsf{sis}}\) with probability at least \(p - \kappa\), as \cref{def:rok-ks} requires.
  \qed
\end{proof}

\begin{lemma}[Batching Errors]\label{lem:tour-batch-errors}
  Under (A1) and (A4), the hypothesis of \cref{lem:tour-batch-ks} holds
  for \(\Pi_{\mathsf{cc}} \colon \Xi_1 \to \Xi_2\) with \(\kappa = (\log J / q)^{m_{\mathsf{cc}}} + (\log J_{\mathsf{n}} / q)^{m_{\mathsf{n}}}\) if \(2\beta'^2 < q\),
  and for \(\Pi_{\mathsf{CMux}} \colon \Xi_2 \to \Xi_3\) with \(\kappa = (1 + n_{\mathsf{zc}})/q^{\resdegsub} + (3n_{\mathsf{zc}} + 1)/q^{\mathfrak{a}}\).
\end{lemma}
\begin{proof}
  In each case the constraints that the reduction does not replace are the same in \(C_a\) and \(C_b\), so if \(\neg C_a(\stmt_a, \hat{\vec{y}})\) and \(C_b(\stmt_b, \hat{\vec{y}})\), one of the replaced constraints fails for \(\hat{\vec{y}}\) and its replacement holds.

  For \(\Pi_{\mathsf{cc}}\), if a bit check fails for \(\hat{\vec{y}}\), then, as \(\norm{\hat{\vec{y}}} \le \beta'\) and \(2\beta'^2 < q\), \(\cf_0(Y_{\mathsf{bin}}(\hat{\vec{y}})) \neq 0\) by the argument of \cref{lem:tour-binary} applied to all bits at once, so if the relation defining \(Y_{\mathsf{bin}}\) holds, the verifier outputs \(\bot\).
  Next suppose that a constant-coefficient statement of (E2) or (E3) fails, so \(\boldsymbol{\Gamma} \coloneqq (\cf_0(Q_j(\hat{\vec{y}})) - \gamma_j)_{j \in [J]} \neq 0\).
  If \(\stmt_b \neq \bot\) and the relation defining \(Y^{(s)}\) holds for \(\hat{\vec{y}}\), then \(\sum_{j \in [J]} \eq(\vec{r}^{(s)}, j)\, \Gamma_j = \cf_0(Y^{(s)}) - \sum_{j \in [J]} \eq(\vec{r}^{(s)}, j)\, \gamma_j = 0\) for every \(s\).
  The \(\vec{r}^{(s)}\) are independent and uniform, and by \cref{lem:tour-rlc}(2) each equation holds with probability at most \(\log J / q\).
  If neither case applies, some norm constraint (E7) fails, so \(\boldsymbol{\Gamma}' \coloneqq (\cf_0(Z_g(\hat{\vec{y}})) - E_g)_{g \in [J_{\mathsf{n}}]} \neq 0\), and the same argument with the \(\vec{r}'^{(s)}\) and the relations defining the \(T^{(s)}\) bounds the probability by \((\log J_{\mathsf{n}} / q)^{m_{\mathsf{n}}}\).
  Each of these bounds is at most \(\kappa\).

  For \(\Pi_{\mathsf{CMux}}\), some equation of (E4) fails for \(\hat{\vec{y}}\), with index \((\nu, i)\) as in the paragraph ``One row per equation'' of \cref{sec:tour-cmux-sumcheck}.
  Write \(g \coloneqq \widetilde{M}\widetilde{A} - \widetilde{L}\), evaluated on \(\hat{\vec{y}}\), and \(H(\boldsymbol{\upsilon}) \coloneqq \sum_{\vec{b} \in \bin^{n_{\mathsf{zc}}}} \eq(\boldsymbol{\upsilon}, \vec{b})\, g(\vec{b})\).
  We write the proof for \(h = 0\), where \(\resdegsub = \mathfrak{e}\). For \(h \ge 1\), \(g\) is the top \(\ringsub\)-coefficient of \(\widetilde{M}\widetilde{A} - \widetilde{L}\), and the same argument runs in \(\ringsub_q\) (\cref{sec:tour-descent}).
  By \cref{lem:tour-rlc}(1), \(g(\nu, i) = 0\) with probability at most \(q^{-\mathfrak{e}}\) over \(\boldsymbol{\xi}\).
  If \(g(\nu, i) \neq 0\), then \(H\) is a multilinear polynomial in \(\boldsymbol{\upsilon}\) that is non-zero in a slot in which \(g(\nu, i)\) is non-zero, since \(H(\nu, i) = g(\nu, i)\) by \(\eq(\vec{b}, \vec{b}') = [\vec{b} = \vec{b}']\) on bit strings, so \(H(\boldsymbol{\upsilon}) = 0\) with probability at most \(n_{\mathsf{zc}}/q^{\mathfrak{e}}\) by the Schwartz--Zippel lemma in that slot~\cite[Lem.~3.3]{Thaler23}.
  If \(H(\boldsymbol{\upsilon}) \neq 0\), then \(\mathsf{sl}_{\mathfrak{a}}(H(\boldsymbol{\upsilon}))\) is a non-zero vector, and \(\Phi(H(\boldsymbol{\upsilon})) = \boldsymbol{\sigma}^\tr \mathsf{sl}_{\mathfrak{a}}(H(\boldsymbol{\upsilon})) = 0\) with probability \(q^{-\mathfrak{a}}\) over \(\boldsymbol{\sigma}\).
  If \(\Phi(H(\boldsymbol{\upsilon})) \neq 0\), the claimed sum \(0\) is false, and since the three evaluation claims hold for \(\hat{\vec{y}}\), the verifier's final check is the final check of the sumcheck protocol for the polynomial \(\Phi(\eq(\boldsymbol{\upsilon}, \cdot)\, g)\) over \(\FF_{q^{\mathfrak{a}}}\), of individual degree at most \(3\) in \(n_{\mathsf{zc}}\) variables.
  This uses that the challenges are drawn from \(\FF_{q^{\mathfrak{a}}} \subseteq \ring_q\) and that \(\Phi\) is \(\FF_{q^{\mathfrak{a}}}\)-linear~\cite[Sec.~7]{KLNOT26}, so that \(\Phi(h(\boldsymbol{\iota})) = \Phi(h)(\boldsymbol{\iota})\) for \(h \coloneqq \eq(\boldsymbol{\upsilon}, \cdot)\, g\) and every challenge point \(\boldsymbol{\iota}\)~\cite[App.~C.1, Rem.~8]{KLNOT26}.
  It passes with probability at most \(3n_{\mathsf{zc}}/q^{\mathfrak{a}}\) by~\cite[Lem.~13]{KLNOT26} (see also~\cite[Prop.~4.1]{Thaler23}).
  A union bound over the four events gives \(\kappa\).
  \qed
\end{proof}

\begin{proof}[Proof of \cref{thm:tour-ks}]
  By \cref{lem:rok-composition}(2), it suffices to show knowledge soundness of the six reductions between consecutive relations of the form \(\Xi[\beta'] \lor \Xi^{\mathsf{sis}}\), starting from \(\Xi^+_{\TFHE}[\cF] \lor \Xi^{\mathsf{sis}}\), with the errors summing and the overheads multiplying to \(1 \cdot 1 \cdot 1 \cdot 2 \cdot 2 \cdot 1 = 4\).
  \(\Pi_{\mathsf{ARITH}}\) is covered by \cref{lem:tour-arith}(2), and \(\check{\Pi}\) by \cref{lem:tour-desc}, each with error \(0\) and overhead \(1\).
  \(\Pi_{\mathsf{cc}}\) and \(\Pi_{\mathsf{CMux}}\) are covered by \cref{lem:tour-batch-ks,lem:tour-batch-errors}, with overhead at most \(2\) for every prover.
  \(\Pi_{\mathsf{com}}\), from \(\check{\Xi}_{\mathsf{arith}}[\beta'] \lor \Xi^{\mathsf{sis}}\) to \(\Xi_1[\beta'] \lor \Xi^{\mathsf{sis}}\), has no challenges. Its extractor runs \(\prover^*\) once. It outputs a solution of \(\Xi^{\mathsf{sis}}\) unchanged, and otherwise the trace part \(\vec{y}\) of the output witness. If the output lies in \(\Xi_1[\beta'] \lor \Xi^{\mathsf{sis}}\), the extracted witness lies in \(\check{\Xi}_{\mathsf{arith}}[\beta'] \lor \Xi^{\mathsf{sis}}\), since \(\Xi_1[\beta']\) requires \(\check{C}_{\mathsf{arith}}\) and the norm bound \(\norm{\vec{y}} \le \beta'\), which together are the condition of \(\check{\Xi}_{\mathsf{arith}}[\beta']\).
  \(\Pi_{\mathsf{enc}}\) has no challenges either. Its extractor runs \(\prover^*\) once, outputs a solution of \(\Xi^{\mathsf{sis}}\) as it is, and maps \((\mat{W}, \mat{Y}, \aux) \in \Xi^{\mathsf{sum}}_{\mathsf{COM}}[\beta']\) to \((\vectt(\mat{Y}), \aux)\), which lies in \(\Xi_3[\beta']\). Indeed, the output statement is not \(\bot\), so the statement-only conditions of \(C_{\mathsf{arith}}\) hold, the bounds \(\norm{\vectt(\mat{Y})} \le \beta_{\mathsf{y}} = \beta'\) and \(\norm{\aux} \le \beta_{\aux}\) and \(\mathsf{COM}.\mathsf{Verify}\) are those of \(\Xi^{\mathsf{sum}}_{\mathsf{COM}}[\beta']\), and \(\mat{F}(\mat{W} - \mat{Y}) = 0 \bmod q\) gives \(\mat{W} = \mat{Y}\) unless a non-zero column of \(\mat{W} - \mat{Y}\), of norm at most \(2\beta'\), is a solution of \(\Xi^{\mathsf{sis}}\), which the extractor then outputs, so the claims of \(\Xi^{\mathsf{sum}}_{\mathsf{COM}}\), which hold modulo \(q\), are those of \(\Xi_3\) for \(\vectt(\mat{Y})\), as in the proof of \cref{thm:tour-correct}.
  Both have error \(0\) and overhead \(1\).
  \qed
\end{proof}

The proofs of \cref{thm:tour-ks} and of its lemmas use the norm bounds only symbolically. So \cref{thm:tour-ks} also holds towards \(\Xi^{\mathsf{sum}}_{\mathsf{COM}}\) with separate bounds \(\beta'_{\mathsf{w}}\), \(\beta'_{\mathsf{y}}\) and \(\beta'_{\mathsf{x}}\) on \(\mat{W}\), \(\mat{Y}\) and \(\aux\), the relation into which \RoKoko's \(\Pi_{\mathsf{lin}}\) extracts~\cite[Lem.~11]{KLNOT26}, with \(\beta' \coloneqq \min(\beta'_{\mathsf{w}}, \beta'_{\mathsf{y}})\), with \(\beta'_{\mathsf{x}}\) in place of \(\beta_{\aux}\) in \(\Xi_1\)--\(\Xi_3\), and with \(\Xi^{\mathsf{sis}}\) containing \(\mathrm{par}_{\mathsf{break}}[\mathrm{par}_{\mathsf{com}}, 2^h m_{\mathsf{tr}}, \beta'_{\mathsf{y}}, \beta'_{\mathsf{x}}]\) and \((n_0, m_{\mathsf{w}}, \beta'_{\mathsf{w}} + \beta'_{\mathsf{y}})\).

\begin{proof}[Proof of \cref{cor:tour-sound}]
  We show that \(\TFHE\) for \(\cF\) is \(\Xi^{\vee}[\cF]\)-correct with correctness error \(\epsilon_{\mathsf{sis}}\) (\cref{def:FHE-correctness}), so that \cref{thm:vfhe-soundness} gives the claim.
  As \(\boldsymbol{\beta}^+\) exceeds the bounds of \(\Xi_{\TFHE}[\cF]\), every tuple of \(\Xi_{\TFHE}[\cF]\) is one of \(\Xi^{\vee}[\cF]\) for every commitment key, so the first two conditions follow as in the proof of \cref{thm:tfhe-xi-correct}.
  For the third, a winning output of an adversary running in time at most \(t\) has a witness of \(\Xi^+_{\TFHE}[\cF]\) or of \(\Xi^{\mathsf{sis}}\).
  The first is impossible by \cref{thm:tfhe-xi-correct} for the bounds \(\boldsymbol{\beta}^+\), as \(\cF \subseteq \mathsf{ValidProg}_{\TFHE}[\boldsymbol{\beta}^+]\), and the second happens with probability at most \(\epsilon_{\mathsf{sis}}(\secpar, t)\).
  \qed
\end{proof}

\section{Application: Confidential Token Transfers}\label{sec:transfer}
A functional bootstrapping in schemes such as TFHE only evaluates small lookup tables representing univariate functions. Most applications thus require circuits that compose multiple functional bootstrappings to enable multi-digit and multi-variate functional evaluation~\cite{RSA:CarIzaMol19,TCHES:GuiBorAra21,AC:CLOT21,JC:BBBCLO23,TCHES:MHWZW24,EPRINT:CleBouSir24}.

\subsection{Composing Functional Bootstrappings}\label{sec:transfer-chain}
For our application, we consider the chain-based functional bootstrapping combination from~\cite{TCHES:GuiBorAra21}. Let $f(x_0, x_1, \dots)$ be a multi-variate function and $x_i = \sum_{j=0}^{d-1} B^j x_{i,j}$ be the digit decomposition of its inputs in base $B$. The chain approach decomposes $f$ into a sequence $(f_i, L_i)_{i=0,\dots, d-1}$ of small functions and linear combinations, respectively, which is iteratively evaluated as $y_i \coloneqq f_i\bigl(L_i(x_{0,i}, x_{1,i}, \dots, y_{i-1})\bigr)$, for $i = 0, \dots, d-1$, starting from $y_{-1} \coloneqq 0$~\cite[Sec.~3.2]{TCHES:GuiBorAra21}. This only applies to limited classes of functions, but can be naturally combined with other methods~\cite{TCHES:GuiBorAra21,EPRINT:CleBouSir24,AC:CLOT21,JC:BBBCLO23}. We set up TFHE with a plaintext space $p = 2B$, and encrypt each digit of each variable in its own MLWE ciphertext. Our application mostly requires carry-propagation chains~\cite[Alg.~12]{TCHES:GuiBorAra21}, which we describe below.

Consider two integers $a, b \in [B^d]$, with digits $a_i$ and $b_i$, which are either added or subtracted digit by digit. For $\sigma \in \{1, -1\}$, the chain takes $t_i = L_i(a_i, b_i, y_{i-1}) \coloneqq a_i + \sigma (b_i + y_{i-1})$ and $y_i = f_i(t_i) \coloneqq [t_i \bmod p \geq B]$, so that $y_i$ is the carry ($\sigma = 1$), or borrow ($\sigma = -1$), of digit $i$. For an addition or a subtraction, the $i$-th output digit is then $t_i - \sigma B y_i$, a linear combination of ciphertexts. Notice that $t_i$ takes all $p$ values, in $[0, 2B)$ for an addition and in $[-B, B)$ for a subtraction, so the bootstrapped function must be negacyclic~(\cref{sec:tfhe-scheme}), which $f_i$ is not, but $1 - 2f_i$ is. We therefore add half a unit to $t_i$ and bootstrap it with the constant test vector $\testv_\pm \coloneqq \round{\Delta/2} \sum_{j \in [\varphi]} \zeta^j$, whose output $(1 - 2y_i) \round{\Delta/2}$ is affine in $y_i$, using one bootstrapping per processed digit. \Cref{fig:transfer-ops} gives this chain as the program $\mathsf{Chain}_\sigma$, and from it builds addition, subtraction and comparison.

\begin{figure}[tp]
  \centering
  \small
  \begin{pcvstack}[boxed]
    \pcsetargs{codesize=\small{}}
    \procedure[mode=text]{$\mathsf{Chain}_\sigma((a_i, b_i)_{i \in [d']})$}{
      {\(j_\pm \gets (\mathtt{const}, \testv_\pm)\)} \\
      {\pcfor \(i \in [d']\) \pcdo} \\
      {\t \(t_i \gets (\mathtt{lin}, a_i + \sigma (b_i + y_{i-1}), 0)\)};\;
      {   \(h_i \gets (\mathtt{lin}, t_i, \round{\Delta/2})\)} \\
      {\t \(\tilde{y}_i \gets (\mathtt{bs}, h_i, j_\pm)\)};\;
      {   \(y_i \gets (\mathtt{lin}, -\tilde{y}_i, \round{\Delta/2})\)} \\
      {\t \(w_i \gets (\mathtt{lin}, t_i - \sigma B y_i, 0)\)} \\
      {\pcreturn \((w_i, y_i, \tilde{y}_i)_{i \in [d']}\)}
    }
    \pcvspace
    \procedure[mode=text]{$\mathsf{AddSub}_\sigma((a_i, b_i)_{i \in [d]})$}{
      {\((w_i, y_i, \cdot)_{i \in [d-1]} \gets \mathsf{Chain}_\sigma((a_i, b_i)_{i \in [d-1]})\)} \\
      {\(w_{d-1} \gets (\mathtt{lin}, a_{d-1} + \sigma (b_{d-1} + y_{d-2}), 0)\)};\;
      {\pcreturn \((w_i)_{i \in [d]}\)}
    }
    \pcvspace
    \procedure[mode=text]{$\mathsf{Compare}((a_i, b_i)_{i \in [d]})$}{
      {\((\cdot, \cdot, \tilde{y}_i)_{i \in [d]} \gets \mathsf{Chain}_{-1}((b_i, a_i)_{i \in [d]})\)};\;
      {\pcreturn \(\tilde{y}_{d-1}\)}
    }
    \pcvspace
    \procedure[mode=text]{$\mathsf{Repack}(o)$}{
      {\(o' \gets (\mathtt{ks}, o)\)};\;
      {\pcreturn \((\mathtt{pack}, (o', \textstyle\sum_{j \in [\varphi]} (\round{jp/\conductor} \bmod B) \cdot \zeta^j))\)}
    }
    \pcvspace
    \procedure[mode=text]{$\mathsf{Select}(o, (a_i)_{i \in [d]})$}{
      {\(j_{\vec{v}} \gets \mathsf{Repack}(o)\)};\;
      {\pcfor \(i \in [d]\) \pcdo}\,
      {   \(v_i \gets (\mathtt{bs}, a_i, j_{\vec{v}})\)} \\
      {\pcreturn \((v_i)_{i \in [d]}\)}
    }
    \pcvspace
    \procedure[mode=text]{$\Transfer((s_i, r_i, a_i)_{i \in [d]})$}{
      {\(o \gets (\mathtt{lin}, \mathsf{Compare}((a_i, s_i)_{i \in [d]}), \round{\Delta/2})\)} \\
      {\((v_i)_{i \in [d]} \gets \mathsf{Select}(o, (a_i)_{i \in [d]})\)} \\
      {\pcreturn \((\mathsf{AddSub}_{-1}((s_i, v_i)_{i \in [d]}), \mathsf{AddSub}_{1}((r_i, v_i)_{i \in [d]}), (v_i)_{i \in [d]}, o)\)}
    }
  \end{pcvstack}
  \caption{Programs on \(d\)-digit integers in base \(B = p/2\), with the instructions of \cref{tab:tfhe-instructions}: \(j \gets I\) appends \(I\) and names its output wire \(j\), and \(\mathtt{lin}\) is written by the weighted sum of wires it computes. For simplicity, we describe a naive version of \(\mathsf{Repack}\); our implementation uses an optimised version with the multi-value extract~\cite[Algorithm~7]{JCEN:GuiBorAra24}.}
  \label{fig:transfer-ops}
\end{figure}

\subsection{Confidential Transfer}\label{sec:transfer-program}
Consider two parties, a sender with balance $s$ who wants to transfer some amount $a$, and a receiver with balance $r$, all in $[B^d]$ and encrypted digit by digit. A confidential transfer computes $o \coloneqq [a \leq s]$, $v \coloneqq o \cdot a$, $s' \coloneqq s - v$ and $r' \coloneqq r + v$, where $s'$ and $r'$ are the new balances after the transfer. If the sender has enough balance ($o = 1$), the transfer succeeds, while an insufficient balance ($o = 0$) silently transfers $v = 0$. Since $o$ is encrypted, the evaluation cannot revert, and decrypting $v$ returns the amount that was actually transferred.

We homomorphically evaluate the transfer as described in~\cref{fig:transfer-ops}, using three chain evaluations (for add, sub, and compare) and a selection procedure. The latter, in particular, follows the tree-based method from~\cite[Sec.~3.1]{TCHES:GuiBorAra21} and requires a repacking procedure ($\mathsf{Repack}$), which reorganises messages within MLWE encryptions. Specifically, from the last bootstrapping of the comparison, $\mathsf{Repack}$ creates the lookup table of $x \mapsto o \cdot x$, which is all zeros if $o = 0$ and the identity on $[B]$ otherwise. Since our algorithm only requires a single repacking for any number of digits, \(\Transfer\) outputs its input, an encryption of \(o\), so that the verifier recomputes the repacking from the statement and uses it as a public test vector for the selection bootstrappings (\cref{sec:tour-steps}), without committing to it or proving it. The implementation's statement for \(\Transfer\) omits the outputs \(v_i\), which only add \(d\) ciphertexts to the verifier's wiring check, and contains the last bootstrapping output of the comparison instead of \(o\), which differs from it by a public constant. For $d\ge 2$, $\Transfer$ takes $4d - 2$ bootstrappings and one repacking, namely $d$ for the comparison, $d$ for the selection, and $d - 1$ each for the subtraction and the addition, which skip their last carry since $v \leq s$ and we assume that $r + v < B^d$. We note that this process does not refresh the encrypted balances, which will eventually need a refresh at linear cost.

\paragraph{ERC-7984.} For $d = 32$ digits in base $B = 4$ ($p = 8$), $\Transfer$ implements the confidential transfer of ERC-7984~\cite{ERC7984} on 64-bit balances, as in its current implementations~\cite{OZConfidential,ZamaWrapper}, and takes $126$ bootstrappings. ERC-7984 is a draft Ethereum standard for confidential fungible tokens, whose balances and amounts stay encrypted on chain. It only fixes the token interface, in which a transfer with an insufficient balance need not revert and returns the amount actually transferred, here $v$. With our proof, anyone can check that the new balances were obtained by evaluating $\Transfer$ without re-executing it, and the decryption committee can refuse to decrypt any ciphertext that is not the output of a verified transfer, which, together with proofs for the encryption of $a$ by the sender and an access policy for decryption, rules out minted tokens, the disclosure of other balances, and key-recovery attacks from crafted ciphertexts. Such proofs, and those for the threshold decryption, are generally much simpler than bootstrapping and can be proven with existing techniques (e.g.~\cite{EPRINT:Bottazzi24,EPRINT:Silde21,ACISP:GHMRS22}). In comparison, Zama's deployment~\cite{ZamaLitepaper} of ERC-7984 re-executes each evaluation on several coprocessors and accepts the majority result, and decrypts with an MPC among $13$ nodes that tolerates up to a third of them being malicious. Its integrity thus relies on an honest majority of evaluators and an honest supermajority of key holders, rather than on a publicly verifiable proof.

\section{Evaluation}\label{sec:evaluation}

We implemented \ourwork in Rust. The implementation covers key generation, the evaluation of a program, which records its trace, the prover and the verifier. It builds on the implementation of \RoKoko~\cite{KLNOT26,RoKokoImpl}, which provides the argument system, but also the sumcheck protocol and the arithmetic of cyclotomic rings (through the \texttt{incomplete-rexl} library~\cite{RoKokoImpl}). We evaluate \ourwork on two families of programs and compare it with \HasteBoots~\cite{EPRINT:LLZHXT25}.

\paragraph{Benchmark programs.}
The benchmarks cover two families of \TFHE programs (\cref{def:tfhe-programs}).
\begin{itemize}
  \item \emph{Repeated bootstrapping} applies $T = 32, 64, 128$ bootstrappings to one ciphertext, each with the test vector of the identity, so that the output of each bootstrapping is the input of the next. 
  \item \emph{Confidential transfers} run the $\Transfer$ program of \cref{sec:transfer-program} on $d = 8, 16, 32$ digits, i.e.\ on $16$-, $32$- and $64$-bit balances. Padded to $4d$ bootstrappings, they match the sizes of the first family, with linear instructions and a packing step in addition.
\end{itemize}

\paragraph{Parameters and experimental setup.}
\Cref{tab:params} presents the parameters used in our instantiation. The \TFHE parameters target $\secpar = 128$ bits of security, as estimated with the lattice estimator~\cite{EPRINT:AlbPlaSco15}, and a failure probability of $2^{-64}$ per bootstrapping for an honest execution. The \RoKoko parameters target 128 bits of security and a knowledge error below \(2^{-128}\). In the updated implementation the degree-128 ring splits into 32 factors of degree 4, so \(q^{-4}\approx 2^{-200}\). This estimate concerns one term in the error analysis of~\cite{KLNOT26}. The overall target relies on the challenge-distribution heuristic discussed in \cref{sec:tour-formal}.
We run the experiments (involving our system) on an Intel Core i7-11850H at 2.50~GHz with 64~GiB of memory. All measurements for our protocol run on a single thread.

\begin{remark}[Correctness under average-case noise analysis]\label{rem:avg-case-noise}
  \Cref{sec:tfhe-relation} defines and proves correctness based on worst-case noise analysis (\cref{def:tfhe-valid,thm:tfhe-xi-correct}), which guarantees correctness up to the soundness error. In practice, however, previous FHE literature relies on average-case noise analysis for practical parameter selection, which only provides heuristic guarantees under assumptions such as noise sub-Gaussianity and statistical independence~\cite[Assumption~3.11]{JC:CGGI20}. It also commonly targets a non-negligible probability of failure~\cite{EC:BJSW25}, relying on the fact that the decryptor can bound the number of allowed decryptions. Considering this, for a fair comparison, we follow previous literature~\cite{CCS:ThiWal25,EPRINT:LLZHXT25} and select parameters for a probability of failure of at most $2^{-64}$ per bootstrapping for an honest execution. Under the same analysis~\cite{Artifacts} and plaintext modulus $p = 8$, the parameters of~\cite{CCS:ThiWal25} and \HasteBoots fail with probabilities of about $2^{-53}$ and $2^{-28}$, respectively. Instantiating our framework without heuristics is possible for any probability of failure, but it relies on provable noise analysis (beyond the trivial worst case), which is a relatively recent research direction~\cite{EPRINT:NCHP26} and outside the scope of this work. \Cref{app:avg-case-noise} extends this discussion.
\end{remark}

\begin{table}[tp]
  \centering
  \small
  \setlength{\tabcolsep}{6pt}
  \caption{Parameters for \TFHE and \RoKoko, for \(\secpar = 128\).}
  \label{tab:params}
  \begin{NiceTabular}{@{}llr@{}}
    \toprule
    Conductor, ring degree & \(\conductor, \varphi\) & \(512, 256\) \\
    Modulus & \(q\) & \(2^{50} - 447\) \\
    Plaintext space & \(\ZZ_p\) & \(p = 8\) \\
    MLWE rank & \(k\) & \(8\) \\
    MLWE key & \(\vec{z}\)  & binary, weight \(1024\) \\
    LWE dimension, ring rank & \(n, k_s\) & \(800, 4\) \\
    LWE key & \(\vec{s}\)  & binary, weight \(124\) \\
    Noise of \(\bk\), \(\pck\), encryption & \(\sigma\) & \(\sqrt{2}\) \\
    Noise of \(\ksk\) & \(\sigma_\ks\) & \(2^{33}\) \\
    Bootstrapping gadget & \(\vec{B}_\bs, B_{\rho,\bs}\) & \((2^{29}),\ 2^{21}\) \\
    Key-switching gadget & \(\vec{B}_\ks, B_{\rho,\ks}\) & \(((2^{3})^{4}, (2^{2})^{4}),\ 2^{30}\) \\
    Packing gadget & \(\vec{B}_\pks, B_{\rho,\pks}\) & \(((2^{4})^{5}),\ 2^{30}\) \\
    \multicolumn{2}{@{}l}{Failure per honest bootstrapping (estimate~\cite{Artifacts})} & \(2^{-68.9}\) \\
    \midrule
    Argument ring degree & \(\varphi/2^h\) & \(128\) \\
    Knowledge error target & & \(< 2^{-128}\) \\
    \bottomrule
  \end{NiceTabular}
\end{table}

\begin{table}[tp]
  \centering
  \small
  \setlength{\tabcolsep}{6pt}
  \caption{Repeated bootstrapping and \(\Transfer\) on \(d\) digits, padded to \(4d\) bootstrappings.}
  \label{tab:bench-rounds}\label{tab:bench-transfer}
  \begin{NiceTabular}{@{}lrrrrrr@{}}
    \toprule
    & \multicolumn{3}{c}{Repeated} & \multicolumn{3}{c}{\(\Transfer\)} \\
    \cmidrule(lr){2-4} \cmidrule(l){5-7}
    Digits \(d\) & & & & 8 & 16 & 32 \\
    Bootstrappings & 32 & 64 & 128 & 32 & 64 & 128 \\
    \midrule
    Prover (s) & 8.83 & 16.43 & 32.64 & 8.82 & 16.46 & 32.43 \\
    Commitment (s) & 0.89 & 1.77 & 3.30 & 0.89 & 1.77 & 3.30 \\
    Verifier (ms) & 28.0 & 30.2 & 33.5 & 47.0 & 50.9 & 54.8 \\
    Proof (KiB) & 132.4 & 132.8 & 136.8 & 132.5 & 132.8 & 136.9 \\
    \addlinespace[2pt]
    \Hline[tikz=dashed]
    \addlinespace[2pt]
    Plaintext Eval.\ (s) & 0.55 & 1.10 & 2.21 & 0.54 & 1.10 & 2.21 \\
    \bottomrule
  \end{NiceTabular}
\end{table}

\begin{table}[tp]
  \centering
  \setlength{\tabcolsep}{4pt}
  \caption{\HasteBoots~\cite{EPRINT:LLZHXT25}, bootstrapping over BabyBear.}
  \label{tab:bench-hasteboots}
  \adjustbox{max width=\linewidth}{%
  \begin{NiceTabular}{@{}lrrrrr@{}}
    \toprule
    Bootstrappings & 1 & 2 & 4 & 8 & 16 \\
    \midrule
    \multicolumn{6}{@{}l}{\emph{\Brakedown PCS, Intel Core i7-11850H, 1 \(|\) 16 threads}} \\
    Prover (s) & 25.0 \(|\) 6.9 & 49.1 \(|\) 12.3 & 97.0 \(|\) 22.9 & 195.8 \(|\) 47.5 & 402.8 \(|\) 102.7 \\
    Verifier (ms) & 646 \(|\) 341 & 841 \(|\) 504 & 987 \(|\) 638 & 1333 \(|\) 911 & 1703 \(|\) 1205 \\
    Proof (MB) & 135.5 & 169.9 & 196.9 & 250.3 & 293.3 \\
    \midrule
    \multicolumn{6}{@{}l}{\emph{\Brakedown PCS, Apple M5 Pro, 1 \(|\) 18 threads}} \\
    Prover (s) & 8.6 \(|\) 2.2 & 16.7 \(|\) 3.5 & 33.3 \(|\) 6.7 & 67.7 \(|\) 13.3 & 139.9 \(|\) 26.5 \\
    Verifier (ms) & 299 \(|\) 147 & 387 \(|\) 211 & 457 \(|\) 281 & 610 \(|\) 412 & 736 \(|\) 517 \\
    Proof (MB) & 135.5 & 169.9 & 196.9 & 250.3 & 293.3 \\
    \midrule
    \multicolumn{6}{@{}l}{\emph{\Dory PCS, Apple M4 Pro, 14 threads, from~\cite{EPRINT:LLZHXT25}}} \\
    Prover (s) & 5.17 & 8.94 & 15.47 & 29.06 & 60.90 \\
    Verifier (ms) & 109 & 118 & 118 & 126 & 126 \\
    Proof (MB) & 0.24 & 0.24 & 0.25 & 0.27 & 0.28 \\
    \bottomrule
  \end{NiceTabular}}
\end{table}

\subsection{Results and Comparison}

\ourwork proves a bootstrapping in about 0.25~s, amortised over the bootstrappings of a program. The amortised cost decreases slightly over the measured range. From 32 to 128 dependent bootstrappings, the prover time grows from 8.8 to 32.6~s, while the proof grows only from 132.4 to 136.8~KiB. The verification time remains almost constant and grows from 28 to 34~ms (\cref{tab:bench-rounds}). Proving takes about 15 to 16 times as long as our unoptimised evaluation.

The confidential transfers give similar numbers. The verifier takes about 20~ms more, due to a less regular wiring, other test vectors and the packing step, whose key switch the verifier computes itself (\cref{sec:tour-steps}). For 64-bit balances, the prover takes 32.4~s, the proof has 136.9~KiB and the verifier takes 55~ms (\cref{tab:bench-transfer}).

We compare \ourwork with \HasteBoots~\cite{EPRINT:LLZHXT25}, instantiated with the polynomial commitments \Brakedown~\cite{C:GLSTW23} and \Dory~\cite{TCC:Lee21}. \HasteBoots proves batches of \TFHE bootstrappings and itself improves on the prover of~\cite{CCS:ThiWal25} by more than two orders of magnitude. The implementation of \HasteBoots targets Apple silicon. We therefore ran it on our Intel machine and on a MacBook Pro with an Apple M5 Pro, each with one thread and with all threads (\cref{tab:bench-hasteboots}), for a fair comparison. Beyond 16 bootstrappings, it runs out of memory on our machines. For its variant with the \Dory commitment, we use the numbers reported in~\cite{EPRINT:LLZHXT25}, measured on an Apple M4 Pro with 14 threads as the open-source implementation supports only \Brakedown commitment.

\ourwork has a faster prover, a faster verifier and smaller proofs than every configuration of \HasteBoots. On the same Intel machine with one thread, \HasteBoots takes about 25~s per bootstrapping, a hundred times more than \ourwork. With all 16 threads given to \HasteBoots, it still takes 5.7 to 6.9~s per bootstrapping. Its fastest configuration, the M5 Pro with 18 threads, takes 1.7~s per bootstrapping, almost seven times the time of (still single-core) \ourwork. The verifier of \HasteBoots takes between 109 and 1703~ms, against at most 55~ms for \ourwork on eight times as many bootstrappings. Its proofs have 0.24 to 0.28~MB with pairing-based \Dory, about twice ours, and 135.5 to 293.3~MB with \Brakedown.

\makeacks{%
  Benjamin Ben\v{c}ina was supported by the Future Makers Program project SPICED of the Technology Industries of Finland Centennial Foundation.
  Russell W.~F.~Lai and Micha{\l} Osadnik were supported by the same project and by the Research Council of Finland grant 358951.
  Antonio Guimar{\~a}es was supported by grants JDC2024-055789-I and CEX2024-001471-M funded by MICIU/AEI/10.13039/501100011033 and ESF+.
  The authors used OpenAI's GPT and Anthropic's Claude models for assistance with editing the text and with programming.
  The authors reviewed all such output and take full responsibility for the content of this work.%
}

\clearpage
\bibliography{refs,preprint-refs}

\newcommand{\etalchar}[1]{$^{#1}$}
\begin{thebibliography}{MHW{\etalchar{+}}24}

\bibitem[ABC{\etalchar{+}}25]{EPRINT:ABCMRT25}
Daniel Aronoff, Adithya Bhat, Panagiotis Chatzigiannis, Mohsen Minaei,
  Srinivasan Raghuraman, Robert~M. Townsend, and Nicolas Xuan-Yi Zhang.
\newblock {SoK}: Fully-homomorphic encryption in smart contracts.
\newblock Cryptology ePrint Archive, Report 2025/527, 2025.
\newblock URL: \url{https://eprint.iacr.org/2025/527}.

\bibitem[ABMP24]{EPRINT:ABMP24}
Andreea Alexandru, Ahmad~Al Badawi, Daniele Micciancio, and Yuriy Polyakov.
\newblock Application-aware approximate homomorphic encryption: Configuring
  {FHE} for practical use.
\newblock Cryptology {ePrint} Archive, Report 2024/203, 2024.
\newblock URL: \url{https://eprint.iacr.org/2024/203}.

\bibitem[ABPS24]{CiC:ABPS24a}
Shahla Atapoor, Karim Baghery, Hilder V.~L. Pereira, and Jannik Spiessens.
\newblock Verifiable {FHE} via lattice-based {SNARKs}.
\newblock {\em {CiC}}, 1(1):24, 2024.
\newblock \href {https://doi.org/10.62056/a6ksdkp10}
  {\path{doi:10.62056/a6ksdkp10}}.

\bibitem[ACGS24]{AC:ACGS24}
Diego~F. Aranha, Anamaria Costache, Antonio Guimar{\~a}es, and Eduardo
  {Soria-Vazquez}.
\newblock {HELIOPOLIS}: Verifiable computation over homomorphically encrypted
  data from interactive oracle proofs is practical.
\newblock In Kai-Min Chung and Yu~Sasaki, editors, {\em ASIACRYPT~2024,
  Part~V}, volume 15488 of {\em {LNCS}}, pages 302--334. Springer, Singapore,
  December 2024.
\newblock \href {https://doi.org/10.1007/978-981-96-0935-2_10}
  {\path{doi:10.1007/978-981-96-0935-2_10}}.

\bibitem[AFK22]{TCC:AttFehKlo22}
Thomas Attema, Serge Fehr, and Michael Kloo{\ss}.
\newblock {Fiat}-{Shamir} transformation of multi-round interactive proofs.
\newblock In Eike Kiltz and Vinod Vaikuntanathan, editors, {\em TCC~2022,
  Part~I}, volume 13747 of {\em {LNCS}}, pages 113--142. Springer, Cham,
  November 2022.
\newblock \href {https://doi.org/10.1007/978-3-031-22318-1_5}
  {\path{doi:10.1007/978-3-031-22318-1_5}}.

\bibitem[APS15]{EPRINT:AlbPlaSco15}
Martin~R. Albrecht, Rachel Player, and Sam Scott.
\newblock On the concrete hardness of learning with errors.
\newblock Cryptology ePrint Archive, Report 2015/046, 2015.
\newblock URL: \url{https://eprint.iacr.org/2015/046}.

\bibitem[Art]{Artifacts}
\url{\artifacturl}.

\bibitem[BBB{\etalchar{+}}23]{JC:BBBCLO23}
Loris Bergerat, Anas Boudi, Quentin Bourgerie, Ilaria Chillotti, Damien Ligier,
  Jean-Baptiste Orfila, and Samuel Tap.
\newblock Parameter optimization and larger precision for ({T}){FHE}.
\newblock {\em Journal of Cryptology}, 36(3):28, July 2023.
\newblock \href {https://doi.org/10.1007/s00145-023-09463-5}
  {\path{doi:10.1007/s00145-023-09463-5}}.

\bibitem[BBL{\etalchar{+}}26a]{EPRINT:BBLMOS26}
Beatrice Biasioli, Madalina Bolboceanu, Vadim Lyubashevsky, Antonio
  Merino-Gallardo, Micha{\l} Osadnik, Gregor Seiler, and Patrick Steuer.
\newblock A toolkit for succinct lattice-based zero knowledge proofs.
\newblock Cryptology {ePrint} Archive, Paper 2026/1289, 2026.
\newblock URL: \url{https://eprint.iacr.org/2026/1289}.

\bibitem[BBL{\etalchar{+}}26b]{EPRINT:BBLMS26}
Madalina Bolboceanu, Jonathan Bootle, Vadim Lyubashevsky, Antonio
  Merino-Gallardo, and Gregor Seiler.
\newblock {Orthus}: Practical sublinear batch-verification of lattice relations
  from standard assumptions.
\newblock Cryptology {ePrint} Archive, Paper 2026/398, 2026.
\newblock URL: \url{https://eprint.iacr.org/2026/398}.

\bibitem[BCCT12]{ITCS:BCCT12}
Nir Bitansky, Ran Canetti, Alessandro Chiesa, and Eran Tromer.
\newblock From extractable collision resistance to succinct non-interactive
  arguments of knowledge, and back again.
\newblock In Shafi Goldwasser, editor, {\em ITCS 2012}, pages 326--349. {ACM},
  January 2012.
\newblock \href {https://doi.org/10.1145/2090236.2090263}
  {\path{doi:10.1145/2090236.2090263}}.

\bibitem[BCFK21]{PKC:BCFK21}
Alexandre Bois, Ignacio Cascudo, Dario Fiore, and Dongwoo Kim.
\newblock Flexible and efficient verifiable computation on encrypted data.
\newblock In Juan Garay, editor, {\em PKC~2021, Part~II}, volume 12711 of {\em
  {LNCS}}, pages 528--558. Springer, Cham, May 2021.
\newblock \href {https://doi.org/10.1007/978-3-030-75248-4_19}
  {\path{doi:10.1007/978-3-030-75248-4_19}}.

\bibitem[BCKL26]{EPRINT:BCKL26}
Song Bian, Hyeongmin Choe, Jiseung Kim, and Changmin Lee.
\newblock Reaction attack on {CKKS} deployments with asymptotically optimal
  query complexity.
\newblock Cryptology {ePrint} Archive, Paper 2026/2490, 2026.
\newblock URL: \url{https://eprint.iacr.org/2026/2490}.

\bibitem[BGV12]{ITCS:BraGenVai12}
Zvika Brakerski, Craig Gentry, and Vinod Vaikuntanathan.
\newblock ({L}eveled) fully homomorphic encryption without bootstrapping.
\newblock In Shafi Goldwasser, editor, {\em ITCS 2012}, pages 309--325. {ACM},
  January 2012.
\newblock \href {https://doi.org/10.1145/2090236.2090262}
  {\path{doi:10.1145/2090236.2090262}}.

\bibitem[BJSW25]{EC:BJSW25}
Olivier Bernard, Marc Joye, Nigel~P. Smart, and Michael Walter.
\newblock Drifting towards better error probabilities in fully homomorphic
  encryption schemes.
\newblock In Serge Fehr and Pierre-Alain Fouque, editors, {\em EUROCRYPT~2025,
  Part~VIII}, volume 15608 of {\em {LNCS}}, pages 181--211. Springer, Cham, May
  2025.
\newblock \href {https://doi.org/10.1007/978-3-031-91101-9_7}
  {\path{doi:10.1007/978-3-031-91101-9_7}}.

\bibitem[Bot24]{EPRINT:Bottazzi24}
Enrico Bottazzi.
\newblock Greco: Fast zero-knowledge proofs for valid {FHE} {RLWE} ciphertexts
  formation.
\newblock Cryptology {ePrint} Archive, Report 2024/594, 2024.
\newblock URL: \url{https://eprint.iacr.org/2024/594}.

\bibitem[BS23]{C:BeuSei23}
Ward Beullens and Gregor Seiler.
\newblock {LaBRADOR}: Compact proofs for {R1CS} from module-{SIS}.
\newblock In Helena Handschuh and Anna Lysyanskaya, editors, {\em CRYPTO~2023,
  Part~V}, volume 14085 of {\em {LNCS}}, pages 518--548. Springer, Cham, August
  2023.
\newblock \href {https://doi.org/10.1007/978-3-031-38554-4_17}
  {\path{doi:10.1007/978-3-031-38554-4_17}}.

\bibitem[CBS24]{EPRINT:CleBouSir24}
Pierre-Emmanuel Clet, Aymen Boudguiga, and Renaud Sirdey.
\newblock Chocobo: Creating homomorphic circuit operating with functional
  bootstrapping in basis {B}.
\newblock Cryptology {ePrint} Archive, Report 2024/673, 2024.
\newblock URL: \url{https://eprint.iacr.org/2024/673}.

\bibitem[CCC{\etalchar{+}}25]{C:CCCFGS25}
Ignacio Cascudo, Anamaria Costache, Daniele Cozzo, Dario Fiore, Antonio
  Guimar{\~a}es, and Eduardo {Soria-Vazquez}.
\newblock Verifiable computation for approximate homomorphic encryption
  schemes.
\newblock In Yael~Tauman Kalai and Seny~F. Kamara, editors, {\em CRYPTO~2025,
  Part~VII}, volume 16006 of {\em {LNCS}}, pages 643--677. Springer, Cham,
  August 2025.
\newblock \href {https://doi.org/10.1007/978-3-032-01907-3_21}
  {\path{doi:10.1007/978-3-032-01907-3_21}}.

\bibitem[CCC{\etalchar{+}}26]{AC:CCCFGS26}
Ignacio Cascudo, Anamaria Costache, Daniele Cozzo, Dario Fiore, Antonio
  Guimar{\~a}es, and Eduardo Soria-Vazquez.
\newblock {Batch, Pack, and Prove}: More efficient verifiable computation for
  {CKKS}.
\newblock In {\em Advances in Cryptology -- {ASIACRYPT} 2026}. Springer, 2026.

\bibitem[CCP{\etalchar{+}}24]{CCS:CCPSS24}
Jung~Hee Cheon, Hyeongmin Choe, Alain Passel{\`e}gue, Damien Stehl{\'e}, and
  Elias Suvanto.
\newblock Attacks against the {IND}-{CPA}{$^{\text{D}}$} security of exact
  {FHE} schemes.
\newblock In Bo~Luo, Xiaojing Liao, Jun Xu, Engin Kirda, and David Lie,
  editors, {\em ACM CCS 2024}, pages 2505--2519. {ACM} Press, October 2024.
\newblock \href {https://doi.org/10.1145/3658644.3690341}
  {\path{doi:10.1145/3658644.3690341}}.

\bibitem[CGGI20]{JC:CGGI20}
Ilaria Chillotti, Nicolas Gama, Mariya Georgieva, and Malika Izabach{\`e}ne.
\newblock {TFHE}: Fast fully homomorphic encryption over the torus.
\newblock {\em Journal of Cryptology}, 33(1):34--91, January 2020.
\newblock \href {https://doi.org/10.1007/s00145-019-09319-x}
  {\path{doi:10.1007/s00145-019-09319-x}}.

\bibitem[CGL{\etalchar{+}}26]{CGLOW26}
Valerio Cini, Antonio Guimar{\~a}es, Russell W.~F. Lai, Micha{\l} Osadnik, and
  Ivy K.~Y. Woo.
\newblock {Tulva}: Practical asynchronous threshold {FHE}.
\newblock Cryptology {ePrint} Archive, Paper 2026/2485, 2026.
\newblock To appear at IEEE S\&P 2027.
\newblock URL: \url{https://eprint.iacr.org/2026/2485}.

\bibitem[CIM19]{RSA:CarIzaMol19}
Sergiu Carpov, Malika Izabach{\`e}ne, and Victor Mollimard.
\newblock New techniques for multi-value input homomorphic evaluation and
  applications.
\newblock In Mitsuru Matsui, editor, {\em CT-RSA~2019}, volume 11405 of {\em
  {LNCS}}, pages 106--126. Springer, Cham, March 2019.
\newblock \href {https://doi.org/10.1007/978-3-030-12612-4_6}
  {\path{doi:10.1007/978-3-030-12612-4_6}}.

\bibitem[CJ25]{AC:CheJan25}
Jung~Hee Cheon and Daehyun Jang.
\newblock Cryptanalysis on lightweight verifiable homomorphic encryption.
\newblock In Goichiro Hanaoka and Bo-Yin Yang, editors, {\em ASIACRYPT~2025,
  Part~VII}, volume 16251 of {\em {LNCS}}, pages 366--397. Springer, Singapore,
  December 2025.
\newblock \href {https://doi.org/10.1007/978-981-95-5122-4_12}
  {\path{doi:10.1007/978-981-95-5122-4_12}}.

\bibitem[CKKS17]{AC:CKKS17}
Jung~Hee Cheon, Andrey Kim, Miran Kim, and Yong~Soo Song.
\newblock Homomorphic encryption for arithmetic of approximate numbers.
\newblock In Tsuyoshi Takagi and Thomas Peyrin, editors, {\em ASIACRYPT~2017,
  Part~I}, volume 10624 of {\em {LNCS}}, pages 409--437. Springer, Cham,
  December 2017.
\newblock \href {https://doi.org/10.1007/978-3-319-70694-8_15}
  {\path{doi:10.1007/978-3-319-70694-8_15}}.

\bibitem[CKP{\etalchar{+}}24]{CCS:CKPTH24}
Sylvain Chatel, Christian Knabenhans, Apostolos Pyrgelis, Carmela Troncoso, and
  Jean-Pierre Hubaux.
\newblock {VERITAS}: Plaintext encoders for practical verifiable homomorphic
  encryption.
\newblock In Bo~Luo, Xiaojing Liao, Jun Xu, Engin Kirda, and David Lie,
  editors, {\em ACM CCS 2024}, pages 2520--2534. {ACM} Press, October 2024.
\newblock \href {https://doi.org/10.1145/3658644.3670282}
  {\path{doi:10.1145/3658644.3670282}}.

\bibitem[CLOT21]{AC:CLOT21}
Ilaria Chillotti, Damien Ligier, Jean-Baptiste Orfila, and Samuel Tap.
\newblock Improved programmable bootstrapping with larger precision and
  efficient arithmetic circuits for {TFHE}.
\newblock In Mehdi Tibouchi and Huaxiong Wang, editors, {\em ASIACRYPT~2021,
  Part~III}, volume 13092 of {\em {LNCS}}, pages 670--699. Springer, Cham,
  December 2021.
\newblock \href {https://doi.org/10.1007/978-3-030-92078-4_23}
  {\path{doi:10.1007/978-3-030-92078-4_23}}.

\bibitem[CMS{\etalchar{+}}23]{CCS:CMSPTH23}
Sylvain Chatel, Christian Mouchet, Ali~Utkan Sahin, Apostolos Pyrgelis, Carmela
  Troncoso, and Jean-Pierre Hubaux.
\newblock {PELTA} - shielding multiparty-{FHE} against malicious adversaries.
\newblock In Weizhi Meng, Christian~Damsgaard Jensen, Cas Cremers, and Engin
  Kirda, editors, {\em ACM CCS 2023}, pages 711--725. {ACM} Press, November
  2023.
\newblock \href {https://doi.org/10.1145/3576915.3623139}
  {\path{doi:10.1145/3576915.3623139}}.

\bibitem[DGJ{\etalchar{+}}19]{PKC:DGJNVV19}
Jan-Pieter D'Anvers, Qian Guo, Thomas Johansson, Alexander Nilsson, Frederik
  Vercauteren, and Ingrid Verbauwhede.
\newblock Decryption failure attacks on {IND}-{CCA} secure lattice-based
  schemes.
\newblock In Dongdai Lin and Kazue Sako, editors, {\em PKC~2019, Part~II},
  volume 11443 of {\em {LNCS}}, pages 565--598. Springer, Cham, April 2019.
\newblock \href {https://doi.org/10.1007/978-3-030-17259-6_19}
  {\path{doi:10.1007/978-3-030-17259-6_19}}.

\bibitem[DM15]{EC:DucMic15}
L{\'e}o Ducas and Daniele Micciancio.
\newblock {FHEW}: Bootstrapping homomorphic encryption in less than a second.
\newblock In Elisabeth Oswald and Marc Fischlin, editors, {\em EUROCRYPT~2015,
  Part~I}, volume 9056 of {\em {LNCS}}, pages 617--640. Springer, Berlin,
  Heidelberg, April 2015.
\newblock \href {https://doi.org/10.1007/978-3-662-46800-5_24}
  {\path{doi:10.1007/978-3-662-46800-5_24}}.

\bibitem[DT26]{EPRINT:DeoThi26}
Amit Deo and Louis~Tremblay Thibault.
\newblock Verifiable bootstrapping from lattice-based folding.
\newblock Cryptology {ePrint} Archive, Paper 2026/1127, 2026.
\newblock URL: \url{https://eprint.iacr.org/2026/1127}.

\bibitem[ELR{\etalchar{+}}26]{EPRINT:ELRSW26}
Daniel Escudero, Florian Lugstein, Christian Rechberger, Verena Schr{\"o}ppel,
  and Roman Walch.
\newblock Merces: Confidential token transfers via {MPC} and {CoSNARKs}.
\newblock Cryptology {ePrint} Archive, Paper 2026/850, 2026.
\newblock URL: \url{https://eprint.iacr.org/2026/850}.

\bibitem[FGP14]{CCS:FioGenPas14}
Dario Fiore, Rosario Gennaro, and Valerio Pastro.
\newblock Efficiently verifiable computation on encrypted data.
\newblock In Gail-Joon Ahn, Moti Yung, and Ninghui Li, editors, {\em ACM CCS
  2014}, pages 844--855. {ACM} Press, November 2014.
\newblock \href {https://doi.org/10.1145/2660267.2660366}
  {\path{doi:10.1145/2660267.2660366}}.

\bibitem[FNP20]{PKC:FioNitPoi20}
Dario Fiore, Anca Nitulescu, and David Pointcheval.
\newblock Boosting verifiable computation on encrypted data.
\newblock In Aggelos Kiayias, Markulf Kohlweiss, Petros Wallden, and Vassilis
  Zikas, editors, {\em PKC~2020, Part~II}, volume 12111 of {\em {LNCS}}, pages
  124--154. Springer, Cham, May 2020.
\newblock \href {https://doi.org/10.1007/978-3-030-45388-6_5}
  {\path{doi:10.1007/978-3-030-45388-6_5}}.

\bibitem[FV12]{EPRINT:FanVer12}
Junfeng Fan and Frederik Vercauteren.
\newblock Somewhat practical fully homomorphic encryption.
\newblock Cryptology ePrint Archive, Report 2012/144, 2012.
\newblock URL: \url{https://eprint.iacr.org/2012/144}.

\bibitem[GBA21]{TCHES:GuiBorAra21}
Antonio Guimar{\~a}es, Edson Borin, and Diego~F. Aranha.
\newblock Revisiting the functional bootstrap in {TFHE}.
\newblock {\em {IACR} {TCHES}}, 2021(2):229--253, 2021.
\newblock URL: \url{https://tches.iacr.org/index.php/TCHES/article/view/8793},
  \href {https://doi.org/10.46586/tches.v2021.i2.229-253}
  {\path{doi:10.46586/tches.v2021.i2.229-253}}.

\bibitem[GBA24]{JCEN:GuiBorAra24}
Antonio Guimar{\~a}es, Edson Borin, and Diego~F. Aranha.
\newblock {MOSFHET}: Optimized software for {FHE} over the torus.
\newblock {\em Journal of Cryptographic Engineering}, 14(3):577--593, 2024.
\newblock \href {https://doi.org/10.1007/s13389-024-00359-z}
  {\path{doi:10.1007/s13389-024-00359-z}}.

\bibitem[GBK{\etalchar{+}}25]{CiC:GBKSV25}
Mariana Gama, Emad~Heydari Beni, Jiayi Kang, Jannik Spiessens, and Frederik
  Vercauteren.
\newblock Blind {zkSNARKs}: for private proof delegation and verifiable
  computation over encrypted data.
\newblock {\em {CiC}}, 2(3):10, 2025.
\newblock \href {https://doi.org/10.62056/akgyl8n4e}
  {\path{doi:10.62056/akgyl8n4e}}.

\bibitem[Gen09]{STOC:Gentry09}
Craig Gentry.
\newblock Fully homomorphic encryption using ideal lattices.
\newblock In Michael Mitzenmacher, editor, {\em 41st ACM STOC}, pages 169--178.
  {ACM} Press, May~/~June 2009.
\newblock \href {https://doi.org/10.1145/1536414.1536440}
  {\path{doi:10.1145/1536414.1536440}}.

\bibitem[GGC{\etalchar{+}}25]{ERC7984}
Aryeh Greenberg, Ernesto Garc{\'i}a, Hadrien Croubois, Ghazi {Ben Amor},
  Clement Danjou, Joseph~Andre Turk, Silas Davis, and Nicolas Pasquier.
\newblock {ERC-7984}: Confidential fungible token.
\newblock Ethereum Request for Comments 7984 (draft), 2025.
\newblock URL: \url{https://eips.ethereum.org/EIPS/eip-7984}.

\bibitem[GGW24]{C:GarGoeWan24}
Sanjam Garg, Aarushi Goel, and Mingyuan Wang.
\newblock How to prove statements obliviously?
\newblock In Leonid Reyzin and Douglas Stebila, editors, {\em CRYPTO~2024,
  Part~X}, volume 14929 of {\em {LNCS}}, pages 449--487. Springer, Cham, August
  2024.
\newblock \href {https://doi.org/10.1007/978-3-031-68403-6_14}
  {\path{doi:10.1007/978-3-031-68403-6_14}}.

\bibitem[GHM{\etalchar{+}}22]{ACISP:GHMRS22}
Kristian Gj{\o}steen, Thomas Haines, Johannes M{\"u}ller, Peter~B. R{\o}nne,
  and Tjerand Silde.
\newblock Verifiable decryption in the head.
\newblock In Khoa Nguyen, Guomin Yang, Fuchun Guo, and Willy Susilo, editors,
  {\em ACISP 22}, volume 13494 of {\em {LNCS}}, pages 355--374. Springer, Cham,
  November 2022.
\newblock \href {https://doi.org/10.1007/978-3-031-22301-3_18}
  {\path{doi:10.1007/978-3-031-22301-3_18}}.

\bibitem[GLS{\etalchar{+}}23]{C:GLSTW23}
Alexander Golovnev, Jonathan Lee, Srinath T.~V. Setty, Justin Thaler, and
  Riad~S. Wahby.
\newblock Brakedown: Linear-time and field-agnostic {SNARKs} for {R1CS}.
\newblock In Helena Handschuh and Anna Lysyanskaya, editors, {\em CRYPTO~2023,
  Part~II}, volume 14082 of {\em {LNCS}}, pages 193--226. Springer, Cham,
  August 2023.
\newblock \href {https://doi.org/10.1007/978-3-031-38545-2_7}
  {\path{doi:10.1007/978-3-031-38545-2_7}}.

\bibitem[GNS23]{JC:GanNitSor23}
Chaya Ganesh, Anca Nitulescu, and Eduardo {Soria-Vazquez}.
\newblock Rinocchio: {SNARKs} for ring arithmetic.
\newblock {\em Journal of Cryptology}, 36(4):41, October 2023.
\newblock \href {https://doi.org/10.1007/s00145-023-09481-3}
  {\path{doi:10.1007/s00145-023-09481-3}}.

\bibitem[GNSJ24]{USENIX:GNSJ24}
Qian Guo, Denis Nabokov, Elias Suvanto, and Thomas Johansson.
\newblock Key recovery attacks on approximate homomorphic encryption with
  non-worst-case noise flooding countermeasures.
\newblock In Davide Balzarotti and Wenyuan Xu, editors, {\em USENIX Security
  2024}. {USENIX} Association, August 2024.
\newblock URL: \url{https://www.usenix.org/conference/usenixsecurity24/
  presentation/guo-qian}.

\bibitem[GSW13]{C:GenSahWat13}
Craig Gentry, Amit Sahai, and Brent Waters.
\newblock Homomorphic encryption from learning with errors:
  Conceptually-simpler, asymptotically-faster, attribute-based.
\newblock In Ran Canetti and Juan~A. Garay, editors, {\em CRYPTO~2013, Part~I},
  volume 8042 of {\em {LNCS}}, pages 75--92. Springer, Berlin, Heidelberg,
  August 2013.
\newblock \href {https://doi.org/10.1007/978-3-642-40041-4_5}
  {\path{doi:10.1007/978-3-642-40041-4_5}}.

\bibitem[HLMZ24]{EPRINT:HLMZ24}
Mi-Ying~(Miryam) Huang, Baiyu Li, Xinyu Mao, and Jiapeng Zhang.
\newblock Fully homomorphic encryption with efficient public verification.
\newblock Cryptology ePrint Archive, Report 2024/1764, 2024.
\newblock URL: \url{https://eprint.iacr.org/2024/1764}.

\bibitem[KLN{\etalchar{+}}26]{KLNOT26}
Michael Kloo{\ss}, Russell W.~F. Lai, Ngoc~Khanh Nguyen, Michal Osadnik, and
  Lorenzo Tucci.
\newblock {RoKoko}: Lattice-based succinct arguments, a committed refinement.
\newblock Cryptology {ePrint} Archive, Paper 2026/575, 2026.
\newblock URL: \url{https://eprint.iacr.org/2026/575}.

\bibitem[KLNO24]{AC:KLNO24}
Michael Kloo{\ss}, Russell W.~F. Lai, Ngoc~Khanh Nguyen, and Michal Osadnik.
\newblock {RoK}, paper, {SISsors} toolkit for lattice-based succinct arguments
  - (extended abstract).
\newblock In Kai-Min Chung and Yu~Sasaki, editors, {\em ASIACRYPT~2024,
  Part~V}, volume 15488 of {\em {LNCS}}, pages 203--235. Springer, Singapore,
  December 2024.
\newblock \href {https://doi.org/10.1007/978-981-96-0935-2_7}
  {\path{doi:10.1007/978-981-96-0935-2_7}}.

\bibitem[KLNO25]{AC:KLNO25}
Michael Kloo{\ss}, Russell W.~F. Lai, Ngoc~Khanh Nguyen, and Michal Osadnik.
\newblock {RoK} and roll - verifier-efficient random projection for
  {$\tilde{O}(\lambda)$}-size lattice arguments - (extended abstract).
\newblock In Goichiro Hanaoka and Bo-Yin Yang, editors, {\em ASIACRYPT~2025,
  Part~III}, volume 16247 of {\em {LNCS}}, pages 297--329. Springer, Singapore,
  December 2025.
\newblock \href {https://doi.org/10.1007/978-981-95-5099-9_10}
  {\path{doi:10.1007/978-981-95-5099-9_10}}.

\bibitem[KLOT25]{EPRINT:KLOT25}
Shuto Kuriyama, Russell W.~F. Lai, Micha{\l} Osadnik, and Lorenzo Tucci.
\newblock {SALSAA} {\textendash} sumcheck-aided lattice-based succinct
  arguments and applications.
\newblock Cryptology ePrint Archive, Report 2025/2124, 2025.
\newblock URL: \url{https://eprint.iacr.org/2025/2124}.

\bibitem[KP23]{C:KotPar23}
Abhiram Kothapalli and Bryan Parno.
\newblock Algebraic reductions of knowledge.
\newblock In Helena Handschuh and Anna Lysyanskaya, editors, {\em CRYPTO~2023,
  Part~IV}, volume 14084 of {\em {LNCS}}, pages 669--701. Springer, Cham,
  August 2023.
\newblock \href {https://doi.org/10.1007/978-3-031-38551-3_21}
  {\path{doi:10.1007/978-3-031-38551-3_21}}.

\bibitem[Lee21]{TCC:Lee21}
Jonathan Lee.
\newblock Dory: Efficient, transparent arguments for generalised inner products
  and polynomial commitments.
\newblock In Kobbi Nissim and Brent Waters, editors, {\em TCC~2021, Part~II},
  volume 13043 of {\em {LNCS}}, pages 1--34. Springer, Cham, November 2021.
\newblock \href {https://doi.org/10.1007/978-3-030-90453-1_1}
  {\path{doi:10.1007/978-3-030-90453-1_1}}.

\bibitem[LFKN92]{JACM:LFKN92}
Carsten Lund, Lance Fortnow, Howard~J. Karloff, and Noam Nisan.
\newblock Algebraic methods for interactive proof systems.
\newblock {\em Journal of the {ACM}}, 39(4):859--868, 1992.

\bibitem[LLZ{\etalchar{+}}25]{EPRINT:LLZHXT25}
Fengrun Liu, Haofei Liang, Tianyu Zhang, Yuncong Hu, Xiang Xie, Haisheng Tan,
  and Yu~Yu.
\newblock {HasteBoots}: Proving {FHE} bootstrapping in seconds.
\newblock Cryptology ePrint Archive, Report 2025/261, 2025.
\newblock URL: \url{https://eprint.iacr.org/2025/261}.

\bibitem[LNP22]{C:LyuNguPla22}
Vadim Lyubashevsky, Ngoc~Khanh Nguyen, and Maxime Plan{\c c}on.
\newblock Lattice-based zero-knowledge proofs and applications: Shorter,
  simpler, and more general.
\newblock In Yevgeniy Dodis and Thomas Shrimpton, editors, {\em CRYPTO~2022,
  Part~II}, volume 13508 of {\em {LNCS}}, pages 71--101. Springer, Cham, August
  2022.
\newblock \href {https://doi.org/10.1007/978-3-031-15979-4_3}
  {\path{doi:10.1007/978-3-031-15979-4_3}}.

\bibitem[LP11]{RSA:LinPei11}
Richard Lindner and Chris Peikert.
\newblock Better key sizes (and attacks) for {LWE}-based encryption.
\newblock In Aggelos Kiayias, editor, {\em CT-RSA~2011}, volume 6558 of {\em
  {LNCS}}, pages 319--339. Springer, Berlin, Heidelberg, February 2011.
\newblock \href {https://doi.org/10.1007/978-3-642-19074-2_21}
  {\path{doi:10.1007/978-3-642-19074-2_21}}.

\bibitem[LS15]{DCC:LanSte15}
Adeline Langlois and Damien Stehl{\'e}.
\newblock Worst-case to average-case reductions for module lattices.
\newblock {\em {DCC}}, 75(3):565--599, 2015.
\newblock \href {https://doi.org/10.1007/s10623-014-9938-4}
  {\path{doi:10.1007/s10623-014-9938-4}}.

\bibitem[LSS24]{CCS:LyuSeiSte24}
Vadim Lyubashevsky, Gregor Seiler, and Patrick Steuer.
\newblock The {LaZer} library: Lattice-based zero knowledge and succinct proofs
  for quantum-safe privacy.
\newblock In Bo~Luo, Xiaojing Liao, Jun Xu, Engin Kirda, and David Lie,
  editors, {\em ACM CCS 2024}, pages 3125--3137. {ACM} Press, October 2024.
\newblock \href {https://doi.org/10.1145/3658644.3690330}
  {\path{doi:10.1145/3658644.3690330}}.

\bibitem[MHW{\etalchar{+}}24]{TCHES:MHWZW24}
Shihe Ma, Tairong Huang, Anyu Wang, Qixian Zhou, and Xiaoyun Wang.
\newblock Fast and accurate: Efficient full-domain functional bootstrap and
  digit decomposition for homomorphic computation.
\newblock {\em {IACR} {TCHES}}, 2024(1):592--616, 2024.
\newblock \href {https://doi.org/10.46586/tches.v2024.i1.592-616}
  {\path{doi:10.46586/tches.v2024.i1.592-616}}.

\bibitem[MN24]{EC:ManNgu24}
Mark Manulis and J{\'e}r{\^o}me Nguyen.
\newblock Fully homomorphic encryption beyond {IND}-{CCA1} security: Integrity
  through verifiability.
\newblock In Marc Joye and Gregor Leander, editors, {\em EUROCRYPT~2024,
  Part~II}, volume 14652 of {\em {LNCS}}, pages 63--93. Springer, Cham, May
  2024.
\newblock \href {https://doi.org/10.1007/978-3-031-58723-8_3}
  {\path{doi:10.1007/978-3-031-58723-8_3}}.

\bibitem[NCHP26]{EPRINT:NCHP26}
Taeyeong Noh, Aimad Chabounia, Guillaume Hanrot, and Alain Passel{\`e}gue.
\newblock {RDK-CKKS}: A framework for rigorous error analysis of {CKKS}
  computation.
\newblock Cryptology {ePrint} Archive, Paper 2026/2575, 2026.
\newblock URL: \url{https://eprint.iacr.org/2026/2575}.

\bibitem[{Ope}]{OZConfidential}
{OpenZeppelin}.
\newblock {OpenZeppelin} confidential contracts: {ERC-7984}.
\newblock
  \url{https://github.com/OpenZeppelin/openzeppelin-confidential-contracts}.
\newblock Version 0.5.0, accessed 2026-11-10.

\bibitem[PLFT25]{EPRINT:PLFT25}
Kabir Peshawaria, Zeyu Liu, Ben Fisch, and Eran Tromer.
\newblock Laminate: Succinct {SIMD}-friendly verifiable {FHE}.
\newblock Cryptology ePrint Archive, Report 2025/2285, 2025.
\newblock URL: \url{https://eprint.iacr.org/2025/2285}.

\bibitem[Reg05]{STOC:Regev05}
Oded Regev.
\newblock On lattices, learning with errors, random linear codes, and
  cryptography.
\newblock In Harold~N. Gabow and Ronald Fagin, editors, {\em 37th ACM STOC},
  pages 84--93. {ACM} Press, May 2005.
\newblock \href {https://doi.org/10.1145/1060590.1060603}
  {\path{doi:10.1145/1060590.1060603}}.

\bibitem[RoK]{RoKokoImpl}
\url{https://github.com/lattice-arguments/rokoko}.
\newblock Commit \texttt{0ff9fa4}.

\bibitem[Set20]{C:Setty20}
Srinath Setty.
\newblock Spartan: Efficient and general-purpose {zkSNARKs} without trusted
  setup.
\newblock In Daniele Micciancio and Thomas Ristenpart, editors, {\em
  CRYPTO~2020, Part~III}, volume 12172 of {\em {LNCS}}, pages 704--737.
  Springer, Cham, August 2020.
\newblock \href {https://doi.org/10.1007/978-3-030-56877-1_25}
  {\path{doi:10.1007/978-3-030-56877-1_25}}.

\bibitem[Sil21]{EPRINT:Silde21}
Tjerand Silde.
\newblock Verifiable decryption for {BGV}.
\newblock Cryptology ePrint Archive, Report 2021/1693, 2021.
\newblock URL: \url{https://eprint.iacr.org/2021/1693}.

\bibitem[Tha23]{Thaler23}
Justin Thaler.
\newblock Proofs, arguments, and zero-knowledge.
\newblock Version of July 18, 2023, 2023.
\newblock URL:
  \url{https://people.cs.georgetown.edu/jthaler/ProofsArgsAndZK.html}.

\bibitem[TW25]{CCS:ThiWal25}
Louis~Tremblay Thibault and Michael Walter.
\newblock Towards verifiable {FHE} in practice: Proving correct execution of
  {TFHE}'s bootstrapping using {plonky2}.
\newblock In Chun-Ying Huang, Jyh-Cheng Chen, Shiuh-Pyng Shieh, David Lie, and
  Véronique Cortier, editors, {\em ACM CCS 2025}, pages 1113--1126. {ACM}
  Press, October 2025.
\newblock \href {https://doi.org/10.1145/3719027.3765097}
  {\path{doi:10.1145/3719027.3765097}}.

\bibitem[VKH23]{ViaKnaHit23}
Alexander Viand, Christian Knabenhans, and Anwar Hithnawi.
\newblock Verifiable fully homomorphic encryption.
\newblock arXiv preprint 2301.07041v2, 2023.
\newblock URL: \url{https://arxiv.org/abs/2301.07041}.

\bibitem[{Zam}a]{ZamaWrapper}
{Zama}.
\newblock Confidential wrapper.
\newblock
  \url{https://docs.zama.org/protocol/protocol-apps/confidential-tokens/confidential-wrapper}.
\newblock Accessed 2026-11-10.

\bibitem[{Zam}b]{ZamaLitepaper}
{Zama}.
\newblock Zama confidential blockchain protocol litepaper.
\newblock \url{https://docs.zama.org/protocol/zama-protocol-litepaper}.
\newblock Accessed 2026-11-10.

\bibitem[ZWL{\etalchar{+}}25]{CCS:ZWLXDF25}
Xinxuan Zhang, Ruida Wang, Zeyu Liu, Binwu Xiang, Yi~Deng, Ben Fisch, and
  Xianhui Lu.
\newblock Phalanx: An {FHE}-friendly {SNARK} for verifiable computation on
  encrypted data.
\newblock In Chun-Ying Huang, Jyh-Cheng Chen, Shiuh-Pyng Shieh, David Lie, and
  Véronique Cortier, editors, {\em ACM CCS 2025}, pages 4035--4048. {ACM}
  Press, October 2025.
\newblock \href {https://doi.org/10.1145/3719027.3765226}
  {\path{doi:10.1145/3719027.3765226}}.

\end{thebibliography}

\appendix
\crefalias{section}{appendix}
\section{Failure Boosting under the Relaxed Relation}\label{app:avg-case-noise}
Our relaxed notion of correctness (\cref{def:FHE-correctness}) is defined with respect to the relaxed relation \(\Xi_{\TFHE}\) (\cref{def:tfhe-relation}), which does not force canonical decompositions: it accepts any digits and errors that satisfy the gadget equations and the \(\ell_2\) bounds. In particular, carries between key-switch digits change the mask of the key-switched ciphertext, and hence the rounding errors of the following modulus switch, which are public. A malicious prover can thus amplify the failure probability of an average-case noise analysis by searching for witnesses whose rounding errors maximise the expected noise, a strategy known as failure boosting~\cite{PKC:DGJNVV19}. The search is blind: the prover does not know the secret key, so it cannot test whether a candidate decrypts incorrectly, and a failure only shows when the key holder decrypts. For our parameters, this increases the failure probability from below $2^{-64}$ to about $2^{-44}$ with $2^{40}$ witness search attempts per bootstrapping (about $2^{50}$ operations).

Failure boosting applies to previous works only if their circuits leave the prover a choice of witness. \HasteBoots proves canonical decompositions and an exact modulus switch, so the witness is unique and the failure probability of its parameters, about $2^{-28}$ (\cref{rem:avg-case-noise}), holds for any prover. The circuit of~\cite{CCS:ThiWal25} does not appear to enforce canonical decompositions, so its prover can search in the same way: with $2^{40}$ attempts per bootstrapping, the failure probability of its parameters increases from about $2^{-53}$ to about $2^{-37}$. These figures are for a single-input bootstrapping at our plaintext modulus $p = 8$. At the plaintext modulus $4$ that both works use, they are all below $2^{-100}$, except for the NAND gates of \HasteBoots, which bootstrap the sum of two ciphertexts and fail with probability about $2^{-56}$. The complete analysis is in the notebook \texttt{noise\_analysis\_gate.ipynb} of our artifacts~\cite{Artifacts}.

\end{document}